\documentclass[11pt]{article}
\usepackage[T1]{fontenc}
\usepackage{lmodern,amsmath,amssymb,amsthm,mathtools,booktabs,microtype}
\usepackage[letterpaper,margin=1in]{geometry}
\usepackage{algorithm,algpseudocode}
\usepackage[dvipsnames]{xcolor}
\definecolor{linktone}{RGB}{23,73,101}
\usepackage[colorlinks,allcolors=linktone]{hyperref}

\hypersetup{
  pdftitle={The Optimal Approximation Threshold for Nonnegative DR-Submodular Maximization under Down-closed Convex Constraints},
  pdfauthor={Shengminjie Chen, Yiwei Gao, Kaifeng Lin, Xiaoming Sun, Jialin Zhang}
}
\newcommand{\cI}{\mathcal I}
\newcommand{\Pset}{P_{\mathrm{set}}}
\newcommand{\Dset}{D_{\mathrm{set}}}

\usepackage{enumitem}
\allowdisplaybreaks
\numberwithin{equation}{section}
\newcommand{\EE}{\mathbb E}
\newcommand{\RR}{\mathbb R}
\newcommand{\QQ}{\mathbb Q}
\newcommand{\OPT}{\mathrm{OPT}}
\newcommand{\one}{\mathbf 1}
\newcommand{\eps}{\varepsilon}
\newcommand{\ip}[2]{\langle #1,#2\rangle}

\newcommand{\diag}{\Delta}
\newcommand{\dd}{\mathrm d}
\newcommand{\low}{\mathsf L}

\newcommand{\cC}{\mathcal C}

\newtheorem{theorem}{Theorem}
\newtheorem{lemma}[theorem]{Lemma}
\newtheorem{proposition}[theorem]{Proposition}
\newtheorem{definition}[theorem]{Definition}

\newcommand{\var}{\operatorname{Var}}

\newtheorem{corollary}[theorem]{Corollary}

\newcommand{\zero}{\mathbf 0}

\newcommand{\score}{\operatorname{score}}
\newcommand{\Dtime}{D_{\mathrm{time}}}
\newcommand{\Rtime}{R_{\mathrm{time}}}
\newcommand{\Rquery}{R_{\mathrm{query}}}
\hypersetup{bookmarksdepth=1}
\setlist{itemsep=2pt,parsep=1pt}

\title{\vspace{-2.6em}\bfseries\LARGE The Optimal Approximation Threshold for Nonnegative DR-Submodular Maximization under Down-closed Convex Constraints}
\author{%
  \begin{minipage}{\dimexpr\textwidth-2\tabcolsep\relax}
    \centering\normalsize
    Shengminjie Chen\textsuperscript{1,2},
    Yiwei Gao\textsuperscript{1,2},
    Kaifeng Lin\textsuperscript{1,2},
    Xiaoming Sun\textsuperscript{1,2}, and
    Jialin Zhang\textsuperscript{1,2}\\[0.65em]
    \small
    \textsuperscript{1}State Key Lab of Processors, Institute of Computing Technology,\\
    Chinese Academy of Sciences, Beijing 100190, China\\[0.35em]
    \textsuperscript{2}School of Computer Science and Technology,\\
    University of Chinese Academy of Sciences, Beijing 100049, China
  \end{minipage}%
}
\date{}
\begin{document}
\maketitle
\vspace{-3em}
\begin{abstract}
We characterize the exact optimal approximation ratio for maximizing a nonnegative nonmonotone DR-submodular function over an arbitrary compact down-closed convex subset of the unit cube $[0,1]^n$. For every fixed $\eps > 0$, we give deterministic and randomized polynomial-complexity algorithms achieving ratio $\chi - \eps$ with exact value, gradient, and linear-optimization oracles. Conversely, any ratio strictly above $\chi$ requires exponentially many queries, even for smooth objectives on partition-matroid polytopes with unrestricted computation. The same constant $\chi$ governs discrete nonnegative submodular maximization under a matroid constraint and any fixed number of knapsack constraints.
\end{abstract}

\section{Introduction}\label{sec:intro}

Submodular functions play a foundational role in theoretical computer
science, combinatorial optimization, and operations research because they
formalize the principle of \emph{diminishing returns}. For a set function,
the marginal gain of adding an element cannot increase as the underlying
set grows. For a differentiable function on a box, the continuous analogue
requires that increasing any coordinate cannot increase any partial
derivative—equivalently, the gradient is coordinatewise nonincreasing.
This property, known as \emph{DR-submodularity}, permits negative marginal
gains when the objective is nonmonotone, yet still guarantees concavity
along every nonnegative (or nonpositive) direction even though the
function itself need not be concave on its domain.

We study the offline continuous maximization problem
\[
  \OPT \;=\; \max_{x\in K} F(x),
  \qquad F : [0,1]^n \longrightarrow \RR_{\ge 0},
\]
where $F$ is $C^1$ and DR-submodular (explicitly allowing $F(\zero)>0$),
and $K\subseteq [0,1]^n$ is a nonempty, compact, convex, and
\emph{down-closed} set (meaning that $x\in K$ and $\zero\le y\le x$ imply
$y\in K$). The algorithm has oracle access to exact values $F(y)$ and full
gradients $\nabla F(y)$ at arbitrary points $y\in[0,1]^n$ (including
points outside $K$), together with a linear maximization oracle over $K$,
and must output a feasible point in $K$.

This formulation provides a common bridge between continuous nonconvex
optimization—capturing applications such as MAP inference in determinantal
point processes, mean-field inference, and resource
allocation~\cite{BMBK17,BLKB17}—and discrete submodular set-function
maximization, which models facility location~\cite{NWF}, influence
maximization~\cite{KKT}, and graph cuts. Indeed, for any nonnegative
submodular set function $f:2^E\to\RR_{\ge 0}$ on an $n$-element ground set
$E$, its multilinear extension $F(y)=\EE[f(R_y)]$ (where $R_y$ includes
each element $i$ independently with probability $y_i$) is DR-submodular on
$[0,1]^E$. Moreover, every matroid independent-set polytope
$P=\operatorname{conv}\{\one_I:I\in\cI\}$ is a down-closed convex polytope
admitting lossless rounding in expectation back to discrete independent
sets~\cite{CCPV,cvz}, and down-closed fractional relaxations similarly
underlie discrete maximization under a fixed number of knapsack
constraints~\cite{KST}.

A central question in combinatorial and nonconvex optimization is how far
this continuous paradigm can go—and what the exact optimal approximation
ratio is when monotonicity is dropped. Over past decades,
virtually every algorithmic advance on constrained nonmonotone submodular
maximization has been propelled by improved continuous methods for
DR-submodular objectives over down-closed convex sets. Starting from
combinatorial local search ($1/4-\eps$)~\cite{LMNS} and simulated
annealing ($0.325$)~\cite{OGV} for matroids, continuous relaxations
yielded measured continuous greedy ($1/e$)~\cite{FNS,BLKB17}, algorithms
breaking the $1/e$ barrier ($0.372$)~\cite{EN16}, nonsymmetric continuous
greedy ($0.385$)~\cite{BF19,CDYXG23}, and refined DR-submodular structural
bounds ($0.401$)~\cite{BF}, subsequently matched deterministically on
matroids~\cite{CLSZ}. Most recently, first-order affine comparison
inequalities for DR-submodular functions pushed guarantees sharply upward
to $4/9-\eps\approx 0.4444$~\cite[Theorem~7.4 and Corollary~8.2]{AL} and
$2\sqrt{3}-3-\eps\approx 0.4641$~\cite[Theorem~6.3 and Corollary~6.4]{AD}
in both the continuous down-closed and discrete matroid settings.

On the impossibility side, even public partition-matroid polytopes—a
particularly elementary class of down-closed convex polytopes—yield strong
unconditional query upper bounds. Earlier work tightened the bound from
$0.478$~\cite{OGV,Qi22} to $8/17\approx 0.47059$~\cite{FK}.
Aggarwal and Lu~\cite[Eq.~(2) and Corollaries~6.4 and~8.6]{AL}
further improved the bound to $\beta_*\approx 0.47044$.
This bound holds for continuous DR maximization over down-closed convex
sets and for discrete submodular maximization even under a single
cardinality constraint.

Despite narrowing the gap to $[2\sqrt{3}-3,\, 0.47044]$, this long line of
work left a foundational questions unresolved. Can we close this gap and establish a common optimal approximation threshold for nonmonotone DR-submodular maximization over down-closed convex sets and discrete submodular maximization under a matroid constraint? Furthermore, can deterministic polynomial-time algorithms approach this threshold arbitrarily closely in both settings?

\subsection{Our Contributions}\label{sec:contributions}

We answer all of these questions in the affirmative. We close the gap between the upper and lower bounds on the optimal
approximation ratio for nonmonotone DR-submodular maximization over
down-closed convex sets. Deterministic polynomial-time algorithms
approach a constant $\chi$, and even randomized algorithms
require exponentially many queries to guarantee any fixed ratio above $\chi$.

The constant $\chi$ is defined as follows.
Fix an integer $k\ge1$ and $q\in(\QQ\cap(0,1))^k$.
Write $\diag w=(w,w)$ and $e=(\one,\zero)$. A \emph{balanced test}
for $q$ is a polynomial $J(u,v)$ with rational coefficients that is
strictly positive on $[0,1]^{2k}$, has strictly negative Hessian entries
throughout the cube (including the diagonal entries), and satisfies
\[
 (1-q_i)J_{u_i}(\diag w)=q_iJ_{v_i}(\diag w)
 \qquad(1\le i\le k,\ w\in[0,1]^k).
\]
Thus at every diagonal point, redistributing mass within pair $i$
while keeping $q_i u_i+(1-q_i)v_i$ fixed has zero first-order effect.
Taking the infimum over all such $k,q,J$, we define
\begin{equation}\label{eq:intro-threshold}
 \boxed{\displaystyle \chi=\inf_{k,q,J}
       \frac{\max_{0\le w\le q}J(\diag w)}{J(e)} } .
\end{equation}

\begin{theorem}[Randomized algorithm for continuous DR maximization]\label{thm:continuous-main}
Let $F:[0,1]^n\to\RR_{\ge0}$ be $C^1$ and DR-submodular, and let
$K\subseteq[0,1]^n$ be nonempty, compact, convex and down-closed.
For every fixed $\eps>0$, a randomized
polynomial-time algorithm returns $X\in K$ with
\[
  \EE F(X)\ge(\chi-\eps)\OPT
\]
using $O_\eps(n^6\log^2(2n))$ objective queries (exact values or full
gradients) and $O_\eps(n^{19}\log^6(2n))$ linear maximization queries
over $K$.
\end{theorem}

\begin{theorem}[Upper bound on the approximation ratio]\label{thm:continuous-hard}
Fix any $\eps>0$ and let $c=\chi+\eps$. Any randomized
$c$-approximation requires $\exp(\Omega_{\eps}(n))$ objective queries
in expectation on some instances of arbitrarily large dimension $n$,
even with unlimited linear maximization queries over $K$.
\end{theorem}

The first-order method of Theorem~\ref{thm:continuous-main} approaches
the optimal threshold $\chi$ arbitrarily closely. For a submodular
set function, each partial derivative of its multilinear extension
is an expected marginal gain. Sampling these gains and applying
swap rounding~\cite{cvz} gives the same approximation under a matroid
constraint, which includes a cardinality bound as a special case.
A reduction to partition matroids extends it to any fixed number of
knapsack constraints. We further derandomize these discrete algorithms.

\begin{corollary}[Randomized algorithm for discrete submodular maximization]\label{cor:discrete-rand}
Let $f:2^E\to\RR_{\ge0}$ be submodular, with $|E|=n$ and an exact
value oracle. Write $\OPT$ for the maximum of $f$ over feasible sets.
For every fixed $\eps>0$, a randomized algorithm returns a feasible
set $S$ with
\[
  \EE f(S)\ge(\chi-\eps)\OPT .
\]
\begin{enumerate}[label=\textup{(\roman*)},leftmargin=*]
\item Under a cardinality bound $|S|\le k$, the algorithm makes
$O_\eps(n^5\log^2(2n))$ value queries.
\item Under a single matroid constraint, it makes
$O_\eps(n^5\log^2(2n))$ value queries and
$O_\eps(n^{14}\log^6(2n))$ independence queries.
\item For any fixed $d\ge1$, the algorithm handles up to $d$ knapsack
constraints with explicit nonnegative rational weights and budgets
using $n^{O_{d,\eps}(1)}$ value queries.
\end{enumerate}
\end{corollary}

We further derandomize the matroid algorithm. Using the same linear
programs (LPs), we compute ascent directions by coupling inclusion
decisions and performing matroid local search. We then round the best
candidate distribution deterministically. The reduction for knapsacks
preserves determinism.

\begin{theorem}[Deterministic algorithm for discrete submodular maximization]\label{thm:discrete-det}
In the setting of Corollary~\ref{cor:discrete-rand}, for every fixed
$\eps>0$, a deterministic algorithm returns a feasible set $S$ with
\[
  f(S)\ge(\chi-\eps)\OPT .
\]
It uses $n^{O_\eps(1)}$ value queries under a cardinality bound or
a single matroid constraint, and $n^{O_{d,\eps}(1)}$ value queries
under at most $d$ knapsack constraints. In the matroid case, it also
makes $n^{O_\eps(1)}$ independence queries.
\end{theorem}

\subsection{Technical Overview}\label{sec:technical-overview}

\paragraph{1. An upper bound via the symmetry gap.}
We adapt the symmetry-gap method of Vondr\'ak~\cite{V} to exact value
and gradient queries. Aggarwal and Lu~\cite[Lemma~6.2]{AL} use group
symmetry to hide a good feasible solution. Our construction relies on
\emph{first-order balance}. In a public partition matroid,
block $i$ has size $m$ and capacity $q_i m$. We mark $q_i m$ elements
uniformly at random in each block.
Write $u_i,v_i$ for the means of a query on the marked and unmarked
elements. Even when $u=v$, a gradient query could reveal the marks
if the marginal gains per element differed between the groups.

Balance makes these gains equal everywhere on the diagonal. Indeed,
moving $(u_i,v_i)$ in the direction $(1-q_i,-q_i)$ preserves the block
mean $w_i=q_i u_i+(1-q_i)v_i$ and has zero first-order effect on $J$.
Thus $J(u,v)$ and the reference objective $J(\diag w)$ agree in value
and gradient there. This lets us smooth $J$ to obtain exact agreement
throughout a neighborhood of the diagonal while preserving diminishing
returns and the value $J(e)$ of the marked set. Concentration on the reference
instance keeps polynomially many adaptive queries and the output in
this neighborhood with high probability. The algorithm then sees the
same answers on both instances. Comparing the reference optimum with
$J(e)$ gives the upper bound in \eqref{eq:intro-threshold}.

\paragraph{2. A primal-dual approach to one-step comparisons.}
We extend the comparison of Aggarwal and Du~\cite[Definition~3.3]{AD}
by allowing a distribution over feasible candidates. At $x\in K$,
we seek a candidate of expected value $A_F(x)$ and a direction $g_F(x)$
such that
\[
 \alpha F(o)\le A_F(x)+\ip{g_F(x)}{o-x}\qquad(o\in K).
\]
If $A_F(x)<\alpha\OPT$, the direction has positive inner product with
the displacement to any optimum.

The \emph{primal LP} maximizes the coefficient $\alpha$ that a single
distribution guarantees in every dimension. Each draw consists of
three scalar functions $(\phi,\psi,a)$ shared across all coordinates.
They specify the candidate $\phi[x]\le x$, the gradient query point
$\psi[x]$, and the signed weights $a[x]$ on the partial derivatives.
Each choice of $F,x,o$ gives one linear constraint on the distribution.

The \emph{dual LP} combines finitely many constraints with nonnegative
weights, normalized so that the weighted sum of $F(o)$ is one. It
seeks the smallest $t$ that bounds the weighted right-hand side for
every triple. Averaging over any primal distribution then gives
$\alpha\le t$.

The key restriction on the dual comes from the gradient terms.
Since $a(q)$ can have either sign and arbitrarily large magnitude,
its coefficient must vanish for every $q$ and every $\psi$.
Grouping coordinates with $x_i=q$ across the constraints turns this
cancellation into exactly the first-order balance condition above.
Only the weighted candidate values remain. Conversely, each balanced
test gives a dual solution whose value is the ratio in
\eqref{eq:intro-threshold}. Taking the infimum gives $\alpha\le\chi$.

\paragraph{3. Approximating $\chi$ by finite LPs.}
We discretize the minimization over balanced tests using
$N=\max\{8,\lceil9/\eps\rceil\}$ rational LPs. Each LP rounds large
coordinates to a grid. Small coordinates can together account for most
of the optimum, so we scale them jointly. One table records candidate
values and a second accounts for the contribution of small coordinates
to the comparison point. Each LP omits a different intermediate range.
The ranges are disjoint, which limits the loss when we average over
the programs.

Let $T_N$ be the minimum of their optimal values. Interpolating the
tables and repairing balance gives $\chi\le T_N+1/N$
(Theorem~\ref{thm:grid}). Conversely, the dual multipliers of the finite
LPs yield a comparison coefficient of at least
$T_N-2/N\ge\chi-3/N$ (Theorem~\ref{thm:law}). Letting $N$ grow proves
that the comparison LP and its dual both have value $\chi$. The
preprocessing requires no oracle queries.

\paragraph{4. From LP multipliers to algorithms.}
The multipliers determine candidate probabilities and signed weights
on the balance equations. To see how the latter give an ascent
direction, fix $x\in(0,1)^n$ and write coordinate $i$ of the input to $F$ as
$o_i u_q+(1-o_i)v_q$, where $q=x_i$. On the diagonal
$u_q=v_q=\psi(q)$, the query point is independent of $o$.
Moving the pair in the same direction $(1-q,-q)$ as above changes
coordinate $i$ at rate $o_i-q=o_i-x_i$. By the chain rule, the
weighted derivatives sum in expectation to $\ip{g_F(x)}{o-x}$.
The direction itself is independent of~$o$.

For continuous objectives, we use projected ascent with a finite
sum of weighted gradients. The randomized algorithm samples one term
of the sum and one candidate. The deterministic algorithm evaluates
the sum and chooses the best candidate. For a matroid, we use one random
set per update to estimate all partial derivatives of the multilinear
extension with at most $n+1$ value queries. We apply exchange rounding
and thinning to a candidate from a random iterate
(Lemma~\ref{lem:swap}).

\paragraph{5. Derandomization.}
To avoid accumulating errors from estimating each marginal separately,
we construct one direction that works for every possible optimum. We adapt the Gaussian comparison and nearly orthogonal vectors
of Adamczyk, Ueltzen and Vondr\'ak~\cite[Theorem~2.3 and Lemma~2.5]{AUV}
to couple all dense inclusion probabilities on one sample space of
polynomial size. As the probabilities increase, the sets are nested.
Submodularity then lets us bound sums over arbitrary subsets using
differences along one chain of prefixes per class. We reserve capacity for the dense elements using
Edmonds's matroid partition theorem~\cite{Ed} and handle the sparse
elements by local search in the remaining matroid. We then round the
best candidate distribution deterministically.

For a fixed number of knapsacks, we adapt the partition matroid
reduction of Gupta, Nagarajan and Ravi~\cite[Section~3.2]{GNR}.
Guessing a short prefix of an optimum and creating slack before
rounding the costs lets us respect every budget and preserve
determinism.

\subsection{Related Work}\label{sec:related-work}

\paragraph{Monotone submodular set functions.}
The study of submodular set-function maximization began with monotone
objectives: classical greedy achieves $1-1/e$ under a cardinality
constraint~\cite{NWF} and $1/2$ under a matroid constraint~\cite{FNW}.
To surpass $1/2$ for general matroids, Vondr\'ak~\cite{Vondrak08}
introduced the continuous greedy algorithm over the multilinear
relaxation; paired with pipage rounding~\cite{AS04,CCPV} or dependent
swap rounding~\cite{cvz}, this achieves the optimal randomized
$(1-1/e)$-approximation. Filmus and Ward~\cite{FW14} later obtained the
same ratio combinatorially via non-oblivious local search, and
Badanidiyuru and Vondr\'ak~\cite{BV14} gave significantly faster
algorithms with an arbitrarily small additive loss.

\paragraph{Nonmonotone submodular set functions.}
Without monotonicity, even the unconstrained problem is nontrivial:
Feige, Mirrokni, and Vondr\'ak~\cite{FMV11} gave the first constant-factor
approximations ($2/5$ randomized local search, $1/3$ deterministic), and
Buchbinder et al.~\cite{BFNS15} matched the optimal $1/2$ ratio in
randomized linear time via Double Greedy. Under matroid and packing
constraints, Lee et al.~\cite{LMNS} obtained $1/4-\eps$ for one matroid
via local search (with improved bounds for multiple matroids
in~\cite{LSV10}), and Oveis Gharan and Vondr\'ak~\cite{OGV} raised the
matroid guarantee to $0.325$ by simulated annealing. Passing to the
multilinear relaxation, Feldman, Naor, and Schwartz~\cite{FNS} introduced
measured continuous greedy ($1/e-o(1)$ over any solvable down-closed
polytope), while Chekuri, Vondr\'ak, and Zenklusen~\cite{CVZ14} developed
contention resolution schemes for rounding fractional solutions under
matroids, knapsacks, and their intersections. The $1/e$ barrier was broken
for cardinality constraints by Buchbinder et al.~\cite{BFNS14}
($1/e + 0.004$, alongside $1/e$ Random Greedy) and for general matroids
and down-closed polytopes by Ene and Nguyen~\cite{EN16} ($0.372$),
followed by nonsymmetric continuous greedy ($0.385$)~\cite{BF19} and the
$0.401$ framework of Buchbinder and Feldman~\cite{BF}. Combining recent
affine DR-submodular comparisons with exchange rounding pushed randomized
matroid guarantees to $4/9-\eps$~\cite[Corollary~8.2]{AL} and
$2\sqrt{3}-3-\eps$~\cite[Corollary~6.4]{AD}. For a fixed number of
knapsack constraints, Kulik, Shachnai, and Tamir~\cite{KST} transferred
fractional guarantees to feasible sets with arbitrarily small loss; our
reduction in Section~\ref{sec:knapsack} works directly with set algorithms
and preserves determinism.

\paragraph{Deterministic algorithms.}
Most of the best-known algorithms in both the monotone and nonmonotone
settings above rely essentially on randomness---to estimate the multilinear extension, round fractional solutions, or randomize greedy choices---making it a central question whether deterministic polynomial-time algorithms can match the same approximation ratios. For unconstrained nonmonotone maximization, Buchbinder and Feldman~\cite{BF18} derandomized
Double Greedy to attain the tight $1/2$ ratio. For monotone maximization
over a matroid, the $1/2$ deterministic barrier was broken by
Buchbinder, Feldman, and Garg~\cite{BFG19} ($0.5008$) and finally closed
at $1-1/e-\eps$ by Buchbinder and Feldman~\cite{BF24focs}. For constrained
nonmonotone set functions, deterministic progress advanced from $1/4-\eps$
via local search~\cite{LMNS} and a deterministic $1/4$-approximation
via TwinGreedy~\cite{HCCW20}, through LP-guided cardinality
algorithms~\cite{BF18} and guided combinatorial search ($0.385-\eps$ for
cardinality, $0.305-\eps$ for a matroid)~\cite{CNPK24}, to extended
multilinear frameworks reaching $0.385-\eps$~\cite{CGLSZ26} and
$0.401$~\cite{CLSZ} for matroids. Our deterministic matroid algorithm
closes the remaining gap to $\chi-\eps$ by adapting the Gaussian comparison
and near-orthogonal vectors of Adamczyk, Ueltzen, and
Vondr\'ak~\cite{AUV}, reserving capacity via Edmonds's matroid partition
theorem~\cite{Ed}, and rounding on a base polytope
(Lemma~\ref{lem:rounddet}).

\paragraph{Continuous DR-submodular maximization.}
Motivated in part by multilinear relaxations, continuous DR-submodular
maximization over convex constraints was formalized by Bian et
al.~\cite{BMBK17,BLKB17}, who gave Frank--Wolfe variants attaining
$1-1/e$ (monotone) and $1/e$ (nonmonotone) over down-closed convex bodies
up to discretization error, while Niazadeh, Roughgarden, and
Wang~\cite{NRW20} achieved the tight $1/2$ guarantee over the hypercube.
For nonmonotone DR-submodular functions under down-closed convex
constraints, Chen et al.~\cite{CDYXG23} extended the $0.385$ analysis to
continuous domains and Buchbinder and Feldman~\cite{BF} reached $0.401$
(both suppressing additive regularity errors). Using first-order affine
comparisons, Aggarwal and Lu~\cite[Corollary~7.1 and Theorem~7.4]{AL}
obtained $4/9$ without a positive diagonal requirement on $K$, and
Aggarwal and Du~\cite[Theorem~6.3]{AD} raised this to
$2\sqrt{3}-3\approx 0.46410$ with uniform polynomial oracle bounds.
Inspired by these comparisons, we optimize over joint distributions of
three shared scalar functions (Appendix~\ref{app:example} realizes the
$4/9$ bound in this model even with coordinate ties). Beyond down-closed
constraints and exact full-cube gradients, Mualem and Feldman~\cite{MF23}
resolved offline and online approximability at $\frac{1}{4}(1-m)$ over
general convex sets (where $m=\min_{x\in K}\|x\|_\infty$), Pedramfar and
Aggarwal~\cite{PA} characterized monotone queries restricted to the
feasible region, and Chen et al.~\cite{CSYZZ26} studied stochastic biased,
zeroth-order, and quantum gradient oracles as well as convex sets with a
largest element.

\paragraph{Hardness results and alternative models.}
For monotone objectives, $1-1/e$ is optimal against polynomial value
queries~\cite{NW78} and under $\mathrm{P}\ne\mathrm{NP}$~\cite{Feige98};
for unconstrained nonmonotone objectives, $1/2$ is tight in the value-oracle
model~\cite{FMV11}. More generally, Vondr\'ak~\cite{V} established the
symmetry-gap method for unconditional value-oracle lower bounds, and
Dobzinski and Vondr\'ak~\cite{DV12} lifted symmetry-gap lower bounds to
computational hardness under suitable succinct representations. For
nonmonotone matroid and cardinality constraints, upper bounds tightened
from $0.478$ for partition matroids ($0.491$ for cardinality)~\cite{OGV}
to $0.478$ for cardinality~\cite{Qi22}, $8/17\approx 0.47059$~\cite{FK},
and $\beta_*$~\cite[Corollaries~6.4 and~8.6]{AL}. Our query
lower bound adapts symmetry gaps to balanced tests: comparison-LP duality
supplies a first-order identity that conceals the hidden partition even
when marked and unmarked groups have unequal sizes. Note also that
allowing infeasible queries can change optimal ratios in two-player
one-way communication~\cite{FNSZ20} and continuous monotone DR-submodular
optimization~\cite{PA}. Complementary models study adaptive round
complexity and parallelization~\cite{BS18,CQ19,ENV19,EN,GGPS}, low-memory
streaming~\cite{CK15,CGQ15,FKK18}, dynamic consistency~\cite{WC}, and
fixed-parameter tractable matroid intersections~\cite{Inamdar}.

\paragraph{Organization of the paper.}
Section~\ref{upper} proves Theorem~\ref{thm:continuous-hard} and the
discrete query lower bound. Sections~\ref{sec:dual}--\ref{sec:law}
derive the one-step comparison. Section~\ref{sec:continuous} proves
Theorem~\ref{thm:continuous-main}. Sections~\ref{sec:rand}
and~\ref{sec:det} give the two matroid algorithms, and
Section~\ref{sec:knapsack} extends them to knapsacks and completes
the proofs of Corollary~\ref{cor:discrete-rand} and
Theorem~\ref{thm:discrete-det}. Section~\ref{sec:close} establishes
equality of the thresholds.

\section{Preliminaries}\label{sec:prelim}
In guarantees of the form $c-\eps$ we may always replace a
negative coefficient by zero, since all objectives are nonnegative.

\subsection{Continuous DR functions and convex constraints}\label{sec:dr-model}

Write $Q=[0,1]^n$. Vector inequalities are coordinatewise,
$\zero$ and $\one$ are the all-zero and all-one vectors, and
$e_i$ is the $i$th unit vector. We use the Euclidean norm unless
a subscript specifies another norm.

\begin{definition}[Diminishing returns]
A function $F:Q\to\RR$ is \emph{DR-submodular} if for all $x\le y$
in $Q$, all $i$, and all $h\ge0$ with $y+he_i\in Q$,
\[
 F(x+he_i)-F(x)\ge F(y+he_i)-F(y).
\]
For $C^1$ functions this is equivalent to
$\nabla F(x)\ge\nabla F(y)$ whenever $x\le y$. We abbreviate
DR-submodular to DR.
\end{definition}
We take $C^1$ on the closed cube to include continuity of the
derivatives up to the boundary, with one-sided derivatives there.
The equivalence follows by taking difference quotients and, in
the other direction, integrating each partial derivative. For
$C^2$ functions the condition is equivalent to entrywise
nonpositivity of the Hessian, including the diagonal.

\begin{lemma}[Two consequences of diminishing returns]\label{lem:dr}
A $C^1$ DR function is concave on each segment whose endpoints
are comparable. If $A$ is entrywise nonnegative and $b+Az$ lies
in $Q$ throughout a second cube, then $z\mapsto F(b+Az)$ is
$C^1$ and DR on that cube.
\end{lemma}
\begin{proof}
Orient the segment from the smaller endpoint $x$ to the larger
endpoint $y$. Its directional derivative
$\ip{\nabla F(x+t(y-x))}{y-x}$ is nonincreasing in $t$.
For the second assertion, $z\le z'$ implies $b+Az\le b+Az'$.
Multiplication by $A^{\mathsf T}$ preserves the resulting order of
the two gradients.
\end{proof}

\begin{definition}[Feasible region and objective]
A set $K\subseteq Q$ is \emph{down-closed} if $x\in K$ and
$\zero\le y\le x$ imply $y\in K$. We assume $K$ is nonempty,
compact, convex and down-closed. Given a fixed nonnegative $C^1$
DR function $F$ on $Q$, our objective is to maximize $F$ over $K$.
We allow $F(\zero)>0$ and impose no monotonicity assumption.
\end{definition}

\paragraph{Query model.}
We use the offline oracles of Aggarwal and Du~\cite[Section~3.1]{AD}.
At any $y\in Q$, including $y\notin K$, we may query the exact
value $F(y)$ or the exact full gradient $\nabla F(y)$.
Each is one objective query. The lower bound holds even if a
single query returns both. A linear maximization oracle (LMO)
for $K$ returns a point of $\arg\max_{v\in K}\ip{c}{v}$ for any
$c\in\RR^n$. No projection oracle, bound on the gradient or
smoothness parameter is supplied. We count exact real arithmetic
operations, comparisons, fair coin flips and oracle calls at unit cost. Reading or
processing all coordinates of a returned vector takes linear time.
The finite rational programs are solved in the bit model.

\paragraph{Solution and approximation ratio.}
The output is a feasible fractional point $X\in K$. For
$\alpha\in[0,1]$ an $\alpha$-approximation satisfies
$\EE F(X)\ge\alpha\OPT$ on every instance, where
$\OPT=\max_{o\in K}F(o)$ and the expectation is over the
algorithm's random choices. For a deterministic algorithm the
condition is $F(X)\ge\alpha\OPT$. A subscript $\eps$ or $N$ on
$O(\cdot)$ allows the implicit constant to depend on that parameter
alone. We distinguish a polynomial bound for each fixed accuracy
from a bound polynomial jointly in $n$ and $1/\eps$.

\subsection{Discrete submodular maximization and its continuous relaxation}\label{sec:discrete-model}

Given a nonnegative submodular function $f$ on a ground set $E$ of
size $n$ and a nonempty family $\mathcal F\subseteq 2^E$ of feasible sets, we
seek a set $S\in\mathcal F$ maximizing $f(S)$. We will relax the
constraint to a down-closed convex set and extend $f$ to a DR function
on the cube. To turn a fractional approximation into a discrete one,
we must implement the algorithm using set queries and round its
output to a feasible set.

\paragraph{Marginal values.}
Write $S+i=S\cup\{i\}$ and $S-i=S\setminus\{i\}$.
Submodularity of $f:2^E\to\RR_{\ge0}$ means that
\[
 f(S+i)-f(S)\ \ge\ f(T+i)-f(T)
 \qquad (S\subseteq T\subseteq E,\ i\notin T).
\]
Equivalently, $f(A)+f(B)\ge f(A\cup B)+f(A\cap B)$ for all $A,B$.
Indeed, insert the elements of $A\setminus B$ in the same order
starting from $A\cap B$ and from $B$, and sum the marginal inequalities.
Conversely take $A=S+i$ and $B=T$. Monotonicity would additionally
require every insertion gain to be nonnegative. We use nonnegativity
of the \emph{values} throughout, including on infeasible sets.
Subtracting $f(\varnothing)$ could destroy this assumption.

\paragraph{Constraints and their convex relaxations.}
Write $\one_S$ for the indicator of $S$ and $x(A)=\sum_{i\in A}x_i$.
For each constraint below we give a relaxation $K\subseteq[0,1]^E$
such that $\one_S\in K$ if and only if $S\in\mathcal F$.

\begin{itemize}[leftmargin=1.8em]
\item \emph{Cardinality.} We may choose at most $k$ elements, where
$0\le k\le n$ is an integer. The relaxation is
\[
 K=\{x\in[0,1]^E:x(E)\le k\}.
\]
\item \emph{Matroid.} The feasible sets are the independent sets
$\cI$ of a matroid $\mathcal M=(E,\cI)$. The family $\cI$ is nonempty,
closed under taking subsets and satisfies augmentation. If $I,J\in\cI$
and $|I|<|J|$, then $I+i\in\cI$ for some $i\in J\setminus I$.
The rank $r(A)$ is the largest size of an independent subset of $A$.
An independent set of size $r(E)$ is a base. We use the independent-set
polytope
\[
 K=P=\operatorname{conv}\{\one_I:I\in\cI\}
     =\{x\in[0,1]^E:x(A)\le r(A)\text{ for all }A\subseteq E\},
\]
where the last equality is Lemma~\ref{lem:matpoly}. In a partition
matroid the ground set is divided into blocks, each with its own
cardinality bound. In a public partition matroid the algorithm knows
the blocks and bounds. A single block with bound $k$ gives the uniform
matroid of rank $k$, recovering the cardinality constraint above.

\item \emph{Knapsacks.} Given nonnegative rational weights $w_{ri}$
and budgets $B_r$, a set $S$ is feasible if
$\sum_{i\in S}w_{ri}\le B_r$ for every $r=1,\ldots,d$. We use the
linear relaxation
\[
 K=\Bigl\{x\in[0,1]^E:\sum_{i\in E}w_{ri}x_i\le B_r
                         \text{ for }r=1,\ldots,d\Bigr\}.
\]
\end{itemize}
All three regions are compact convex polytopes containing $\zero$.
They are down-closed because decreasing a coordinate preserves every
displayed upper bound. Linear maximization over them reduces to
selecting up to $k$ elements of largest positive weight, matroid
greedy optimization (Lemma~\ref{lem:matpoly}), or linear programming,
respectively.

\paragraph{Discrete query model and solution.}\label{sec:query-model}
The value oracle returns $f(S)$ exactly for any $S\subseteq E$,
including infeasible sets. For a matroid, an independence oracle
reports whether $S\in\cI$. Cardinality bounds, knapsack weights and
budgets are given explicitly. Queries may depend on earlier answers,
and the algorithm need not query the value of its output. We use the
unit costs of Section~\ref{sec:dr-model} and count value and independence
queries separately. For knapsacks, running time also accounts for the
encoding length of the weights and budgets. The lower bound in
Section~\ref{sec:set-hard} counts only value queries.

Write $\OPT=\max_{S\in\mathcal F}f(S)$. An $\alpha$-approximation must
return a feasible set $I$ with $f(I)\ge\alpha\OPT$ in the deterministic
case and $\EE f(I)\ge\alpha\OPT$ in the randomized case, on every fixed
instance. For the query lower bounds we require almost sure termination
and a feasible output. The constraint oracles reveal no hidden data
about the objective.

\paragraph{The multilinear extension.}
For $y\in[0,1]^E$, let $R_y$ contain each element $i$ independently
with probability $y_i$. The multilinear extension of $f$ is
\[
 F(y)=\EE f(R_y)
     =\sum_{S\subseteq E} f(S)\prod_{i\in S}y_i
                                    \prod_{i\notin S}(1-y_i).
\]
Conditioning on all choices except that of $i$ makes $F$ affine in
$y_i$ and gives
\begin{equation}\label{eq:marginal}
 \partial_i F(y)=\EE\big[f(R_y+i)-f(R_y-i)\big].
\end{equation}
Increasing $y_j$ for $j\ne i$ puts more weight on sets containing $j$,
where the marginal gain of $i$ is weakly smaller by submodularity.
Since $\partial_i F$ is independent of $y_i$, it is nonincreasing in
every coordinate. Thus $F$ is a nonnegative, smooth DR function.
Moreover, $F(\one_S)=f(S)$ for every $S$, so each of the three
constraints gives a continuous problem of Section~\ref{sec:dr-model}
with
\[
 \OPT_{\mathrm{frac}}:=\max_{y\in K}F(y)
 \ \ge\ \max_{S\in\mathcal F}F(\one_S)=\OPT .
\]

\paragraph{Rounding for matroids and cardinality constraints.}
Even when $y\in K$, the independent draw $R_y$ can be infeasible.
For instance, under a cardinality bound of one, $y=(1/2,1/2)$ is
feasible but $R_y$ selects both elements with probability $1/4$.
For a matroid, $y\in P$ means that some distribution on independent
sets has marginals $y$. The choice of distribution matters.
Ageev and Sviridenko~\cite{AS04} introduced pipage rounding, which
C\u{a}linescu et al.~\cite{CCPV} applied to monotone submodular
maximization under a matroid constraint. For a possibly nonmonotone
$f$, Vondr\'ak's extended pipage rounding~\cite[arXiv version,
Lemma~B.3]{V} takes any $y\in P$ and returns an independent set $I$
with $\EE f(I)\ge F(y)$.

Our randomized algorithm uses the swap rounding of Chekuri,
Vondr\'ak and Zenklusen~\cite{cvz}. Given a decomposition of $x\in P$
into independent sets and a target $0\le y\le x$, Lemma~\ref{lem:swap}
combines swap rounding with thinning to return an independent set $I$
with marginals $y$ and $\EE f(I)\ge F(y)$. Taking $x=y$ shows that
$F(y)\le\OPT$ throughout $P$, hence $\OPT_{\mathrm{frac}}=\OPT$.

Consequently, if a fractional algorithm returns $Y\in P$ with
$\EE F(Y)\ge\alpha\OPT_{\mathrm{frac}}$ and supplies such a
decomposition for each output, conditional rounding gives
\[
 \EE f(I)\ \ge\ \EE F(Y)\ \ge\ \alpha\OPT_{\mathrm{frac}}
             \ \ge\ \alpha\OPT .
\]
This transfers the full ratio to matroids, including cardinality
constraints.

\paragraph{Rounding for knapsacks.}
The knapsack relaxation can have a strictly larger optimum. With two
items of weight two, budget three and $f(S)=|S|$, the point
$(1,1/2)$ has value $3/2$, while every feasible set has value at most
one. For a fixed number of knapsacks, Kulik, Shachnai and
Tamir~\cite[Theorem~2.6]{KST} combine enumeration with randomized
rounding. An $\alpha$-approximation for the multilinear relaxation
on the resulting residual instances yields an $(\alpha-\eps)$-approximation
for the discrete problem for every fixed $\eps>0$.

\paragraph{Implementing the continuous algorithm with set queries.}
The discrete oracle supplies neither $F(y)$ nor $\nabla F(y)$ at a
general fractional point. By \eqref{eq:marginal}, one draw of $R_y$
and at most $n+1$ set queries give unbiased estimates of both.
Query $f(R_y)$ and, for each $i$, the value after toggling $i$.
Section~\ref{sec:rand} uses these marginal estimates in projected
ascent and maintains the decomposition needed for rounding.
The deterministic algorithm in Section~\ref{sec:det} uses the same
LP multipliers to construct explicit distributions of polynomial
support and rounds the best one by Lemma~\ref{lem:rounddet}.
Section~\ref{sec:knapsack} reduces a fixed number of knapsacks to
partition matroids, preserving determinism and losing an arbitrarily
small additive term in the approximation ratio.

\section{An upper bound on the approximation ratio}\label{upper}

We prove Theorem~\ref{thm:continuous-hard} and the corresponding
lower bound on value queries for a single matroid constraint.
The discrete lower bound holds even for public partition matroids.
We start with explicit down-closed polytopes. Each objective query may specify any point
of the cube and returns both the value and the full gradient. To
conceal a partition from these queries we adapt the symmetry-gap
method of Vondr\'ak~\cite{V}. Aggarwal and Lu~\cite[Lemma~6.2]{AL}
establish hardness for exact value and gradient queries starting
from a group-invariant multilinear objective. Here we use a
differential condition on pairs of variables. This condition
allows us to make two objectives agree on a neighborhood of the
diagonal while retaining a large value at a hidden feasible point.

\subsection{The hidden partition}

\begin{definition}[Hidden partition]\label{def:hidden}
Fix $k\ge1$ and $q\in(\QQ\cap(0,1))^k$. Let $m$ be a common multiple
of the denominators of the $q_i$, and let $n=km$. Partition the
coordinates into public blocks $E_1,\ldots,E_k$ of size $m$.
The feasible region is
\[
 K=\left\{y\in[0,1]^n:\ \sum_{j\in E_i}y_j\le q_i m
                              \ \text{for }1\le i\le k\right\}.
\]
Independently in each block, choose a uniformly random set
$A_i\subseteq E_i$ of $q_i m$ marked coordinates and put
$B_i=E_i\setminus A_i$. For $y\in[0,1]^n$ write
\[
 u_i=\frac{\sum_{j\in A_i} y_j}{q_i m},\qquad
 v_i=\frac{\sum_{j\in B_i} y_j}{(1-q_i)m},\qquad
 w_i=\frac{\sum_{j\in E_i} y_j}{m}=q_i u_i+(1-q_i)v_i .
\]
Set $x(y)=(u,v)$. For arbitrary $(u,v)\in[0,1]^{2k}$ write
$w_i=q_i u_i+(1-q_i)v_i$, $\diag w=(w,w)$ and
$\Pi(u,v)=\diag w$.
\end{definition}

The polytope $K$ is nonempty, compact, convex and down-closed.
To maximize a linear objective over $K$, in each block set to one
the coordinates with the largest positive coefficients, up to
$q_i m$ of them, and set the rest to zero. This is optimal by
transferring mass to larger coefficients within each block.
Breaking ties by index gives a linear optimization oracle
independent of the marks. The hidden vector $y^\star$ equal to one
on the marked coordinates and zero elsewhere belongs to $K$ and
satisfies $x(y^\star)=e=(\one,\zero)$. For each fixed
$y$ independent of the marks we have
$\EE u_i=\EE v_i=w_i$.

\begin{lemma}[Adaptive value and gradient queries]\label{lem:adaptive}
For the distribution in Definition~\ref{def:hidden}, let $J,J_*$
be nonnegative $C^2$ DR functions on $[0,1]^{2k}$ with
$J_*(e)=J(e)>0$ and $J_*\le\max J$. Suppose that for some $\tau>0$,
\begin{equation}\label{eq:agreement}
 J_*(x)=J(\Pi x)\qquad\text{whenever }\|x-\Pi x\|_2<\tau .
\end{equation}
Define the hidden and reference objectives by
\[
 F(y)=J_*(x(y)),\qquad F_0(y)=J(\Pi x(y))=J(\diag w).
\]
Both objectives are nonnegative $C^2$ DR functions. Let $Q_{\rm ref}$ be the
number of objective queries on $F_0$ made by a randomized algorithm
that terminates almost surely and returns a point in $K$. If the
algorithm guarantees ratio $c$ on every hidden instance, then
\begin{equation}\label{eq:adaptive-bound}
 cJ(e)\le \max_{0\le w\le q}J(\diag w)
       +2k(\EE_{\rm ref} Q_{\rm ref}+1)e^{-\zeta^2m/2}\max J,
 \qquad
 \zeta=\frac{\tau\min_i\min(q_i,1-q_i)}{\sqrt{2k}} .
\end{equation}
\end{lemma}

The first term is the optimum of $F_0$ on $K$. The second bounds
the contribution of runs in which a query or the final output
leaves the region of agreement. It suffices to analyze the run on
$F_0$, since the two runs with the same random bits coincide until
the first differing answer.

\begin{proof}
The maps $y\mapsto x(y)$ and $x\mapsto\Pi x$ are linear with
nonnegative entries. Composition with either map preserves the
entrywise nonpositivity of the Hessian. This proves the DR claim.
The hidden optimum is at least $F(y^\star)=J(e)$. Feasibility is
equivalent to $w\le q$, and any such $w\ge0$ is realized by setting
$y_j=w_i$ for $j\in E_i$. Thus $\max_K F_0=\max_{0\le w\le q}J(\diag w)$.

Fix any $y\in[0,1]^n$, possibly infeasible. Write
$t_i=\sum_{j\in E_i}y_j$ and $X_i=\sum_{j\in A_i}y_j$.
Expose the $q_i m$ marked coordinates of block $i$ successively,
without replacement. The conditional expectation of $X_i$ starts
at $q_i t_i$ and ends at $X_i$. Its next increment has conditional
mean zero and lies in $[-1,1]$. Indeed, for two possible next draws
$j,j'$, pair the completions by interchanging $j$ and $j'$.
The final sums differ by at most $|y_j-y_{j'}|\le1$. Hence all
possible next conditional means lie in an interval of length at most one.
For each increment $Z$ the chord on $[-1,1]$ gives a conditional
bound $\EE[e^{tZ}\mid\text{past}]\le\cosh(t)\le e^{t^2/2}$, the
last inequality following from $(2j)!\ge2^j j!$.
Iterating and applying the exponential tail bound with
$t=\pm\zeta$ and $q_i m\le m$ gives
\[
 \Pr(|X_i-q_i t_i|\ge\zeta m)\le2e^{-\zeta^2 m/2}.
\]
Since $u_i-w_i=(X_i-q_i t_i)/(q_i m)$ and
$v_i-w_i=-(X_i-q_i t_i)/((1-q_i)m)$, deviations strictly below
$\zeta m$ in all blocks imply that both $|u_i-w_i|$ and $|v_i-w_i|$
are strictly less than $\tau/\sqrt{2k}$.
Thus $\|x(y)-\Pi x(y)\|_2<\tau$. This strict inequality persists
on a relative neighborhood of $y$ in the cube, so \eqref{eq:agreement}
gives
\[
           F(y)=F_0(y),\qquad \nabla F(y)=\nabla F_0(y).
\]
At a boundary point the gradient identity follows by continuity
from the interior. The failure probability for a fixed point is
at most $2k e^{-\zeta^2m/2}$ by a union bound over the blocks.

If $\EE_{\rm ref} Q_{\rm ref}=\infty$, the bound is immediate. Otherwise fix
the algorithm's random bits independently of the marks, restricting
to the probability-one event that its run on $F_0$ terminates.
The reference objective and the linear optimization oracle are
independent of the marks. This fixes all $Q_{\rm ref}$ query points and
the output of the reference run independently of the marks. Include
the output as an additional point even if it was never queried.
A union bound over these $Q_{\rm ref}+1$ points gives a failure probability
of at most $2k(Q_{\rm ref}+1)e^{-\zeta^2m/2}$. Outside this event, induction
on the queries shows that the run on $F$ with the same random bits
has the same transcript, output and output value.

On the event of agreement the output value is at most
$\max_{0\le w\le q}J(\diag w)$ by feasibility. On failure it is at
most $\max J$. Averaging over the random bits and the marks gives
\eqref{eq:adaptive-bound}, since the expected output value on each
hidden instance is at least $cJ(e)$.
\end{proof}

\subsection{The balance condition and the threshold}

Fix $k,q,J,J_*$ and $\tau$. If $\EE_{\rm ref}Q_{\rm ref}+1=\exp(o(m))$,
letting $m$ tend to infinity in \eqref{eq:adaptive-bound} gives
\[
                 c\le\frac{\max_{0\le w\le q}J(\diag w)}{J(e)} .
\]
We now derive a condition on $J$ that allows us to construct $J_*$
satisfying \eqref{eq:agreement} while preserving diminishing returns
and the value at $e$.

Write $J_0=J\circ\Pi$. When $x(y)=\diag w$ is an interior diagonal
point, the partial derivatives of $y\mapsto J(x(y))$ with respect
to a marked and an unmarked coordinate of block $i$ are, respectively,
\[
 \frac{J_{u_i}(\diag w)}{q_i m}
 \qquad\text{and}\qquad
 \frac{J_{v_i}(\diag w)}{(1-q_i)m}.
\]
These agree precisely when the derivative of $J$ in the direction
$(1-q_i,-q_i)$ in the $i$th pair vanishes. This direction preserves
the public mean $w_i$. Imposing the equality in every block makes
$\nabla J=\nabla J_0$ on the diagonal, including its boundary by
continuity. Since the algorithm may query infeasible points, we impose
the condition on the entire diagonal.

\begin{definition}[Balanced test]\label{def:upper}
Fix $k\ge1$ and $q=(q_1,\ldots,q_k)\in(\QQ\cap(0,1))^k$.
On $[0,1]^{2k}$ put $w_i=q_i u_i+(1-q_i)v_i$ and
$\Pi(u,v)=\diag w$. A test $J$ is a polynomial with rational coefficients,
strictly positive on the cube, with every Hessian entry strictly negative
there, including the diagonal entries. It is balanced if
\begin{equation}\label{balance}
 (1-q_i)J_{u_i}(\diag w)=q_iJ_{v_i}(\diag w)
 \qquad(1\le i\le k,\ w\in[0,1]^k).
\end{equation}
Define
\begin{equation}\label{score}
 \score(q,J)=\frac{\max_{0\le w\le q}J(\diag w)}{J(e)},\qquad
 \boxed{ \chi=\inf_{k,q,J}\score(q,J) }
\end{equation}
over all such balanced tests. The corner $e=(\one,\zero)$ will be called
the witness.
\end{definition}

The numerator is the reference optimum. The denominator is the
value attained at $y^\star$ on the hidden instance and hence a lower
bound on its optimum. The strict inequalities in
Definition~\ref{def:upper} allow us to modify $J$ near the diagonal
without violating diminishing returns.

\begin{lemma}[Hardness and rational approximation]\label{hard}
Fix a balanced test of Definition~\ref{def:upper}. Every algorithm
guaranteeing a ratio strictly above its score requires exponentially
many objective queries in expectation on some instances of arbitrarily
large dimension. For fixed rational densities the infimum of scores is unchanged
if $J$ is allowed to be $C^3$, real, nonnegative and DR with
\eqref{balance} and $J(e)>0$.
\end{lemma}
\begin{proof}
\textbf{Step 1. Exact agreement on a neighborhood.}
Here and below $\mathfrak c$ denotes a finite bound that may
change from one estimate to the next. For a balanced test $J$,
put $J_0=J\circ\Pi$.
Both $J,J_0$ have every Hessian entry at most $-\nu$ for a common
$\nu>0$. Indeed the cube is compact and the columns of $\Pi$ are
nonnegative with positive column sums, so this follows for $J_0$ from
$\Pi^{\mathsf T}(\nabla^2J)(\Pi x)\Pi$.
Set $D=J-J_0$, $s=\|(I-\Pi)x\|_2$. Since $\Pi^2=\Pi$, $D$ vanishes
on the diagonal. There, the two derivatives of $J_0$ for pair $i$
are $q_i(J_{u_i}+J_{v_i})$ and $(1-q_i)(J_{u_i}+J_{v_i})$, which
equal those of $J$ by \eqref{balance}. Bounded second derivatives
and integration on the segment from $\Pi x$ to $x$ therefore give
$|D|\le \mathfrak c s^2$ and $\|\nabla D\|_2\le \mathfrak c s$.

We use a smooth increasing step $h$ that is zero on $(-\infty,0]$
and one on $[1,\infty)$. To construct it, normalize
$\exp(-1/(1-t^2))$ on $|t|<1$, extended by zero elsewhere, to a
probability density. All derivatives vanish at the boundary since
each is the exponential times a rational function and $y^k e^{-y}\to0$
as $y\to\infty$ for each fixed $k$. Translate and rescale the density
to $[0,1]$ and take its cumulative integral.

Fix $0<R<\|(I-\Pi)e\|_2$. Put
$\lambda=h(1+\log(s/R)/T)$ for $s>0$, with $\lambda=0$ at $s=0$,
where $T\ge1$. On $Re^{-T}<s<R$, differentiating $s^2$ gives
$|\partial_i s|\le \mathfrak c$ and $|\partial_{ij}s|\le \mathfrak c/s$.
Consequently $|\lambda_i|\le \mathfrak c/(Ts)$ and
$|\lambda_{ij}|\le \mathfrak c/(Ts^2)$. For $J_*=J_0+\lambda D$ the Hessian
is the convex combination of the two Hessians plus entries
$\lambda_iD_j+\lambda_jD_i+\lambda_{ij}D=O(1/T)$, with constants
independent of $T$. Take $T$ large enough that the latter bounds
are below $\nu/2$. Thus $J_*$ is DR, is positive, is at most $\max J$,
equals $J_0$ for $s\le R e^{-T}$ and equals $J$ at $e$.
The cutoff is $C^\infty$ away from $s=0$ and is constant on
a neighborhood of that set. Since $J,J_0$ are polynomials,
both $J_*$ and its composition with $x(y)$ are $C^\infty$.

\textbf{Step 2. Application to adaptive queries.}
Apply Lemma~\ref{lem:adaptive} with $\tau=Re^{-T}$. For
$c>\score(q,J)$, rearranging \eqref{eq:adaptive-bound} gives
\[
 \EE_{\rm ref}Q_{\rm ref}+1\ \ge\
 \frac{(c-\score(q,J))J(e)}{2k\max J}\,e^{\zeta^2m/2}.
\]
The prefactor and $\zeta$ are positive and independent of $m$.
The reference instance itself is a valid input. Since $n=km$ and
$k$ is fixed, the expected query count on this input is exponential
in $n$, even with unlimited local computation and linear optimization
queries.

\textbf{Step 3. Rational certificates suffice.}
For $C^3$ functions $J$ as in the second assertion put $s_0=\sum_i w_i$.
Add an arbitrarily small positive multiple of
$1+(2k+1)s_0-s_0^2$. This is at least one on the cube, has strictly
negative Hessian entries since each coefficient of $s_0$ is positive,
and obeys \eqref{balance} since it depends only on $w$. Call the
perturbed function $J_1$.

For a smooth function on a closed box we take derivatives continuous
up to its faces. Write $\|U\|_{C^j}$ for the largest supremum of all
absolute partial derivatives through order $j$, including the function.
To approximate in $C^3$, use for $m\ge3$ the polynomial
$\EE J_1(X/m)$ with independent coordinates
$X_i\sim{\rm Bin}(m,x_i)$, the sums of $m$ independent indicator
variables of means $x_i$. Write $\delta_i$ for the unscaled forward
difference with step $1/m$ and $(m)_j=m(m-1)\cdots(m-j+1)$, with
$(m)_0=1$. For a tuple of nonnegative integers $\alpha$ of total order
$|\alpha|\le3$, differentiating gives
\[
 \left(\prod_i(m)_{\alpha_i}\right)
 \EE\left[\prod_i\delta_i^{\alpha_i} J_1(Y/m)\right],
 \qquad Y_i\sim{\rm Bin}(m-\alpha_i,x_i)\text{ independently}.
\]
Here the product of differences denotes composition. The identity
follows by differentiating the binomial weights of degree $l$, each
derivative being $l$ times the previous-index weight minus $l$ times
the same-index weight of degree $l-1$ (out-of-range weights vanish).
By successive integrations, $m^{|\alpha|}$ times the difference is an
average of $\partial^\alpha J_1$ at points within $3/m$ in sup norm
of $Y/m$. Also $\EE(Y_i/m)$ differs from $x_i$ by at most $3/m$,
and $\var(Y_i/m)\le 1/(4m)$. For each fixed positive distance, bounding
the tail by the mean square divided by the squared distance shows that
these arguments concentrate uniformly at $x$. Uniform continuity,
boundedness and $\prod_i(m)_{\alpha_i}/m^{|\alpha|}\to1$ prove
uniform convergence for every derivative through order three.
Approximate coefficients by rationals at each fixed degree with
arbitrarily small further $C^3$ error, possible since the finitely many
monomials have bounded derivatives.

For such an approximant $P$ apply the correction
\begin{equation}
 \mathcal R(P)=P-\sum_i(u_i-v_i)
 [(1-q_i)P_{u_i}-q_iP_{v_i}](\diag w).
 \label{repair}
\end{equation}
Writing $\mathcal B_i=(1-q_i)\partial_{u_i}-q_i\partial_{v_i}$,
we have $\mathcal B_i w_j=0$ and
$\mathcal B_i(u_j-v_j)=\one_{\{i=j\}}$. Thus balance holds exactly.
The product and chain rules for the fixed linear substitution give
$\|\mathcal R(P)-J_1\|_{C^2}\le \mathfrak c_{k,q}\|P-J_1\|_{C^3}$, since
$\mathcal R(J_1)=J_1$. The correction preserves rational coefficients.
Choose the approximation error small compared with the strict
positivity and curvature margins. As the initial perturbation and
the approximation errors tend to zero, scores converge since the
diagonal maximum changes by at most the uniform error and $J(e)>0$.
The reverse inequality follows since every balanced test belongs to
this $C^3$ class.
\end{proof}

To bound the range of $\chi$, take
$k=1$ and $q_1=1/2$. The nonnegative DR function
$J(u,v)=u(1-v)+v(1-u)$ satisfies \eqref{balance}, has $J(e)=1$ and
satisfies $\max_{0\le w\le1/2}J(w,w)=1/2$.
By Lemma~\ref{hard}, balanced tests therefore exist and
$0\le \chi\le1/2$.

\begin{proof}[Proof of Theorem~\ref{thm:continuous-hard}]
Fix $\eps>0$ and put $c=\chi+\eps$. By \eqref{score}, choose a
balanced test $(q,J)$ with $\score(q,J)<c$. Keep the test fixed and
let the block size $m$ grow through common multiples of the denominators
of the $q_i$. By Lemma~\ref{hard}, a randomized $c$-approximation
requires exponentially many objective queries in expectation on some
of these instances. The polytope is public and independent of the
marks, so the bound holds even with unlimited linear maximization
queries. Since $k$ is fixed once the test is chosen, the bound is
$\exp(\Omega_\eps(n))$ for arbitrarily large $n=km$.
\end{proof}

\subsection{Restriction to a public partition matroid}\label{sec:set-hard}
The hidden and reference functions in Lemma~\ref{lem:adaptive} give
set functions
\[
 f(S)=F(\one_S),\qquad f_0(S)=F_0(\one_S)
\]
on the same ground set of $km$ coordinates. Both are nonnegative
and submodular. Indeed, inserting an element adds its unit vector,
so the DR increment inequality at indicators gives the submodular
marginal inequality. The feasible indicators are exactly the
independent sets of the public partition matroid with block capacities
$q_i m$. In particular the marked set $O=\bigcup_i A_i$ is feasible
and $f(O)=J(e)$.

A set algorithm can be run by making one continuous value query
at an indicator for each of its set queries and answering independence
queries from the public counts. Its output is also an indicator.
The proof of Lemma~\ref{lem:adaptive} needs only the guarantee that
the expected hidden value is at least $cJ(e)$. This follows from a
ratio $c$ against the \emph{discrete} optimum by the marked witness.
The reference value of any feasible indicator is at most the
continuous reference optimum. Thus \eqref{eq:adaptive-bound} holds
with $Q_{\rm ref}$ equal to the number of queries to $f_0$. For
every fixed test with score below $c$, the same rearrangement as
in Lemma~\ref{hard} gives the exponential lower bound on set queries.
In this argument the continuous hidden objective need not equal
the multilinear extension of its vertex values.

Choosing a test of score below $\chi+\eps$ as in the proof of
Theorem~\ref{thm:continuous-hard} gives the same
$\exp(\Omega_\eps(n))$ lower bound for expected set value queries.

\section{The primal and dual LPs for one-step comparisons}\label{sec:dual}

Section~\ref{upper} bounds the approximation ratio by $\chi$. We now
seek a comparison that, at every feasible point, provides either a
high-value candidate or a direction of progress toward an optimum.
We maximize the coefficient in this comparison over distributions
of rules. The dual assigns weights to finitely many comparisons
and bounds their weighted sum uniformly over all rules. This
requirement forces the balance equations of Section~\ref{upper}.

\subsection{One-step comparisons and projected ascent}\label{sec:ascent}

We use the comparison of Aggarwal and Du~\cite[Section~3.2]{AD}
with the value of a single recovered point replaced by the expected
value of a distribution of feasible points. We absorb the coefficient
of the linear term into the direction.

\begin{definition}[One-step comparison]\label{def:step}
Let $K\subseteq[0,1]^n$ be nonempty, compact, convex and down-closed,
and let $F$ be a nonnegative $C^1$ DR function on the cube. At
$x\in K$, let $A_F(x)$ be the expected value of a feasible candidate
and let $g_F(x)\in\RR^n$. They give a one-step comparison with
coefficient $\alpha$ and error $e\ge0$ if
\begin{equation}\label{eq:outer}
 \alpha F(o)\le A_F(x)+\ip{g_F(x)}{o-x}+e
 \qquad (o\in K).
\end{equation}
The same candidate distribution and direction must work for every
comparison point $o$.
\end{definition}

Fix an optimal point $o$ for the analysis. If $A_F(x)<\alpha\OPT-e$,
then $\ip{g_F(x)}{o-x}>0$. A sufficiently short step along $g_F(x)$
therefore decreases the squared distance to $o$. The update uses
only the direction and a projection onto $K$. The following lemma
bounds the cumulative effect of estimating the direction and
computing the projection approximately.

\begin{lemma}[Projected ascent]\label{lem:ascent}
Let $K\subseteq[0,1]^n$ be nonempty, compact and convex.
Start at any $x_1\in K$. Given the history through $x_t$, let
$\widehat g_t$ have conditional mean $g_t$ and conditional second moment
$\EE_t\|\widehat g_t\|_2^2\le G^2$. For $\eta>0$ and $\gamma\ge0$, choose
$x_{t+1}\in K$ within Euclidean distance $\gamma$ of the projection of
$x_t+\eta\widehat g_t$ onto $K$. For every fixed $o\in K$,
\[
 \frac1T\sum_{t=1}^T\EE\ip{g_t}{o-x_t}
 \le \frac{n}{2\eta T}+\frac{\eta G^2}{2}
       +\frac{2\sqrt n\,\gamma+\gamma^2}{2\eta}.
\]
\end{lemma}
\begin{proof}
For $d=x_t+\eta\widehat g_t$ and its projection $p$, differentiating
$\|d-z\|^2$ from $p$ toward $o$ gives $\ip{d-p}{o-p}\le0$.
Consequently $\|p-o\|^2\le\|d-o\|^2$. Since $\|p-o\|\le\sqrt n$,
\[
 \|x_{t+1}-o\|^2\le\|x_t-o\|^2-2\eta\ip{\widehat g_t}{o-x_t}
 +\eta^2\|\widehat g_t\|^2+2\sqrt n\,\gamma+\gamma^2 .
\]
Take conditional expectations, sum, and use $\|x_1-o\|^2\le n$.
\end{proof}

Taking $g_t=g_F(x_t)$ and an optimal $o$ in Lemma~\ref{lem:ascent},
then averaging \eqref{eq:outer}, gives
\[
 \frac1T\sum_{t=1}^T\EE A_F(x_t)
 \ge \alpha\OPT-e-
 \left(\frac{n}{2\eta T}+\frac{\eta G^2}{2}
       +\frac{2\sqrt n\,\gamma+\gamma^2}{2\eta}\right).
\]
This argument requires no concavity of $A_F$. If each candidate
distribution has finite support, the best point in the union of
these supports has value at least the average of the means on that run.

\subsection{A common distribution of rules}

\begin{definition}[Shared scalar functions]\label{def:rule}
Write $h[x]=(h(x_i))_{i=1}^n$ for a scalar function $h$ on $[0,1]$.
A rule $c=(\phi,\psi,a)$ consists of three such functions satisfying
\[
 0\le\phi(s)\le s,\qquad 0\le\psi(s)\le1,\qquad a(s)\in\RR .
\]
Let $\cC$ be the set of rules with the $\sigma$-algebra generated by
evaluations. We consider probability laws $\nu$ on $\cC$ for which
$\EE_\nu |a(s)|<\infty$ at each $s\in[0,1]$. A single draw from
$\nu$ specifies the three functions for all coordinates of $x$.
\end{definition}

The function $\phi$ specifies the candidate point $\phi[x]$.
Whenever $x\in K$, down-closure gives $\phi[x]\in K$.
The function $\psi$ specifies a common point at which to query
$\nabla F$. It may lie outside $K$, so we use access to the
objective on the full cube. The function $a$ assigns a signed
weight to each partial derivative. Coordinates with the same
$x_i$ receive the same weight, although their derivatives may differ.

For a distribution $\nu$ of rules, define
\[
 A_F(x)=\EE_\nu F(\phi[x]),\qquad
 (g_F(x))_i=\EE_\nu\big[a(x_i)\partial_i F(\psi[x])\big].
\]
We seek a single $\nu$ such that in every dimension, for every
nonnegative $C^1$ DR function $F$ on $[0,1]^n$,
\begin{equation}\label{eq:comparison}
 \alpha F(o)\le A_F(x)+\ip{g_F(x)}{o-x}
 \qquad (x,o\in[0,1]^n).
\end{equation}
The first moments in Definition~\ref{def:rule} suffice because each
partial of a fixed $F$ is bounded on the cube. Our constructions
also have jointly measurable evaluations. Restricting
\eqref{eq:comparison} to $x,o\in K$ gives \eqref{eq:outer} with
$e=0$. Thus the comparison itself is independent of the geometry
of the feasible region.

\subsection{The comparison LP and its finite-support dual}

A row $r=(n_r,F_r,x^r,o^r)$ specifies one comparison, with a
nonnegative $C^1$ DR function $F_r$ on $[0,1]^{n_r}$ and two
points $x^r,o^r$ in this cube. A column is a rule $c\in\cC$. Define
\begin{align*}
 b_r&=F_r(o^r),\qquad A_r(\phi)=F_r(\phi[x^r]),\\
 B_r(\psi,a)&=\sum_{i=1}^{n_r}a(x_i^r)(o_i^r-x_i^r)
                    \partial_i F_r(\psi[x^r]),\\
 M_{rc}&= A_r(\phi)+B_r(\psi,a).
\end{align*}
The entry $M_{rc}$ is the contribution of rule $c$ to the right
side of row $r$. Since the matrix is fixed, averaging over rules
makes the comparison linear in $\nu$. The primal maximizes the
coefficient guaranteed on all rows. The dual assigns nonnegative
weights $\lambda_r$ to finitely many rows and minimizes an upper
bound on the weighted value of every column.
\begin{equation}\label{eq:pd}
\begin{alignedat}{2}
 &\text{\textbf{Primal}} &&\text{\textbf{Dual}}\\
 P_*={}&\sup_{\alpha,\nu}\ \alpha
   &\qquad D_*={}&\inf_{t,\lambda}\ t\\
 &\int_{\cC}M_{rc}\,\dd\nu(c)\ge\alpha b_r\quad(\text{all }r),
   &&\sum_r\lambda_r M_{rc}\le t\quad(\text{all }c),\\
 &\nu(\cC)=1,\quad\nu\ge0,
   &&\sum_r\lambda_r b_r=1,\quad\lambda\ge0 .
\end{alignedat}
\end{equation}
Here $\alpha,t\in\RR$. The support of $\lambda$ can be any finite
set of rows. The normalization fixes the total comparator value
at one. The weights need not sum to one, and rows with $b_r=0$
are allowed.

\begin{lemma}[Weak duality and cancellation]\label{lem:cancel}
We have $P_*\le D_*$. For normalized nonnegative row weights of
finite support, the dual column inequalities are equivalent to
\begin{align}
 \sum_r\lambda_r A_r(\phi)&\le t &&(\text{all }\phi),\label{eq:cap}\\
 \sum_r\lambda_r B_r(\psi,a)&=0 &&(\text{all }\psi,a).\label{eq:cancel}
\end{align}
\end{lemma}
\begin{proof}
Use multipliers $\lambda_r\ge0$ for the comparison slacks and
$t\in\RR$ for the probability constraint. The Lagrangian equals
\[
 t+\alpha\Big(1-\sum_r\lambda_r b_r\Big)
   +\int_{\cC}\Big(\sum_r\lambda_rM_{rc}-t\Big)\,\dd\nu(c).
\]
Its supremum over free $\alpha$ and nonnegative finite measures with
the specified moments is finite exactly under the constraints on the
right of \eqref{eq:pd}. Indeed the coefficient of $\alpha$ must vanish,
and an arbitrarily large point mass detects a positive column coefficient.
For feasible choices on both sides, finite support justifies the calculation
\[
 \alpha=\alpha\sum_r\lambda_r b_r
 \le\int_{\cC}\sum_r\lambda_r M_{rc}\,\dd\nu(c)\le t .
\]
For fixed $\phi,\psi,a$, the rule $(\phi,\psi,\tau a)$ is admissible
for every $\tau\in\RR$. Its weighted column value is
\[
 \sum_r\lambda_r A_r(\phi)+\tau\sum_r\lambda_r B_r(\psi,a).
\]
The bound $t$ at $\tau=0$ gives \eqref{eq:cap}. A nonzero coefficient
of $\tau$ would violate that bound for some $\tau$, proving
\eqref{eq:cancel}. Conversely, the two conditions bound every
column by $t$.
\end{proof}

\subsection{Balance in the dual}

Cancellation is a condition on the weighted sum of the rows.
To express it in terms of one function, group all coordinates
with the same value $s=x_i^r$ across rows of positive weight.
For each $s$ introduce a pair $(u_s,v_s)$. Coordinate $i$ of
row $r$ uses a convex combination of that pair with weights
$o_i^r$ and $1-o_i^r$. More precisely, let
$S=\{x_i^r:\lambda_r>0,\ 1\le i\le n_r\}$ and put
\begin{equation}\label{eq:pair}
 z_i^r=o_i^r u_{x_i^r}+(1-o_i^r)v_{x_i^r},\qquad
 G(u,v)=\sum_{r:\lambda_r>0}\lambda_r F_r(z^r).
\end{equation}
For any $C^1$ function $J$ on these pairs write
\begin{equation}\label{eq:balance-residual}
 R_sJ(w)=(1-s)\partial_{u_s}J(\diag w)-s\partial_{v_s}J(\diag w).
\end{equation}
This expression measures the derivative in the direction
$(1-s,-s)$ of pair $s$, which preserves $su_s+(1-s)v_s$.

\begin{proposition}[Balance of a weighted collection of rows]\label{prop:dual-balance}
For nonnegative row weights of finite support, the function $G$
in \eqref{eq:pair} is nonnegative, $C^1$ and DR. The pair
$(t,\lambda)$ is dual feasible if and only if
\[
 G(e)=1,\qquad G(\diag w)\le t\quad(0\le w_s\le s,\ s\in S)
\]
and
\begin{equation}\label{eq:balance-derived}
 (1-s)\partial_{u_s}G(\diag w)=s\partial_{v_s}G(\diag w)
       \quad(s\in S,\ w\in[0,1]^S).
\end{equation}
\end{proposition}
\begin{proof}
Each map $(u,v)\mapsto z^r$ is linear with nonnegative entries and
takes the cube into the cube. If $(u,v)$ increases coordinatewise,
then $z^r$ increases and every component of $\nabla F_r(z^r)$ is
nonincreasing. By the chain rule, each component of $\nabla G$ is
a nonnegative linear combination of these components. This proves
the DR property, and nonnegativity and continuous differentiability
follow from the finite sum.

At $e=(\one,\zero)$, each $z^r$ equals $o^r$, so
$G(e)=\sum_r\lambda_r b_r$. At $\diag w$ with $w_s=\phi(s)$,
we have $G(\diag w)=\sum_r\lambda_r A_r(\phi)$. Every $w$ in the
stated box extends to an admissible $\phi$, proving the equivalence
of the bound on $G$ and \eqref{eq:cap}.

For the direction term, first take $w_s=\psi(s)$ in $(0,1)$ at
each label. Consider the path
\[
 u_s(h)=w_s+h(1-s)a(s),\qquad
 v_s(h)=w_s-hs\,a(s).
\]
In row $r$, a coordinate with $x_i^r=s$ moves at speed
\[
 \big[o_i^r(1-s)-(1-o_i^r)s\big]a(s)=(o_i^r-x_i^r)a(x_i^r).
\]
Differentiating \eqref{eq:pair} at $h=0$ in two ways gives
\[
 \sum_r\lambda_r B_r(\psi,a)
 =\left.\frac{\dd}{\dd h}G(u(h),v(h))\right|_{h=0}
 =\sum_{s\in S}a(s)R_sG(w).
\]
By continuity of the gradients, the first and last expressions
are equal also for $w$ on the boundary. For each $s$ we can set
$a(s)=1$ and $a(s')=0$ at every other label. The query $\psi$
can realize any $w\in[0,1]^S$. Hence \eqref{eq:cancel} is
equivalent to \eqref{eq:balance-derived}.
\end{proof}

For $0<s<1$, \eqref{eq:balance-derived} is \eqref{balance} with $s$
in place of $q_i$. When $s$ is rational, it is precisely the equation
for a hidden block of density $s$.
The candidate bound uses only the feasible diagonal, while the
derivative identity holds on the entire diagonal. This distinction
comes from the respective ranges of $\phi$ and $\psi$.

\subsection{Balanced tests as dual solutions}

The function $G$ in \eqref{eq:pair} need only be $C^1$ and may
have endpoint or irrational labels. To compare $D_*$ with $\chi$, we
start with a test in Definition~\ref{def:upper}. As a nonnegative
$C^1$ DR objective on the whole cube, the test itself can serve
as the objective in a comparison row.

\begin{lemma}[A balanced test yields one dual row]\label{lem:test-row}
For each test of Definition~\ref{def:upper}, there is a finite-support
dual solution of value at most its score, supported on a single row.
\end{lemma}
\begin{proof}
Let $J$ have densities $q_1,\ldots,q_k$. Use the row of dimension
$2k$ with $F_r=J$, $x^r=\diag q$ and $o^r=e$. In the coordinate
order $(u_1,v_1,\ldots,u_k,v_k)$ these points are
\[
 x^r=(q_1,q_1,\ldots,q_k,q_k),\qquad
 o^r=(1,0,\ldots,1,0).
\]
Give the row weight $\lambda_r=1/J(e)$ and every other row weight
zero. Since $b_r=J(e)>0$, the normalization holds. For any rule
$c=(\phi,\psi,a)$, the two coordinates of each pair use the same
query value and the same weight. Hence
\[
 B_r(\psi,a)=\sum_{i=1}^k a(q_i)
 \big[(1-q_i)\partial_{u_i}J(\diag\psi[q])
              -q_i\partial_{v_i}J(\diag\psi[q])\big]=0
\]
by \eqref{balance}. Moreover $0\le\phi[q]\le q$, so
\[
 \lambda_r M_{rc}
 =\frac{J(\diag\phi[q])}{J(e)}
 \le\frac{\max_{0\le w\le q}J(\diag w)}{J(e)}
 =\score(q,J).
\]
These identities hold even for repeated densities. Balance cancels
the direction term separately within each pair, and the candidate
bound applies to the whole box. Thus $t=\score(q,J)$ is feasible.
\end{proof}

Taking the infimum over balanced tests and applying
Lemma~\ref{lem:cancel} gives
\begin{equation}\label{eq:weak-limit}
                 P_*\le D_*\le \chi .
\end{equation}

\subsection{The comparison LP restricted to set functions}\label{sec:set-lp}
Let $\Pset,\Dset$ denote the values of \eqref{eq:pd} with rows
restricted to multilinear extensions of nonnegative submodular
set functions and comparators $o=\one_O$. The state $x$ still
ranges over the whole cube and the columns are unchanged.
Removing rows weakens the primal requirements. On the dual side,
any finite collection of the remaining rows is still available in
the original dual. Thus
\[
 P_*\le\Pset\le\Dset,\qquad D_*\le\Dset ,
\]
where $\Pset\le\Dset$ follows by the same weak duality
calculation as in Lemma~\ref{lem:cancel}. The row in
Lemma~\ref{lem:test-row} need not be multilinear. We now realize
the same test using a larger ground set.

\begin{lemma}[A balanced test yields a multilinear row]\label{lem:bernstein}
For each test of Definition~\ref{def:upper}, there is a finite-support
solution of the restricted dual supported on a single row and with
value at most the score of the test.
\end{lemma}
\begin{proof}
Fix the test $(q,J)$. Choose a sufficiently large common multiple $m$ of the denominators of
the $q_i$. Give each block $m$ elements, with $mq_i$ marked and
$m(1-q_i)$ unmarked. Let $x$ have coordinate $q_i$ throughout block
$i$ and let $O$ consist of the marked elements. Put $o=\one_O$. Index the $2k$ groups
of elements by $j$ and write $d_j$ for their sizes. Expand the fixed
polynomial $J$ in the tensor product Bernstein basis of these degrees,
\[
 J(z)=\sum_{0\le h\le d} b_h
   \prod_{j=1}^{2k}\binom{d_j}{h_j} z_j^{h_j}(1-z_j)^{d_j-h_j}.
\]
Set $f(A)=b_{h(A)}$ where $h(A)$ counts the elements of $A$ in each
group.

We verify the signs needed for a valid row. A univariate monomial
$z^\ell$ of fixed degree has coefficient
$\binom{h}{\ell}/\binom{d}{\ell}$ at index $h$ in degree $d\ge\ell$.
Indeed the expected number of selected $\ell$-subsets among $d$
independent trials is $\binom d\ell z^\ell$. Expanding the falling
factorials shows that the coefficient differs from $(h/d)^\ell$ by
$O_\ell(1/d)$ uniformly in $h$. Products and linearity give uniform
convergence of the coefficients of any fixed polynomial to its values
at the corresponding grid points as $\min_jd_j\to\infty$.
Strict positivity therefore gives $b_h>0$ for large $m$.
Differentiating the basis twice gives, in the reduced degrees,
$d_i d_j$ times a mixed forward difference of the coefficients for
$i\ne j$, or $d_i(d_i-1)$ times a pure second forward difference for
$i=j$. Applying the same approximation to the second derivatives of
$J$, all these differences are negative for sufficiently large $m$.
These are exactly the submodularity inequalities for two distinct
elements, possibly from the same group.

At probabilities constant on each group, taking expectations under
independent sampling recovers $J$ by the displayed expansion. In
particular $f(O)=J(e)$ and $F(\phi[x])=J(\diag\phi[q])$. At any
query $\psi[x]$, symmetry within each group and the chain rule give
the two types of element marginal in block $i$ as
\[
 \frac{J_{u_i}(\diag\psi[q])}{m q_i}
    =\frac{J_{v_i}(\diag\psi[q])}{m(1-q_i)} .
\]
Equality is precisely balance. All elements in the block have the
same weight $a(q_i)$, and the sum of $o_j-x_j$ within the block
is zero. Thus the gradient term vanishes. Give this row weight
$1/J(e)$ and take $t=\score(q,J)$. All column inequalities hold,
including when labels repeat.
\end{proof}

Taking the infimum over tests gives
\begin{equation}\label{eq:set-weak}
 P_*\le\Pset\le\Dset\le \chi,\qquad P_*\le D_*\le\Dset .
\end{equation}
The row construction certifies the value of a comparison LP. The
exact concealment required for adaptive queries was proved separately
in Section~\ref{upper}.

It remains to construct primal laws with coefficients approaching
$\chi$. In a single comparison row the quantities $R_sJ(w)$ can be
nonzero. The finite LPs in Section~\ref{sec:grid} assign signed
coefficients to these residuals. The derivative calculation above
then gives the direction term in \eqref{eq:comparison}. We will
obtain a coefficient of at least $\chi-3/N$ for each $N\ge8$, which
proves equality in \eqref{eq:weak-limit} and \eqref{eq:set-weak} without a strong duality
assumption for the infinite LP.

\section{Approximating \texorpdfstring{$\chi$}{χ} and constructing the three functions}\label{sec:grid}\label{program}

Given a rational accuracy $\eps>0$, we compute an interval of width at most
$\eps$ containing $\chi$ and a distribution of triples $(\phi,\psi,a)$
for the comparison LP. Both outputs come from $N=\max\{8,\lceil9/\eps\rceil\}$ finite
rational LPs. Their optimal values determine the interval. Their
multipliers specify how to draw the three functions and also supply
the coefficients for the deterministic matroid algorithm.

We start from the minimization in \eqref{score}. For fixed $k$ and
$q$, divide the test by its witness value and use the smooth version
of Lemma~\ref{hard}. The infimum of the scores at these densities
equals the infimum of $t$ subject to
\[
 \begin{aligned}
 &J\in C^3([0,1]^{2k}),\quad J\ge0,\quad
       \partial_{ij}J\le0\ \text{for all }i,j,\quad J(e)=1,\\
 &J(\diag w)\le t &&(0\le w\le q),\\
 &(1-q_i)J_{u_i}(\diag w)-q_i J_{v_i}(\diag w)=0
                         &&(1\le i\le k,\ 0\le w\le\one).
 \end{aligned}
\]
These conditions are linear in $J,t$. A finite computation must
handle arbitrarily many pairs, densities arbitrarily close to zero
and constraints on a continuum of points.

\subsection{A finite LP for the balanced tests}\label{sec:grid-program}

For a density $q$ represented by a label $p_\ell\le q$, the first
coordinate of the corresponding witness pair is scaled from $1$
to $p_\ell/q$. A finite list
of labels suffices to make this fraction close to one on a range
bounded away from zero. We use one pair per label in this
\emph{dense} range. For the \emph{sparse} range near zero we use
a single parameter $b$ to vary the sparse coordinates together.
We specify the two ranges and the intervening band below.

Coordinates close to zero can still account for most of the witness
value. We therefore use two arrays. The array $G$ records values
along a common diagonal path for the sparse pairs. The array $H$
also includes a shift of their first coordinates toward the witness.
The candidates use $G$ on the feasible diagonal. The normalization
uses $H$ at the witness.
A slope inequality relates the difference $D=H-G$ to the effect of
increasing $b$.

Fix $d\ge1$, a list $p=(p_1,\ldots,p_d)\in(\QQ\cap(0,1))^d$,
and integers $L,m\ge2$ with $mp_i$ integral. Take the uniform grid
of mesh $h=1/m$ on $[0,L]\times[0,1]^{2d}$, including the boundary.
Write $(b,z)$ for its points, where $z=(z_\ell^+,z_\ell^-)_{\ell=1}^d$.
Let $\mathcal X$ be the diagonal grid points $X=(b,\diag w)$ and let
$\mathcal X_{\rm c}$ consist of those with $b\le1$ and $w\le p$.
Write $e^{\rm den}=((1,0),\ldots,(1,0))$ for the dense witness. For any
grid coordinate $i$ with unit vector $e_i$ put
$\delta_i U(X)=(U(X+he_i)-U(X))/h$ whenever the neighbor exists.

\begin{definition}[Finite table LP]\label{def:grid-lp}
The value $\low(p,L,m)$ is the minimum of $t$ over two real arrays
$G,H$, the scalar $t$, and real slopes $s_i(X)$ at diagonal points.
Use the following constraints.
\begin{enumerate}[leftmargin=*,label=\textup{(\roman*)}]
\item $G,H\ge0$. For $U=G,H$, impose
$\delta_i U(X)\ge\delta_i U(X+he_j)$ throughout the grid whenever
defined, including $i=j$. Require $D=H-G$ to be nonincreasing
in each coordinate, and $D(L,\one)\ge0$.
\item At each $X\in\mathcal X$ impose
\[
 \delta_i G(X)\le s_i(X)\le\delta_i G(X-he_i),
\]
omitting only the bound for a missing neighbor. Also require
\begin{equation}\label{LPrel}
 s_b(X)-D(X)\ge0,\qquad
 R_\ell^s(X):=(1-p_\ell)s_{\ell+}(X)-p_\ell s_{\ell-}(X)=0
 \quad(1\le\ell\le d).
\end{equation}
\item $H(0,e^{\rm den})=1$ and $t-G(X)\ge0$ for $X\in\mathcal X_{\rm c}$.
\end{enumerate}
\end{definition}

The inequalities on $s_i$ place each selected slope between the
forward and backward differences. The dense equations in
\eqref{LPrel} impose balance on these slopes, including at points
where a candidate would be infeasible. The sparse inequality is
one-sided. It provides the derivative bound needed to recover a
balanced pair from the parameter $b$. Since $D$ is nonincreasing,
the condition at $(L,\one)$ implies $D\ge0$ on the grid.

\begin{lemma}[Rational optimum]\label{lem:rational-grid}
The minimum $\low(p,L,m)$ belongs to $[0,1]$ and is attained at
rational data.
\end{lemma}
\begin{proof}
The constant arrays $G=H=1$ with slopes zero give $t=1$, and
$t\ge0$ follows from any candidate row. Eliminate one variable at a
time, pairing each affine lower bound with each upper bound and
retaining the inequalities that omit that variable. This describes
the projection exactly, even if one family of bounds is empty.
The resulting finite system of rational weak inequalities in $t$
has a rational minimum. Back-substitution gives a rational solution.
\end{proof}

\subsection{The choice of grids and the upper bound on \texorpdfstring{$\chi$}{χ}}

Fix an integer $N\ge8$ and put $\delta=1/N$. The following auxiliary
scales are local to the construction of a single grid.
\begin{align}
 \mu&=\min_{\ell}\{p_\ell,1-p_\ell\},&
 \lambda_0&=\delta/32,&\xi&=\mu\lambda_0,&
 \gamma&=\lambda_0^2/64,\label{eq:grid-scales}\\
 A&=4/(\lambda_0\gamma),&
 K_0&=8192 A/\mu,&
 B_0&=\left\lceil K_0(d+1)/\lambda_0\right\rceil .\nonumber
\end{align}
Use
\begin{equation}\label{eq:grid-size}
 L=4B_0,\qquad
 m\ge \frac{2^{24}B_0^3(d+1)^2}{\lambda_0\xi^4}.
\end{equation}
The parameter $L$ controls the range available to extend the sparse
coordinate. Once the dense labels are fixed, these bounds determine
the length and precision required for that extension.

Start with $a_1=2$. For $j=1,\ldots,N$ set $m_0=a_j N$ and
initialize an empty list. Starting at $k=N$, while $k<m_0$ append
$k/m_0$ to $p$ and replace $k$ by $k+\lfloor k/N\rfloor$.
Let $m_j$ be the smallest multiple of $m_0$ satisfying
\eqref{eq:grid-size}, and write $L_j=L$ and
$\alpha_j=\low(p,L_j,m_j)$. Set
\begin{equation}\label{schedule}
 a_{j+1}=4NL_j,\qquad T_N=\min_{1\le j\le N}\alpha_j .
\end{equation}

\begin{lemma}[Coverage of the labels]\label{lem:coverage}
For program $j$ every $q\in[1/a_j,1]$ has a label satisfying
$p_\ell\le q\le(1+\delta)p_\ell$. The open bands
$(1/a_{j+1},1/a_j)$ are pairwise disjoint.
\end{lemma}
\begin{proof}
The first label is $1/a_j$. Each increment of $k$ is positive and
at most $k/N$, including the last increment that reaches or crosses
$m_0$. Consecutive labels therefore cover the required range.
The first label gives $\mu\le1/a_j$, so
\eqref{eq:grid-scales}--\eqref{eq:grid-size} imply $L_j\ge a_j$.
Thus $a_{j+1}=4NL_j>a_j$, proving disjointness.
\end{proof}

Program $j$ omits the band between the sparse cutoff
$1/a_{j+1}=\delta/(4L_j)$ and the first dense label $1/a_j$.
Each coordinate is omitted in at most one program. We use this
disjointness to bound the average loss at the witness in
Section~\ref{sec:law}. The deterministic matroid algorithm in
Section~\ref{sec:det} omits a subinterval of this same band.
For the upper bound on $\chi$, it suffices to
extend a single optimal table, chosen to minimize $\alpha_j$.

\begin{theorem}[Extension of a finite table]\label{thm:grid}
For any admissible list and mesh satisfying
\eqref{eq:grid-scales}--\eqref{eq:grid-size}, a feasible assignment with
$t\le1$ gives
\[
 \chi\le\frac{t+7\lambda_0}{1-6\lambda_0}\le t+\delta .
 \qquad\text{In particular,}\qquad \chi\le T_N+1/N .
\]
\end{theorem}

The proof in Appendix~\ref{app:grid} has two steps.
Cellwise multilinear interpolation preserves diminishing returns.
It need not preserve the balance equations, which refer to selected
slopes at grid points. We average common
translations of the paired coordinates to make the balance errors
small through two derivatives. We can then subtract an explicit
correction, using a small positive perturbation to keep every
second derivative nonpositive.

For the sparse coordinate the proof introduces one pair of density $q$,
in units $(a,b)$ where the actual pair is $(a,qb/(1-q))$.
The initial extension is $G(b,z)+aD(b,z)$.
Its witness value at $(1,0,e^{\rm den})$ is exactly $H(0,e^{\rm den})$.
On a feasible diagonal, $a\le q$, so the extra term can be made small.
The limiting balance equation at $a=0$ asks for the derivative in
$a$ to equal $G_b$ there, whereas the proposed derivative is $D$.
By \eqref{LPrel} we can raise the initial derivative to $G_b$
and then let it decrease to $D$ while preserving concavity. A cutoff on the extended interval and a second
correction enforce balance on the entire diagonal. Lemma~\ref{hard}
then allows passage to rational polynomials. The witness and
candidate estimates in the proof give the two terms in the fraction
of Theorem~\ref{thm:grid}.

\subsection{The finite dual and the comparison inequality}\label{dualsec}

The table LP minimizes a bound on candidate values for a normalized
witness. Its dual maximizes the coefficient of the witness in an
inequality valid for all tables. Thus the maximizing side again
produces the comparison used by the algorithm.

Remove the normalization $H(0,e^{\rm den})=1$ and write the remaining
homogeneous constraints as $R_i\ge0$, splitting each equality into
two opposite inequalities. The finite dual is
\[
 \begin{aligned}
 \text{maximize}\quad &\alpha\\
 \text{subject to}\quad &
 t-\alpha H(0,e^{\rm den})\equiv\sum_i\lambda_iR_i,\qquad
 \lambda_i\ge0 .
 \end{aligned}
\]
The identity holds coefficient by coefficient in $G,H,s,t$.
Substituting any feasible normalized table gives $\alpha\le t$.
Minimizing over these tables yields $\alpha\le\low(p,L,m)$.

\begin{lemma}[Optimal multipliers]\label{lem:grid-identity}
For $\alpha=\low(p,L,m)$ there exist nonnegative rational
multipliers $\lambda_i$ such that, identically in the table variables,
\begin{equation}\label{eq:grid-identity}
 t-\alpha H(0,e^{\rm den})=\sum_i\lambda_i R_i .
\end{equation}
\end{lemma}
\begin{proof}
The left side, denoted by $u$, is nonnegative
whenever all these rows hold. Divide by $H(0,e^{\rm den})$ if it is
positive, and use $t\ge0$ otherwise. Identify the rows and $u$ with
their coefficient vectors. The cone generated by the rows is closed.
Indeed, in a nonnegative representation with dependent positive
support, choose a dependence $(b_i)$ on this support with some $b_i>0$.
Subtracting $\min_{b_i>0}(\lambda_i/b_i)$ times this dependence
eliminates an index. Repetition reduces to independent support.
Each independent subfamily generates a closed cone by invertibility
on its span, and there are finitely many subfamilies.
If $u$ were outside the cone, its closest point $v$ in the cone would
satisfy $\ip{v-u}{w-v}\ge0$ for each cone member $w$.
Taking $w=0,2v$ gives $\ip{v-u}{v}=0$. Thus $v-u$ satisfies every
row but $\ip{v-u}{u}=-\|v-u\|_2^2<0$, a contradiction. Enumerating
independent supports and solving the corresponding linear systems
produces rational multipliers.
\end{proof}

For the algorithm we substitute arrays built from the input function.
They may violate the balance equations. We therefore keep the
corresponding terms of \eqref{eq:grid-identity} on the right side
of the comparison with their signs intact.

Designate \eqref{LPrel} and $D(L,\one)\ge0$ as the special rows.
Let $\theta_X$ be the multiplier on $t-G(X)$,
$\lambda_X$ the multiplier on $s_b(X)-D(X)$, and $\lambda_*$
the one on $D(L,\one)$. Write $\kappa_{\ell X}$ for the signed
multiplier of $R_\ell^s(X)$ in \eqref{eq:grid-identity}.
Set $\theta_X=0$ outside $\mathcal X_{\rm c}$. Let
$B=1+\sum_i\lambda_i$, counting both signs of each split equality
before cancellation.

\begin{lemma}[Comparison from the finite dual]\label{lem:grid-dual}
For the multipliers of Lemma~\ref{lem:grid-identity} we have
$\sum_X\theta_X=1$.
If $G,H$ are nonnegative and satisfy the grid DR inequalities,
$D$ is nonincreasing and the selected slopes satisfy their difference
bounds, then
\begin{equation}\label{eq:grid-dual}
\begin{aligned}
 \alpha H(0,e^{\rm den})\le{}&
 \sum_{X\in\mathcal X_{\rm c}}\theta_XG(X)
 +\sum_{X\in\mathcal X}\lambda_X[D(X)-s_b(X)]\\
 &-\lambda_*D(L,\one)
 -\sum_{\ell,X}\kappa_{\ell X}R_\ell^s(X).
\end{aligned}
\end{equation}
The sparse multipliers satisfy
\begin{equation}\label{eq:grid-price}
 \sum_{X\in\mathcal X}\lambda_X\le1,\qquad
 \lambda_*\le1-\alpha .
\end{equation}
If each inequality in the hypotheses of \eqref{eq:grid-dual} holds
with error at most $e\ge0$, the bound holds with $Be$ added on
the right.
\end{lemma}
\begin{proof}
If all nonspecial rows hold, \eqref{eq:grid-identity} gives
\begin{equation}\label{dual}
 \alpha H(0,e^{\rm den})\le t-\sum_{i\ {\rm special}}\lambda_i R_i .
\end{equation}
Only candidate rows contain $t$, so matching its coefficient in
\eqref{eq:grid-identity} gives $\sum_X\theta_X=1$. Retaining these
rows explicitly cancels $t$ and gives \eqref{eq:grid-dual} without
any constraint on $t$ or normalization of $H$.

To prove \eqref{eq:grid-price}, substitute $t=1$ and the exact
slopes of $G$ into \eqref{eq:grid-identity}.
First take $G=H=b$, and then $G=b$, $H=b+1$.
The special rows contribute $\sum_X\lambda_X$ in the first test
and $\lambda_*$ in the second. All other rows are nonnegative.
The left side is $1$ and $1-\alpha$, respectively.

If every nonspecial row has value at least $-e$, the identity gives
\begin{equation}\label{eq:robust}
 \alpha H(0,e^{\rm den})\le
 t-\sum_{i\ {\rm special}}\lambda_iR_i+B e.
\end{equation}
Keeping the candidate terms explicitly gives the same error bound
in \eqref{eq:grid-dual}. In either case, the total error is at most
$e\sum_i\lambda_i\le Be$.
\end{proof}

Lemma~\ref{lem:grid-dual} does not require $D(L,\one)\ge0$,
so $D$ may take negative values. The comparison
retains the dense balance residual with coefficient
$\rho_{X\ell}=-\kappa_{\ell X}$ and the sparse terms with coefficients
$\lambda_X$ and $-\lambda_*$. These coefficients and the error
bound $B$ are independent of the instance. In the continuous
comparison we can substitute exact partial derivatives for the
slopes, so the nonspecial rows hold without error. In the deterministic
matroid algorithm $B$ controls the precision needed for approximate
slopes.

\subsection{Constructing the law of the three functions}\label{sec:rules}

We now convert \eqref{eq:grid-dual} into a rule of
Definition~\ref{def:rule}. The candidate multipliers $\theta_X$ help select
$\phi$. The index $X$ of a balance residual specifies a query
function $\psi_X$, and its multiplier contributes to the signed
weight $a$. The term at $(L,\one)$ requires an additional candidate
and a family of queries along the sparse coordinates.

Fix program $j$ and suppress $j$ on its parameters. For an input
$q\in(0,1)$ use the following labels.
\begin{enumerate}[label=\textup{(\roman*)},leftmargin=*]
\item If $q\ge1/a_j$, call $q$ dense. Let $\ell(q)$ be the first
index with $p_\ell\le q\le(1+\delta)p_\ell$, which exists by
Lemma~\ref{lem:coverage}, and set $\xi_q=p_{\ell(q)}/q$.
\item If $1/a_{j+1}<q<1/a_j$, omit $q$ in this program.
\item If $0<q\le1/a_{j+1}$, call $q$ sparse. Set
\[
 \begin{aligned}
 Q_k&=\frac{\delta}{4L}(1+\delta/2)^{-k},&
 k(q)&=\min\{k\in\mathbb Z_{\ge0}:Q_k\le q\},\\
 \sigma_q&=\frac{Q_{k(q)}}{1+LQ_{k(q)}},&
 \nu_q&=\frac{\sigma_q}{q}.
 \end{aligned}
\]
\end{enumerate}

A diagonal grid point $X=(b,\diag w)$ determines a query function
$\psi_X$. Dividing the query at $(L,\one)$ by $L$ gives the additional
candidate $\psi_*$. Explicitly,
\begin{equation}\label{eq:scalar-maps}
 \psi_X(q)=
 \begin{cases}
   w_{\ell(q)} & q\text{ dense},\\
   0 & q\text{ omitted},\\
   b\sigma_q & q\text{ sparse},
 \end{cases}
 \qquad
 \psi_*(q)=
 \begin{cases}
   1/L & q\text{ dense},\\
   0 & q\text{ omitted},\\
   \sigma_q & q\text{ sparse}.
 \end{cases}
\end{equation}
For $X\in\mathcal X_{\rm c}$, $\psi_X(q)\le q$ because
$w_{\ell(q)}\le p_{\ell(q)}$ on dense inputs and $b\le1$ on sparse
inputs. Also $\psi_*(q)\le q$ since $L\ge a_j$ and $\sigma_q\le q$.

For $k\ge0$ and $t\in[0,1]$, the query $\Psi_{k,t}$ has value
one at dense inputs and zero at omitted inputs. At sparse inputs set
\[
 \Psi_{k,t}(q)=
 \begin{cases}
  1 & k(q)<k,\\
  L\sigma_q+t(1-L\sigma_q) & k(q)=k,\\
  L\sigma_q & k(q)>k .
 \end{cases}
\]
As $t$ runs from zero to one, this query raises the sparse group
$k$ to one and leaves the other groups fixed. In the proof of Theorem~\ref{thm:law}, integrating the balance
residual along this path bounds the boundary term in
\eqref{eq:grid-dual} up to a contribution from $\psi_*$. Its
coefficient is at most $\lambda_*\delta/4\le(1-T_N)\delta/4$
by \eqref{eq:grid-price}. This determines the mass reserved for
$\psi_*$ below.

For the direction, index the terms by $d$ as follows. Each term
has a signed coefficient $b_d$, a query $\psi_d$ and a factor
$l_d(q)$ that vanishes outside the indicated class. In the first
two rows $X$ ranges over all of $\mathcal X$.
\begin{center}
\small
\begin{tabular}{@{}llll@{}}
\toprule
Term $d$ & Signed coefficient $b_d$ & Query $\psi_d$ & Nonzero factor $l_d(q)$\\
\midrule
$(X,\ell)$ & $-\kappa_{\ell X}$ & $\psi_X$ & $\xi_q$ for dense $\ell(q)=\ell$\\
$X$ & $\lambda_X$ & $\psi_X$ & $\nu_q$ for sparse $q$\\
$k\ge0$ & $-\lambda_*$ & $\Psi_{k,t}$ & $\nu_q$ for sparse $k(q)=k$\\
\bottomrule
\end{tabular}
\end{center}
Fix a probability distribution $\pi_d>0$ on this countable list.
For definiteness, assign mass $2^{-r}$ to the $r$th term of a fixed
enumeration starting at $r=1$. Any full-support distribution gives
the same expected direction.

\begin{definition}[Law constructed from the finite LPs]\label{def:law}
Put
\[
 \beta=\frac{(1-T_N)\delta}{4},\qquad
 \alpha_{\rm r}=\frac{(1-\delta)T_N}{(1+\delta)(1+\beta)}.
\]
Choose $j$ uniformly from $\{1,\ldots,N\}$. Conditional on this
program, make the following two draws independently to define
the \emph{interior law} on $0<q<1$.
\begin{enumerate}[label=\textup{(\roman*)},leftmargin=*]
\item Choose $\phi=\psi_X$ with mass $\theta_X/(1+\beta)$ for each
$X\in\mathcal X_{\rm c}$ and $\phi=\psi_*$ with mass $\beta/(1+\beta)$.
\item Draw $d$ with probability $\pi_d$. For a term indexed by $k$,
also draw $t$ uniformly from $[0,1]$. Set
\begin{equation}\label{eq:rand-draw}
 \psi=\psi_d,\qquad a(q)=\frac{b_d\,l_d(q)}{(1+\beta)\pi_d}.
\end{equation}
Use the same program, term and time for all coordinates.
\end{enumerate}
To extend the law to the closed interval, first put
$\phi(q)=\psi(q)=q$ and $a(q)=0$ at $q=0,1$. Keep $\phi$ and
choose the direction pair uniformly among
\[
 (\psi,3a),\qquad
 (0,3\alpha_{\rm r}\one_{\{q=0\}}),\qquad
 (1,3\alpha_{\rm r}\one_{\{q=1\}}),
\]
where $0$ and $1$ in the first component denote constant functions.
\end{definition}

The candidate masses sum to one by Lemma~\ref{lem:grid-dual}.
In the direction, the factor $1/\pi_d$ cancels the probability
of selecting term $d$. For a given $q$, at most one term indexed
by $k$ has a nonzero factor, and $|l_d(q)|\le1$. Hence under the
interior law
\begin{equation}\label{eq:rand-weight}
 \EE|a(q)|\le W,\qquad
 W=\max\Big\{1,\max_j\Big(\sum_{\ell,X}|\kappa_{\ell X}|
                          +\sum_X\lambda_X+\lambda_*\Big)\Big\}.
\end{equation}
These functions are jointly measurable by their countable interval
definitions. The finite LP data describe the whole law, including
the countable family of boundary queries. Section~\ref{sec:law}
proves the comparison. Section~\ref{sec:continuous} gives a finite
implementation for both continuous algorithms. Section~\ref{sec:rand}
implements this law with set values, while Section~\ref{sec:det}
uses the multipliers directly.

\subsection{Preprocessing and the accuracy of the estimate}

Algorithm~\ref{alg:preprocess} computes the interval and the data
for Definition~\ref{def:law}. The minimum $T_N$ bounds each program's value from below. We keep all $N$ programs to average over their disjoint
omitted bands.

\begin{algorithm}[H]
\caption{Bounds on $\chi$ and common preprocessing}\label{alg:preprocess}
\begin{algorithmic}[1]
\Require A positive rational accuracy $\eps$.
\State $N\gets\max(8,\lceil9/\eps\rceil)$, $\delta\gets1/N$, $a_1\gets2$.
\For{$j=1,\ldots,N$}
 \State $m_0\gets a_jN$, $k\gets N$, $p\gets$ the empty list.
 \While{$k<m_0$}
   \State Append $k/m_0$ to $p$ and set $k\gets k+\lfloor k/N\rfloor$.
 \EndWhile
 \State Take $L_j,m_j$ from \eqref{eq:grid-scales}--\eqref{eq:grid-size}, rounding $m_j$ up to a multiple of $m_0$.
 \State Solve $\low(p,L_j,m_j)$ exactly for $\alpha_j$ and find multipliers satisfying \eqref{eq:grid-identity}.
 \State Store the parameters and all multipliers of this program. Set $a_{j+1}\gets4NL_j$.
\EndFor
\State $T_N\gets\min_j\alpha_j$, $\beta\gets(1-T_N)\delta/4$,
       $\alpha_{\rm r}\gets(1-\delta)T_N/((1+\delta)(1+\beta))$.
\State $I_N\gets[\max\{0,T_N-8/N\},\,\min\{1,T_N+1/N\}]$.
\State \Return $I_N,N,T_N,\beta,\alpha_{\rm r}$ and all stored data.
\end{algorithmic}
\end{algorithm}

\begin{theorem}[Accuracy and cost of preprocessing]\label{thm:preprocessing}
For rational $\eps>0$, Algorithm~\ref{alg:preprocess} computes a
rational interval $I_N$ containing $\chi$ of width at most $\eps$.
Its data specify a feasible law for the primal in \eqref{eq:pd}
with coefficient $\alpha_{\rm r}\ge \chi-3/N$. The computation requires
no oracle queries and takes $\exp(O(N^3\log^2 N))$ time once $N$
is specified. Computing $N$ from the rational input takes additional
time polynomial in its encoding length.
\end{theorem}
\begin{proof}
By Theorem~\ref{thm:grid}, $\chi\le T_N+1/N$. For the other direction
we use the one-step inequality for Definition~\ref{def:law}, proved
in Theorem~\ref{thm:law} below directly from the finite multipliers.
It gives $\alpha_{\rm r}\ge T_N-2/N$ and primal feasibility.
Combining this with \eqref{eq:weak-limit} gives
\begin{equation}\label{eq:law-sandwich}
 T_N-\frac{2}{N}\le\alpha_{\rm r}\le P_*\le D_*\le \chi
                 \le T_N+\frac1N .
\end{equation}
In particular, $0\le \chi-\alpha_{\rm r}\le 3/N$. Both $T_N$ and
$\alpha_{\rm r}$ converge to $\chi$ as $N$ tends to infinity.
The interval $I_N$ uses $T_N-8/N$ as its lower bound before
truncation to account for the losses in implementing all four algorithms.
Since $0\le \chi\le1$, truncation preserves containment, and the
width is at most $9/N\le\eps$.

For the $j$th program, write $d_j$ for the number of labels and
$\mu_j$ for their minimum distance from $\{0,1\}$. Each increment
of $k$ lies between $k/(2N)$ and $k/N$, so $d_j=O(N\log a_j)$.
Since $\mu_j^{-1}\le a_jN$, \eqref{eq:grid-scales}--\eqref{schedule}
give $a_{j+1}=O(N^7a_j\log a_j)$. By induction, $\log a_j=O(j\log N)$
for $j\le N$, since $\log\log a_j=O(\log N)$ under the induction
hypothesis. Thus $d_j=O(N^2\log N)$
and $\log(L_jm_j)=O(N\log N)$. Each array has
$(L_jm_j+1)(m_j+1)^{2d_j}$ entries, with $O(d_j^2)$ constraints per
grid point and $O(N\log N)$ bits per coefficient. The total encoding
length of the $N$ LPs is therefore $\exp(O(N^3\log^2 N))$. Once the
optima are known, finding the multipliers in \eqref{eq:grid-identity}
is a rational linear feasibility problem. Polynomial-time algorithms
for rational linear programming~\cite{Khachiyan} thus implement
Algorithm~\ref{alg:preprocess} in $\exp(O(N^3\log^2 N))$ time.
\end{proof}

\section{A common comparison for continuous DR objectives}\label{sec:law}

We prove that the distribution of three functions constructed in
Section~\ref{sec:grid} satisfies \eqref{eq:comparison} for arbitrary
points $x,o$ of the cube. To apply the finite LP, we introduce
a pair of variables for each distinct coordinate of $x$. The
comparison point $o$ determines how we combine the two variables
in each pair. On the diagonal the resulting queries are independent
of $o$, and the balance residuals recover the linear term in $o-x$.

\begin{theorem}[A common law for all dimensions]\label{thm:law}
Let $N\ge8$ and $\delta=1/N$. In every dimension, for every
nonnegative $C^1$ DR function $F$ on $[0,1]^n$ and all
$x,o\in[0,1]^n$, the law of $(\phi,\psi,a)$ in
Definition~\ref{def:law} satisfies \eqref{eq:comparison} with coefficient
\[
 \alpha_{\rm r}=\frac{(1-\delta)T_N}{(1+\delta)(1+\beta)},
 \qquad \beta=\frac{(1-T_N)\delta}{4},
 \qquad \alpha_{\rm r}\ge T_N-2\delta .
\]
The law depends only on the preprocessing, and
$\sup_{0\le q\le1}\EE|a(q)|<\infty$.
\end{theorem}

\begin{proof}
We first prove the comparison for states with all coordinates in
$(0,1)$, using the interior law of Definition~\ref{def:law}.
We then account for coordinates equal to zero or one.

\smallskip\noindent
\emph{Reduction to a finite set of labels.}
Fix a finite set $S\subset(0,1)$ and a nonnegative $C^1$ DR function
$J$ on $[0,1]^{2|S|}$ with one pair of variables $(u_q,v_q)$ for each
$q\in S$. Write $e=(\one,\zero)$, $\Delta w=(w,w)$ and
$\psi[S]=(\psi(q))_{q\in S}$. Recall the balance residual
\[
 R_qJ(w)=(1-q)\partial_{u_q}J(\Delta w)
                 -q\partial_{v_q}J(\Delta w).
\]
It suffices to prove that for every such $S,J$,
\begin{equation}\label{eq:rand-test}
 \alpha_{\rm r} J(e)\ \le\ \EE J(\Delta\phi[S])
       +\EE\sum_{q\in S}a(q)R_qJ(\psi[S]).
\end{equation}
Indeed, for $x\in(0,1)^n$ and any $o\in[0,1]^n$, take
$S=\{x_i:1\le i\le n\}$ and set
\[
 z_i=o_i u_{x_i}+(1-o_i)v_{x_i},\qquad J(u,v)=F(z).
\]
Each $z_i$ is a convex combination. Thus $z$ lies in the cube and
is nondecreasing in every input. The partials of $J$ are nonnegative
linear combinations of the partials of $F$ at $z$, so they are
nonincreasing in every input. It follows that $J$ is nonnegative,
$C^1$ and DR. We have $J(e)=F(o)$ and
$J(\Delta\phi[S])=F(\phi[x])$. On the diagonal, the point $z$ is
independent of $o$. The chain rule and
$(1-q)o_i-q(1-o_i)=o_i-q$ give
\begin{equation}\label{eq:rand-chain}
 R_qJ(\psi[S])=\sum_{i:x_i=q}(o_i-x_i)\partial_iF(\psi[x]).
\end{equation}
Thus the two terms on the right of \eqref{eq:rand-test} are
$A_F(x)$ and $\ip{g_F(x)}{o-x}$ under the interior law.
The same direction works simultaneously for all $o\in[0,1]^n$.

\smallskip\noindent
\emph{Substitution into the finite LP.}
Fix a program $j$ with optimum $\alpha_j$, dense levels $p_\ell$
and length $L$. We suppress $j$ in the local notation and use the
labels and scales of Section~\ref{sec:rules}. We define $G,H$ on
$[0,L]\times[0,1]^{2d}$ and restrict them to the grid. At $(b,z)$
use the following arguments for $(u_q,v_q)$ in $J$.
\begin{itemize}[leftmargin=*]
\item For a dense label $q\ge 1/a_j$, put $\ell=\ell(q)$ and use
$(\xi_q z_\ell^++(1-\xi_q)z_\ell^-,z_\ell^-)$ in both arrays.
\item For an omitted label $1/a_{j+1}<q<1/a_j$, use $(0,0)$ in both.
\item For a sparse label $q\le1/a_{j+1}$, use $(b\sigma_q,b\sigma_q)$
in $G$ and $(b\sigma_q+\nu_q,b\sigma_q)$ in $H$.
\end{itemize}
All arguments lie in the cube. In particular, for a sparse label,
\[
 L\sigma_q+\nu_q\le1,\qquad
 \nu_q\ge[(1+\delta/2)(1+\delta/4)]^{-1}\ge(1+\delta)^{-1}.
\]
Indeed $Q_{k(q)}\le q\le(1+\delta/2)Q_{k(q)}$ and
$LQ_{k(q)}\le\delta/4$. The affine substitutions have nonnegative
linear coefficients, so the chain rule again gives coordinatewise
nonincreasing gradients for $G$ and $H$. Integrating each partial
over an increment of one grid step gives the discrete DR inequalities.
The difference $D=H-G$ is the gain of a fixed nonnegative shift in
the input of $J$. The integral of the directional derivative along
that shift is nonincreasing in the starting point, so $D$ is
nonincreasing. Choose the slopes $s_i(X)$ at the diagonal to be the
partials of $G$. Concavity on coordinate lines puts each slope
between its forward and backward differences whenever the respective
neighbors exist. This verifies the hypotheses of \eqref{eq:grid-dual}.

Let $W_j$ be the value of $J$ at $e$ with the omitted pairs set to
zero. At $(0,e^{\rm den})$ the first coordinate of each retained pair
in $H$ lies in $[1/(1+\delta),1]$, and the second is zero. Hence the
displacement from the point defining $W_j$ to this input of $H$
can be multiplied by $(1+\delta)/\delta$ while remaining in the cube.
Concavity along this decreasing segment and nonnegativity give
\[
 H(0,e^{\rm den})\ge W_j/(1+\delta).
\]
At a diagonal grid point $X=(b,\Delta w)$ we have
$G(X)=J(\Delta\psi_X[S])$. The dense and sparse terms in
\eqref{eq:grid-dual} satisfy
\begin{align}
 R_\ell^s(X)&=\sum_{\substack{q\ {\rm dense}\\\ell(q)=\ell}}
            \xi_q R_qJ(\psi_X[S]),\label{eq:rand-dense}\\*
 D(X)-s_b(X)&\le\sum_{q\ {\rm sparse}}\nu_q R_qJ(\psi_X[S]).
 \label{eq:rand-sparse}
\end{align}
For the first identity let $q$ be dense with $\ell(q)=\ell$.
Its contribution to $(1-p_\ell)s_{\ell+}-p_\ell s_{\ell-}$ is
\[
  \big[(1-p_\ell)\xi_q-p_\ell(1-\xi_q)\big]\partial_{u_q}J
            -p_\ell\partial_{v_q}J
       =\xi_q R_qJ(\psi_X[S]),
\]
where we evaluate the partials at $\Delta\psi_X[S]$ and use
$\xi_q q=p_\ell$.
For the inequality, concavity along the shift from $G$ to $H$
gives $D(X)\le\sum_{q\ {\rm sparse}}\nu_q\partial_{u_q}J$ at the
input of $G$. Subtract
$s_b(X)=\sum_{q\ {\rm sparse}}\sigma_q
(\partial_{u_q}J+\partial_{v_q}J)$ and use $q\nu_q=\sigma_q$.
The sign is sufficient because $\lambda_X\ge0$.

\smallskip\noindent
\emph{The boundary term.}
Since $D(L,\one)$ enters \eqref{eq:grid-dual} with coefficient
$-\lambda_*\le0$, we need a lower bound on this difference.
Starting at the input of $G(L,\one)$, increase both coordinates of
each sparse pair to one in order of increasing $k(q)$. In step $k$,
move all pairs with $k(q)=k$ simultaneously at constant speed over
one unit of time. The resulting point at time $t\in[0,1]$ is
$\Delta\Psi_{k,t}[S]$. Let $d_k$ be the change in $J$ during step $k$.

Compare this path with the one that starts at the same point and
increases only the first coordinate of each active pair by $\nu_q$,
ending at the input of $H(L,\one)$. The second path lies below the
first since $\nu_q\le1-L\sigma_q$. By DR its first-coordinate
partials are at least as large. On the first path,
$\partial_{u_q}J=q(\partial_{u_q}J+\partial_{v_q}J)+R_qJ$.
Since the speed of the first path in both coordinates of the active
pair is $1-L\sigma_q$, the chain rule yields
\[
 d_k=\int_0^1\sum_{\substack{q\ {\rm sparse}\\ k(q)=k}}
      (1-L\sigma_q)(\partial_{u_q}J+\partial_{v_q}J)
                         (\Delta\Psi_{k,t}[S])\,\dd t .
\]
On the second path only the first coordinate of each active pair
moves, at speed $\nu_q$. Using the derivative comparison above and
$q\nu_q=Q_k(1-L\sigma_q)$ for those pairs gives
\begin{equation}\label{eq:rand-top}
 D(L,\one)\ge\sum_{k\ge0}Q_kd_k+
 \sum_{q\ {\rm sparse}}\nu_q\int_0^1
          R_qJ(\Psi_{k(q),t}[S])\,\dd t .
\end{equation}
Only finitely many steps have active labels. By nonnegativity of $J$,
all prefix sums of $d_k$ are at least $-G(L,\one)$. Since $Q_k$
decreases, summation by parts bounds the first sum below by
$-Q_0G(L,\one)$. Dividing the input of $G(L,\one)$ by $L$ gives
$\Delta\psi_*[S]$. Concavity on the ray from zero implies
\[
 Q_0G(L,\one)\le Q_0 L J(\Delta\psi_*[S])
                 =(\delta/4)J(\Delta\psi_*[S]).
\]
This is the contribution covered by the additional candidate $\psi_*$.

\smallskip\noindent
\emph{Averaging the programs.}
Insert \eqref{eq:rand-dense}--\eqref{eq:rand-top} into
\eqref{eq:grid-dual}. By \eqref{eq:grid-price},
$\lambda_*\delta/4\le(1-\alpha_j)\delta/4\le\beta$.
The three residual sums now have exactly the coefficients in
\eqref{eq:rand-draw} after averaging the sampled term and multiplying
by $1+\beta$. The candidate probabilities account for
$\sum_X\theta_X J(\Delta\psi_X[S])+\beta J(\Delta\psi_*[S])$
with the same factor. Since $\alpha_j\ge T_N$, this gives
\[
 \frac{T_N W_j}{1+\delta}
 \le (1+\beta)\EE\left[
   J(\Delta\phi[S])+\sum_{q\in S}a(q)R_qJ(\psi[S])\,\middle|\,j\right].
\]
Let $e^{(0)}=e$ and obtain $e^{(j)}$ from $e^{(j-1)}$ by setting
the pairs in the $j$th omitted band to zero. The bands are disjoint,
so step $j$ removes exactly the same coordinates as in the definition
of $W_j$. Its background is coordinatewise smaller. Diminishing
returns therefore gives
\[
 \sum_{j=1}^N\bigl[J(e)-W_j\bigr]
 \le \sum_{j=1}^N\bigl[J(e^{(j-1)})-J(e^{(j)})\bigr]
 =J(e)-J(e^{(N)})\le J(e).
\]
Thus $\sum_j W_j\ge(N-1)J(e)$. Averaging uniformly over $j$ proves
\eqref{eq:rand-test}. Moreover,
\[
 T_N-\alpha_{\rm r}\le\delta T_N\big[2+(1+\delta)(1-T_N)/4\big]\le2\delta ,
\]
since the middle expression increases with $T_N$ on $[0,1]$.

\smallskip\noindent
\emph{Boundary coordinates.}
For $x,o\in[0,1]^n$, let $o'$ agree with $x$ at the boundary
coordinates $x_i\in\{0,1\}$ and with $o$ elsewhere. Fix the
boundary coordinates of $F$ at $x_i$. The restriction is again
nonnegative, $C^1$ and DR, so the interior comparison applies to
the free coordinates with comparator $o'$. For this comparison
we extend $\phi,\psi$ by the identity at the two endpoints and
$a$ by zero, as in Definition~\ref{def:law}. If all coordinates
are fixed, the comparison follows directly from $\alpha_{\rm r}\le1$.

To pass from $o'$ to $o$, change the boundary coordinates one at
a time. Each segment has comparable endpoints. Concavity along
the segment bounds the gain by the directional derivative at its
start. For $x_i=0$ the displacement is $o_i\ge0$ and the partial
is at most $\partial_iF(\zero)$. For $x_i=1$ the displacement is
$o_i-1\le0$ and the partial is at least $\partial_iF(\one)$.
Summing gives
\[
 F(o)-F(o')\le
 \sum_{i:x_i=0} o_i\partial_iF(\zero)
 +\sum_{i:x_i=1}(o_i-1)\partial_iF(\one).
\]
After multiplication by $\alpha_{\rm r}$ the right side gives the
two additional direction terms in Definition~\ref{def:law}. Choosing
each of the three directions with probability $1/3$ and tripling
its weights preserves the sum of their contributions in expectation.
The candidate law is unchanged. The first absolute moments are bounded
uniformly by \eqref{eq:rand-weight} and $\alpha_{\rm r}\le1$.
This proves \eqref{eq:comparison} on the entire cube.
\end{proof}

\section{Continuous algorithms with exact gradient queries}\label{sec:continuous}

The comparison in Theorem~\ref{thm:law} applies to the original
objective. To implement it, we need a bound on the direction relative
to the optimum and a finite procedure for computing it. We first
rescale the coordinates and contract the objective, adapting the
normalization of Aggarwal and Du~\cite[Section~6, Lemma~6.2]{AD}.
We then restrict the iterates to a smaller feasible set. The first
operation bounds all partial derivatives. The second bounds the
number of sparse groups that a query can involve.

\subsection{Initialization and a uniform gradient bound}\label{sec:init}

For each coordinate, use the linear optimization oracle in direction
$e_i$ to find $r_i=\max_{y\in K}y_i$. Delete the coordinates of
zero width. If none remain, return $\zero$. Relabel the remaining
coordinates and use $n$ for their number. Let $D$ multiply coordinate
$i$ by $r_i$ and reinsert the deleted coordinates as zeros. Define
\[
 P=\{x\in[0,1]^n:Dx\in K\},\qquad \widetilde F(x)=F(Dx).
\]
The map $D$ sends $P$ onto $K$, preserving the objective value.
To maximize $\ip{c}{x}$ over $P$, maximize the linear form with
coefficients $c_i/r_i$ on the retained coordinates and zero
elsewhere over $K$, then divide the retained coordinates of the
answer by their widths. The set $P$ is compact, convex and down-closed.
Since the widths are attained, down-closure gives $e_i\in P$ for
all $i$. In particular,
\[
 z=\frac{\one}{2n}\in P,\qquad
 U=\max_{1\le i\le n}\widetilde F(e_i/2)\le\OPT .
\]
These $n$ value queries suffice to set the scale of all subsequent
steps. Write $\delta=1/N$ and define
\begin{equation}\label{eq:contract}
 S(x)=(1-\delta)x+\delta z,\qquad H(x)=\widetilde F(S(x)),
 \qquad \Lambda=\frac{4n^2}{\delta}.
\end{equation}
Here $H$ denotes the contracted objective throughout this section.

\begin{lemma}[Width normalization and contraction]\label{lem:contract}
On the whole normalized cube, $\widetilde F$ and $H$ are nonnegative
$C^1$ DR functions, and
\[
 \widetilde F(x)\le 2nU,\qquad H(x)\ge(1-\delta)\widetilde F(x),
 \qquad \|\nabla H(x)\|_\infty\le\Lambda U .
\]
For $x\in P$, $DS(x)\in K$ and $F(DS(x))=H(x)$.
\end{lemma}
\begin{proof}
Both affine substitutions have nonnegative linear parts, so they
preserve the DR property. For $0\le t\le1$, concavity on the
$i$th axis and nonnegativity give
\[
 2U\ge 2\widetilde F(e_i/2)
 \ge \widetilde F(te_i)+\widetilde F((1-t)e_i)
 \ge \widetilde F(te_i).
\]
Add the coordinates of $x$ one at a time starting at $\zero$.
By diminishing returns each increment is at most the corresponding
increment from $\zero$. Thus
\[
 \widetilde F(x)\le\sum_i\widetilde F(x_i e_i)
                         -(n-1)\widetilde F(\zero)\le2nU .
\]
Put $b=\delta/(2n)$ and $a=(1-\delta)/(1-b)\le1$. Then
$S(x)=(1-b)ax+b\one$. The segments from $\zero$ to $x$ and from
$ax$ to $\one$ each have comparable endpoints. Applying concavity
on these two segments gives
\[
 H(x)\ge(1-b)\widetilde F(ax)\ge(1-b)a\widetilde F(x).
\]
Every coordinate of $y=S(x)$ is at distance at least $b$ from
both endpoints of its interval. On the $i$th coordinate line the
tangent at $y$ bounds both endpoint values from above. Since both
are nonnegative,
\[
 -\frac{\widetilde F(y)}{1-y_i}\le\partial_i\widetilde F(y)
                          \le\frac{\widetilde F(y)}{y_i}.
\]
Multiplying by $1-\delta$ gives the claimed bound. The last assertion
follows from $S(P)\subseteq P$ by convexity.
\end{proof}

If $U=0$, the lemma gives $\OPT=0$ and we return $\zero$.
Otherwise each value or full gradient of $H$ costs one corresponding
query to the original objective. In particular,
\begin{equation}\label{eq:exact-grad}
 \nabla H(x)=(1-\delta)D^{\mathsf T}\nabla F(DS(x)).
\end{equation}
For a gradient query $x$ may lie outside $P$. The argument $DS(x)$
still lies in the original cube.

\subsection{A finite sum of exact gradients}\label{sec:finite-direction}

Let $W$ be as in \eqref{eq:rand-weight}. We constrain the iterates to the set
\begin{equation}\label{eq:interior}
 \rho=\frac{\delta}{nW\Lambda},\qquad P_\rho=(1-\rho)P+\rho z .
\end{equation}
It contains $z$, and a linear maximizer over $P_\rho$ is obtained
by applying this affine map to a maximizer over $P$. Every iterate
has coordinates in $[\rho/(2n),1-\rho/2]$. We use the interior
law of Definition~\ref{def:law} throughout. Its expected direction
and candidate value at these states agree with those of the
extended law. Candidates may leave $P_\rho$, but $\phi[x]\le x$
ensures $\phi[x]\in P$.

Let $k_{\max}$ be the least nonnegative integer for which
$(1+\delta/2)^{-k_{\max}}\le\rho/(2n)$. In each program $j$, retain
all terms of the direction table in Section~\ref{sec:rules} except
the boundary terms with $k>k_{\max}$. Denote this finite list by
$\mathcal D_j$ and put
\[
 M_j=\sum_{d\in\mathcal D_j}|b_d|,\qquad
 M=\max\{1,M_1,\ldots,M_N\},\qquad
 m=\left\lceil\frac{2nW\Lambda}{\delta}\right\rceil .
\]
All the quantities in this display are independent of the objective.
Write $\psi_{d,t}$ for the query of term $d$, with $t$ ignored for
terms whose query is fixed. For $x\in P_\rho$, define
\begin{equation}\label{eq:finite-dir}
 g^{(m)}_i(x)=\frac{1}{N(1+\beta)}
   \sum_{j=1}^N\ \sum_{d\in\mathcal D_j} b_d\,l_d(x_i)
       \frac1m\sum_{h=0}^{m-1}\partial_iH(\psi_{d,h/m}[x]).
\end{equation}
The data indexed by $d$ are those of program $j$. Each gradient
in this sum supplies the partials for every coordinate.

\begin{lemma}[Discretization of the comparison]\label{lem:quadrature}
For all $x\in P_\rho$,
\[
 \|g_H(x)\|_\infty\le W\Lambda U,\qquad
 \|g^{(m)}(x)-g_H(x)\|_\infty\le\delta U/n .
\]
For every $o\in P$, set $o_\rho=(1-\rho)o+\rho z$. Then
\begin{equation}\label{eq:discrete-comparison}
 \alpha_{\rm r} H(o)\le A_H(x)
         +\ip{g^{(m)}(x)}{o_\rho-x}+2\delta U .
\end{equation}
\end{lemma}
\begin{proof}
The first estimate follows from \eqref{eq:rand-weight} and
Lemma~\ref{lem:contract}. In program $j$ we have
$Q_{k_{\max}}\le\rho/(2n)$, hence every sparse input $x_i$ satisfies
$k(x_i)\le k_{\max}$. The discarded terms have zero factor on every
coordinate. In the expectation defining $g_H$, the probabilities
$\pi_d$ cancel by \eqref{eq:rand-draw}. What remains differs from
\eqref{eq:finite-dir} only in the integrals over $t$.

For a boundary term the path $t\mapsto\Psi_{k,t}[x]$ is coordinatewise
nondecreasing. Each partial derivative along it is therefore
nonincreasing and lies between $-\Lambda U$ and $\Lambda U$. Its
left and right sums on the uniform mesh differ by at most
$2\Lambda U/m$ and bracket its integral. For each coordinate in
each program, at most one boundary term has a nonzero factor.
After weighting, the error is at most $2W\Lambda U/m\le\delta U/n$.
This argument uses no modulus of continuity of the gradient.

Apply Theorem~\ref{thm:law} to $H,x,o$. Replacing $o$ by $o_\rho$
in the inner product costs at most $n\rho W\Lambda U=\delta U$.
Replacing the direction costs at most $(\delta U/n)\|o_\rho-x\|_1
\le\delta U$. This proves \eqref{eq:discrete-comparison}.
\end{proof}

\subsection{One sampled term or the full sum}\label{sec:algorithms}

The randomized update uses a single gradient. Draw $j$ uniformly,
then draw the candidate map $\phi$ with the conditional probabilities
in Definition~\ref{def:law}. If $M_j=0$, use $\widehat g=\zero$.
Otherwise, independently of the candidate conditional on $j$, draw
$d\in\mathcal D_j$ with probability $|b_d|/M_j$ and $h$ uniformly
from $\{0,\ldots,m-1\}$. Set
\begin{equation}\label{eq:sampled-grad}
 \widehat g_i=\frac{M_j\operatorname{sgn}(b_d)}{1+\beta}\,
        l_d(x_i)\partial_iH(\psi_{d,h/m}[x]).
\end{equation}
At each fixed state the candidate has expected value $A_H(x)$
under $H$, and summing over the choices gives
$\EE[\widehat g\mid x]=g^{(m)}(x)$. In the deterministic update
we compute \eqref{eq:finite-dir} and keep the best candidate over
all programs and all maps of positive mass. Its value is at least
$A_H(x)$. Both updates satisfy
$\|\widehat g\|_2^2\le nM^2\Lambda^2 U^2$ by
Lemma~\ref{lem:contract} and $|l_d|\le1$.

\begin{lemma}[Projection using linear optimization]\label{lem:projection}
Given $d\in\RR^n$ and $\gamma>0$, at most $\lceil4n/\gamma^2\rceil$
linear optimization calls over $K$ suffice to obtain a point of
$P_\rho$ within Euclidean distance $\gamma$ of the projection of
$d$ onto $P_\rho$.
\end{lemma}
\begin{proof}
Minimize $h(u)=\|u-d\|^2/2$ over $P_\rho$. Start at $u_0=z$. At
step $j\ge0$ take $s_j$ maximizing $\ip{d-u_j}{s}$ over $P_\rho$,
put $\theta_j=2/(j+2)$ and set
$u_{j+1}=(1-\theta_j)u_j+\theta_j s_j$. Each step uses one linear
optimization call by the transformations above. For the projection
$p$ and $h_j=h(u_j)-h(p)$, we have
$\ip{u_j-d}{s_j-u_j}\le\ip{u_j-d}{p-u_j}\le-h_j$.
Expanding the quadratic gives
\[
 h_{j+1}\le(1-\theta_j)h_j+n\theta_j^2/2 .
\]
Since $\theta_0=1$, $h_1\le n/2$ for every $d$. Induction gives
$h_j\le 2n/(j+2)$ for $j\ge1$, using $j+1\le(j+2)^2/(j+3)$.
Projection optimality gives $\|u_j-p\|^2\le2h_j$, proving the claim.
\end{proof}

Both algorithms use the parameters
\begin{equation}\label{eq:steps}
 R=\left\lceil\frac{2nM\Lambda}{\delta}\right\rceil,\qquad
 T=R^2,\qquad \eta=\frac{1}{M\Lambda U R},\qquad
 \gamma=\frac{\eta\delta U}{4n}.
\end{equation}
The pseudocode first describes exact draws from finite distributions.
We bound the number of fair bits below.

\begin{algorithm}[H]
\caption{Maximization over a down-closed convex set}\label{alg:continuous}
\begin{algorithmic}[1]
\Require Value and gradient oracles for $F$ on the cube, a linear optimization oracle for $K$,
the data of Algorithm~\ref{alg:preprocess}, and a choice of randomized or deterministic updates.
\State Normalize the widths and compute $U$ as in Section~\ref{sec:init}.
       Return $\zero$ if no coordinate remains or $U=0$.
\State Form the lists $\mathcal D_j$ and parameters of
       Sections~\ref{sec:finite-direction} and~\ref{sec:algorithms}. Set $x_1\gets z$.
\For{$t=1,\ldots,T$}
 \If{using randomized updates}
   \State Draw $j,\phi$ and set $v_t\gets\phi[x_t]$. Sample $\widehat g_t$ by \eqref{eq:sampled-grad},
          using $\zero$ if $M_j=0$.
 \Else
   \State Choose $v_t$ maximizing $H(\phi[x_t])$ over the candidate support.
   \State Compute $\widehat g_t\gets g^{(m)}(x_t)$ by \eqref{eq:finite-dir}.
 \EndIf
 \State Record $v_t$ and $H(v_t)$.
 \State Use Lemma~\ref{lem:projection} to project $x_t+\eta\widehat g_t$
        onto $P_\rho$ to accuracy $\gamma$, obtaining $x_{t+1}\in P_\rho$.
\EndFor
\State Choose $t^*$ maximizing $H(v_t)$ and \Return $DS(v_{t^*})$.
\end{algorithmic}
\end{algorithm}

\begin{theorem}[Guarantees for the two updates]\label{thm:cont}
For $N\ge8$, Algorithm~\ref{alg:continuous} returns a point of $K$.
The randomized version with bounded fair-bit sampling achieves
$T_N-7/N$ in expectation and uses $O_N(n^6\log^2(2n))$ objective
queries. The deterministic version achieves $T_N-6/N$ and uses
$O_N(n^9\log^3(2n))$ objective queries. For fixed $N$ both have
worst-case polynomial bounds on the number of linear optimization
calls and arithmetic operations, independent of all coordinate
widths and objective and gradient magnitudes.
\end{theorem}
\begin{proof}
We may assume the initialization did not return $\zero$. Every
iterate lies in $P_\rho\subseteq P$. Thus $v_t\in P$ by down-closure
and $DS(v_t)\in K$ by Lemma~\ref{lem:contract}. Choose $o\in P$
with $\widetilde F(o)=\OPT$. Under exact draws, conditional on the
history through $x_t$, the mean direction is $g^{(m)}(x_t)$ in
both versions. Apply Lemma~\ref{lem:ascent} on $P_\rho$ with
comparator $o_\rho$ and $G^2=nM^2\Lambda^2 U^2$. By \eqref{eq:steps},
\[
 \frac{n}{2\eta T}+\frac{\eta G^2}{2}
       =\frac{nM\Lambda U}{R}\le\frac{\delta U}{2},
 \qquad
 \frac{2\sqrt n\,\gamma+\gamma^2}{2\eta}\le\frac{\delta U}{2},
\]
where the last inequality uses $2\sqrt n+\gamma\le4n$.
Averaging \eqref{eq:discrete-comparison} along the trajectory and
using the conditional candidate guarantee yields
\begin{align*}
 \EE F(DS(v_{t^*}))
 &\ge \frac1T\sum_t\EE H(v_t)
 \ge \frac1T\sum_t\EE A_H(x_t)
 \ge \alpha_{\rm r} H(o)-3\delta U\\
 &\ge (\alpha_{\rm r}-4\delta)\OPT
 \ge (T_N-6\delta)\OPT .
\end{align*}
Here we used $H(o)\ge(1-\delta)\OPT$, $U\le\OPT$ and
Theorem~\ref{thm:law}. The deterministic assertion follows directly.

\paragraph{Bounded sampling.}
The probabilities of $j$, the candidate, the term and the mesh
index are rational. To sample any one of these distributions,
partition the integers from $0$ to $D_0-1$ into intervals with
lengths given by the probabilities times a common denominator
$D_0$. Generate $\lceil\log_2 D_0\rceil$ independent fair bits and
retry if the resulting integer is at least $D_0$. For $D_0=1$
no bits are needed. Each trial succeeds with probability at least
$1/2$. Allow $\lceil\log_2(4T/\delta)\rceil$ trials per draw and
return $\zero$ on exhaustion. Coupling with unrestricted retries,
the probability of a different outcome is at most $\delta$ by a
union bound over at most $4T$ draws. Both outcomes are feasible
and their values lie in $[0,\OPT]$. The loss in expectation is
at most $\delta\OPT$.

\paragraph{Oracle bounds.}
For fixed $N$, $W$ and the LP tables are fixed. Thus
$k_{\max}=O_N(\log(2n))$, $M=O_N(\log(2n))$ and $m=O_N(n^3)$.
The only lists whose lengths grow with $n$ repeat the boundary
coefficient, so the sampling denominators have $O_N(\log(2n))$
bits. There are $T=O_N(n^6\log^2(2n))$ iterations. After the
initial width and value queries, a randomized iteration uses one
value query and at most one full gradient query. A deterministic
iteration uses $O_N(1)$ value queries and at most
$O_N(n^3\log(2n))$ full gradient queries, evaluating each
time-independent gradient just once. All estimates use the
original dimension as an upper bound on the retained dimension.
Finally $\gamma^{-1}=4nM\Lambda R/\delta$, so the total number
of linear optimization calls is at most the original dimension
plus $T\lceil4n/\gamma^2\rceil$. All parameter choices involving
integer cutoffs can be implemented by comparisons and elementary
arithmetic. The bounds follow.
\end{proof}

\begin{proof}[Proof of Theorem~\ref{thm:continuous-main}]
Fix $\eps>0$ and take $N=\max\{8,\lceil9/\eps\rceil\}$.
By Theorems~\ref{thm:grid} and~\ref{thm:cont}, the randomized version
of Algorithm~\ref{alg:continuous} returns $X\in K$ with
\[
 \EE F(X)\ge (T_N-7/N)\OPT\ge(\chi-8/N)\OPT\ge(\chi-\eps)\OPT .
\]
For fixed $\eps$ the algorithm runs in polynomial time and uses
$O_\eps(n^6\log^2(2n))$ objective queries. To count linear maximization
queries, \eqref{eq:steps} gives
$\gamma^{-1}=4nM\Lambda R/\delta\le 2R^2=2T$.
There are at most $n$ initial width queries and at most $T$ projections.
By Lemma~\ref{lem:projection} and the bound
$T=O_\eps(n^6\log^2(2n))$ in the proof of Theorem~\ref{thm:cont},
the total number of linear maximization queries is at most
\[
 n+T\lceil 4n/\gamma^2\rceil
 =O(nT^3)=O_\eps(n^{19}\log^6(2n)).\qedhere
\]
\end{proof}

With the same $N$, the deterministic version in Theorem~\ref{thm:cont}
achieves $T_N-6/N\ge\chi-\eps$. The offline LP computation is independent
of $n$. For rational $\eps>0$, Theorem~\ref{thm:preprocessing} gives the
interval $I_N$ and the required multipliers. By nonnegativity, both
versions attain at least $\max\{0,T_N-8/N\}$, the lower endpoint of $I_N$.

\section{A randomized algorithm for a matroid}\label{sec:rand}

We derive the matroid algorithm for Corollary~\ref{cor:discrete-rand}.
Fix $N\ge8$ and put $\delta=1/N$. From here through
Section~\ref{sec:det}, $P$ denotes the independent-set polytope,
$F$ is the multilinear extension of $f$, and $\OPT$ is the maximum
over independent sets. Theorem~\ref{thm:law} applies to $F$ with
$o=\one_O$ for every independent set $O$. For any $x\in P$ it gives
\begin{equation}\label{eq:set-comparison}
 \alpha_{\rm r} f(O)\le
 \EE_\nu F(\phi[x])+\ip{g_F(x)}{\one_O-x}.
\end{equation}
Here $\nu$ is the law of Definition~\ref{def:law}. The candidate
satisfies $\phi[x]\le x$. Thus a decomposition of $x$ allows exchange
rounding and thinning by Lemma~\ref{lem:swap}. For the direction we
estimate the partial derivatives in \eqref{eq:marginal} with set
queries. We use no fractional value or gradient queries.

\begin{theorem}[Randomized algorithm]\label{thm:rand}
For each fixed integer $N\ge8$, Algorithm~\ref{alg:shared-rand}
uses $O_N(n^5\log^2(2n))$ value queries in worst-case polynomial
time and returns an independent set $I$ with
\[
 \EE f(I)\ \ge\ (T_N-6/N)\OPT\ \ge\ (\chi-7/N)\OPT .
\]
\end{theorem}

Projected ascent requires a bound on the second moment of each update.
The interior law gives a first-moment bound in \eqref{eq:rand-weight}.
By keeping the iterates a prescribed distance from the boundary,
we can use a finite list of directions with bounded weights and
the same mean at every iterate.

\paragraph{Initialization.}
Discard all loops (elements $i$ with $\{i\}\notin\cI$) and let $E$
and $n$ denote the remaining ground set and its size. If $n\le1$, solve
the problem by enumeration. Otherwise, query the empty set and all
singletons to obtain
\begin{equation}\label{eq:U}
 U=\max\{f(\varnothing),\max_{i\in E} f(\{i\})\}\le\OPT,\qquad
 0\le f(S)\le nU\quad(S\subseteq E).
\end{equation}
The upper bound on $f(S)$ follows from
$f(S)\le\sum_{i\in S}f(\{i\})$ for nonempty $S$ by submodularity and
$f(\varnothing)\ge0$. If $U=0$, return $\varnothing$. Otherwise put
\[
 z=\one/n,\qquad \rho=\frac{\delta}{n^2 W},\qquad
 K_\rho=(1-\rho)P+\rho z .
\]
The vector $z$ is the average of the singleton indicators, so
$K_\rho\subseteq P$. Every coordinate of every point in $K_\rho$
lies in $[\rho/n,1-\rho+\rho/n]\subset(0,1)$.

\paragraph{Truncation and step sizes.}
For each program retain the first two rows of the direction list and
only $0\le k\le k_{\max}$ of the third, where $k_{\max}$ is the least
nonnegative integer with $(1+\delta/2)^{-k_{\max}}\le\rho/n$. Put
\[
 \begin{gathered}
 M_j=\sum_{d\ {\rm retained}}|b_d|,\qquad
 H_{\rm r}=\max\{1,\max_j\lceil M_j\rceil\},\\
 R=\lceil H_{\rm r} n^2/\delta\rceil,\qquad T=R^2,\qquad
 \eta=\frac{1}{H_{\rm r}nUR},\qquad \gamma=\frac{\eta\delta U}{2n}.
 \end{gathered}
\]
Algorithm~\ref{alg:shared-rand} samples one direction per update
and a single candidate at the selected output round.

\begin{algorithm}[H]
\caption{Randomized projected ascent with a shared direction}
\label{alg:shared-rand}
\begin{algorithmic}[1]
\Require Data from Algorithm~\ref{alg:preprocess}, a loopless instance with $n\ge2$, $U>0$.
\State $x_1\gets z$. Choose $J$ uniformly from $\{1,\ldots,T\}$.
\For{$s=1,\ldots,J-1$}
  \State Draw $j$ uniformly from $\{1,\ldots,N\}$.
  \If{$M_j=0$}
    \State $\widehat g\gets0$.
  \Else
    \State Draw a retained term $d$ with probability $|b_d|/M_j$.
    \State Sample $A$ by independent inclusions with probabilities $\psi_d[x_s]$ conditional on the query.
    \Statex \hspace{\algorithmicindent}\hspace{\algorithmicindent}%
       For a term $k$, integrate out the common time as in Appendix~\ref{app:rand}.
    \State For every $i$, set
    $\widehat g_i\gets
    \dfrac{M_j\,\mathrm{sgn}(b_d)}{1+\beta}\,l_d(x_{s,i})
    \big[f(A\cup\{i\})-f(A\setminus\{i\})\big]$.
  \EndIf
  \State Project $x_s+\eta\widehat g$ onto $K_\rho$ to error $\gamma$,
         storing $x_{s+1}$ as a convex combination.
\EndFor
\State Draw a fresh program uniformly and sample its candidate $\phi$.
\State \Return the rounded independent set with target marginals $\phi[x_J]$
       using Lemma~\ref{lem:swap}.
\end{algorithmic}
\end{algorithm}

\begin{proof}[Proof of Theorem~\ref{thm:rand}]
First assume exact sampling. The candidate and direction terms in
\eqref{eq:set-comparison} enter additively, so the candidate may use a
fresh program. Since $Q_{k_{\max}}\le\rho/n\le x_{s,i}$,
every discarded term has
zero factor on every coordinate of every iterate. Sampling by
absolute coefficient therefore implements the same mean as
\eqref{eq:rand-draw}. Conditional on $\psi_d$, the bracket in the
algorithm has expectation $\partial_i F(\psi_d[x_s])$ by
\eqref{eq:marginal}. Thus
\[
 \EE[\widehat g\mid x_s]=g_F(x_s),\qquad
 \|\widehat g\|_2\le H_{\rm r}n^{3/2}U ,
\]
where the bound uses \eqref{eq:U} and $|l_d(q)|\le1$.
The algorithm needs at most $n+1$ value queries per update since
all $n$ differences share $f(A)$.

Fix an optimal indicator $o$ and write $o'=(1-\rho)o+\rho z\in K_\rho$.
By \eqref{eq:rand-weight}, $\|g_F(x_s)\|_\infty\le WnU$. Hence
replacing $o$ by $o'$ in the inner product costs at most
$\rho Wn^2U=\delta U$. Consider a trajectory of $T$ updates
independent of $J$. Stopping before update $J$ gives the same
output law as the algorithm. Lemma~\ref{lem:ascent} with comparator
$o'$ bounds the average expected inner product against $o'-x_s$ by
\[
 \frac{n}{2\eta T}+\frac{\eta H_{\rm r}^2 n^3U^2}{2}
 +\frac{2\sqrt n\,\gamma+\gamma^2}{2\eta}
 \le 2\delta U .
\]
Indeed the first two terms sum to $H_{\rm r} n^2 U/R$ and
$2\sqrt n\,\gamma+\gamma^2\le 2\eta\delta U$. Applying
Theorem~\ref{thm:law} at each state and using $U\le\OPT$ gives
\[
 \EE F(\phi[x_J])\ge(\alpha_{\rm r}-3\delta)\OPT
                    \ge(T_N-5\delta)\OPT .
\]
Since $\phi[x_J]\le x_J$, Lemma~\ref{lem:swap} preserves this lower
bound in expectation. Lemma~\ref{lem:finite-sampling} implements the random
choices with fair bits in worst-case polynomial time for fixed $N$.
The additional loss is at most $\delta\OPT$, giving the guarantee
$(T_N-6/N)\OPT$. The final comparison with $\chi$ follows from
Theorem~\ref{thm:grid}.
\end{proof}

\section{A deterministic algorithm for a matroid}\label{sec:det}

For the matroid case of Theorem~\ref{thm:discrete-det}, we use the
same LP multipliers and projected ascent as in Section~\ref{sec:rand}. There the algorithm samples a direction and
rounds a candidate from a random iterate. Here we compute one direction
and one candidate distribution for each program at each iterate.
We average the directions, retain the distribution of largest mean,
and round it deterministically at the end.

\begin{theorem}[Deterministic implementation]\label{thm:det}
For every fixed integer $N\ge8$, Algorithm~\ref{alg:det} returns an
independent set $I$ with
\[
 f(I)\ge (T_N-8/N)\OPT\ge (\chi-9/N)\OPT .
\]
Its running time in the exact oracle model is polynomial in the size
of the ground set.
\end{theorem}

The direction in the discrete version of \eqref{eq:outer} must work
for every $O\in\cI$.
Estimating each marginal separately could accumulate errors over an
unknown subset. We instead take differences along a chain of prefixes.
By submodularity, the sum over any subset admits an upper and a
lower bound, each involving just two function values. The error
in each bound thus depends on the accuracy at two endpoints, regardless
of the subset size.

To apply this argument we couple the inclusion events for each element
so that they are nested as its prescribed probability increases. The
cost of the finite coupling depends on how close these probabilities
are to zero and one. We keep the dense probabilities in a fixed
interior interval and handle elements with very small $x_i$ by a
matroid local search with a potential determined by the multipliers.

Write $\delta=1/N$ and $V=\OPT$. Delete loops, returning the empty
set if no elements remain. Let $n$ denote the remaining ground set size.
Use the scale $U$ of \eqref{eq:U} and return the empty set if $U=0$.
The algorithm evaluates each required expectation by summing over
an explicit finite list. The value $V$ is used only in the proof.

\subsection{A deterministic pass for one program}\label{sec:det-pass}

Fix a state $x\in P$ and a program $j$ with value $\alpha_j$, labels
$p_\ell$, length $L$, grid step $h=1/m$ and initial density $1/a_j$.
We suppress $j$ on local parameters and use the multipliers of
\eqref{eq:grid-dual}. A pass returns a vector $d_j$ and an explicit
candidate distribution with mean value $A_j$. Its comparison
\eqref{eq:det-pass} allows us to omit one band $Q_j$ of coordinates.
Throughout the pass we break ties by a fixed order.

\paragraph{Step 1. Partition the elements and reserve capacity.}
Here $K$ and $\gamma$ are local to this pass. With $m_0=a_jN$, put
\[
 M=m_0\lfloor 4NL/m_0\rfloor,\quad K=L+1,\quad q=1-\delta,\quad
 t_b=\delta+qb,\quad r_b=t_b/M .
\]
The prescribed scales give $L\ge100m_0$ (use $\mu\le 1/a_j$
in \eqref{eq:grid-scales}--\eqref{eq:grid-size}). Thus $Mp_\ell$ is integral,
$K/M\le 0.27\delta$ and $r_b\le L/M<0.04$.
Split the ground set into
\[
 S=\{i:x_i\le1/M\},\qquad Q_j=\{i:1/M<x_i<1/a_j\},
 \qquad E_{\rm d}=\{i:x_i\ge1/a_j\}.
\]
Each dense element $i\in E_{\rm d}$ joins the first class $E_\ell$
with $p_\ell\le x_i\le (1+\delta)p_\ell$.
For any fixed $x$ the omitted bands $Q_j$ are pairwise disjoint
because $a_{j+1}=4NL\ge M$.

Give each $i\in E_\ell$ exactly $Mp_\ell$ reserved labels and
each $i\in S$ one optional label. Use the matroid of labels packable
in $M$ independent layers (Lemma~\ref{lem:matpack}). Contract all
reserved labels and identify the remaining labels with $S$. This
defines a residual matroid in which $Mx_S$ is feasible. Indeed, before
contraction assign one to each reserved label and $Mx_i$ to optional
label $i$. On every subset $Y$ of labels the total is at most
$Mx(\pi Y)\le Mr(\pi Y)$, where $\pi$ maps labels to their elements.
All entries lie in $[0,1]$. Splitting off the labels in $A\setminus Y$
for every $Y\subseteq A$ proves the rank inequalities
by \eqref{eq:matpackrank}. By Lemma~\ref{lem:matpoly} this vector is a
convex combination of independent label sets, each containing all
reserved labels. Contraction now proves the claim.

\paragraph{Step 2. Construct a finite distribution at each diagonal.}
A colored state consists of an independent set $W$ of the residual
matroid and an assignment of its elements to $H_0=MD_0$ colors.
Empty classes are allowed. Take $D_0$ to be the least multiple
of $mN$ at least $4N^3$. At a diagonal point $X=(b,\Delta w)\in\mathcal X$ let
$A_b$ be the union of the classes of a uniformly chosen subset of
$k=D_0t_b$ colors. Both $k$ and the grid increment $qD_0h$ are
positive integers. Each member of $W$ is selected with probability
$r_b=k/H_0$.

For the dense elements set
\begin{equation}\label{eq:det-precision}
\begin{gathered}
 a=\delta\min_\ell p_\ell/2,\quad y(z)=a+qz,\quad
 c_0=1-\delta/2,\quad \sigma=\delta/(10B),\\
 \gamma=\min\{a/2,h/2,ah\sigma/(16K)\},\qquad
 \zeta=\sigma\gamma/(16K),
\end{gathered}
\end{equation}
where $B$ is one plus the sum of all row multipliers, counting
both signs of a split equality. Use Lemma~\ref{lem:dense-law} with
minimum bias $a/2$ and accuracy $\zeta$ for all $y(z),y(z)+q\gamma$
at scalar grid points $z\in[0,1]$. These probabilities lie in
$[a/2,1-a/2]$. The lemma supplies all these bits on one finite
space. For each element, the inclusion events are nested as the
bias increases. For any nonnegative submodular function $g$ of the
dense elements with multilinear extension $F_g$, the resulting
set $Y(v)$ satisfies
\[
     (1-\zeta)F_g(v)\le\EE g(Y(v))\le F_g(v)
\]
simultaneously for all choices of the prescribed biases $v$.
Take the dense law independently of the colors. For each
colored state define
\[
 v_i=y(w_\ell)\quad(i\in E_\ell),\qquad Z_X=A_b\cup Y(v),
 \qquad J_R(X)=c_0\EE f(Z_X\cup R)\quad(R\subseteq S).
\]
We evaluate these means by summing over the dense list and all
$k$-subsets of colors. Only the subsets $R$ requested by the pass
need to be evaluated.

\paragraph{Step 3. Apply local search to the sparse elements.}
Starting from $W=\varnothing$, use the potential
\begin{equation}\label{eq:det-phi}
 \Phi=\sum_X\frac{q\lambda_X}{t_b(1-r_b)} J_\varnothing(X).
\end{equation}
Allow deleting one member, inserting one element, or deleting one
and inserting one, including the same element. Test every possible
destination color and require residual independence. Take the first
move in a fixed order improving $\Phi$ by more than
$\ell_0=\delta U/(240n)$, until no such move exists.
By \eqref{eq:grid-price}, $0\le\Phi\le 2nU/\delta$, so there are
at most $480n^2/\delta^2$ moves. In the analysis we average over all
destinations. The fraction of open colors is $r_b$. The factor
$1/t_b$ in \eqref{eq:det-phi} converts this fraction to $1/M$, the scale
of the residual packing.

\paragraph{Step 4. Compute the direction from prefix differences.}
Use the terminal state of Step~3. At every $X\in\mathcal X$, process
the elements of each dense class $E_\ell$ in a fixed order.
For $i\in E_\ell$, let $g_i(X)$ be the increment
when $i$ joins a growing prefix $R$ of $E_\ell$ in the function
\[
 R\longmapsto c_0\,\EE f(A_b\cup Y(v+q\gamma\one_R))/\gamma .
\]
On $S$, process elements in
decreasing order of $x_i$ and let $u_i$ be the increment at $i$ of
\begin{equation}\label{eq:det-top}
 H_{\rm top}(R)=
 q(J_R-J_\varnothing)+
 \left(\frac{q}{1-r_L}-q\right)(J_{R\cap W}-J_\varnothing)
 \qquad(R\subseteq S),
\end{equation}
where all values are at $(L,\one)$. With $m_i(Z)=f(Z\cup\{i\})-f(Z)$,
define the pass direction $d_j$ coordinatewise by
\begin{equation}\label{eq:det-vector}
 (d_j)_i=
 \begin{cases}
 -\displaystyle\sum_X\kappa_{\ell X}\,\frac{p_\ell}{x_i}g_i(X),
                       & i\in E_\ell,\\[2mm]
 \displaystyle\underbrace{c_0 q\sum_X
   \frac{\lambda_X\,\EE m_i(Z_X)}
        {1-r_b\one_{\{i\in W\}}}}_{d_i^S}
                  -\lambda_*u_i, & i\in S,\\[2mm]
 0, & i\in Q_j .
 \end{cases}
\end{equation}

\paragraph{Step 5. Save a distribution for rounding.}
For each $X\in\mathcal X_{\rm c}$, so $b\le1$ and $w\le p$, replace
the uniform $k$-subset of colors by independent openings, each with
probability $r_b$. Denote the resulting union of classes by
$\widetilde A_b$ and keep the dense law unchanged. Return $d_j$
and a distribution attaining
\[
       A_j=\max_{X\in\mathcal X_{\rm c}}
              \EE f(\widetilde A_b\cup Y(v)).
\]
The mean here is unscaled. Independent openings allow us to apply
Lemma~\ref{lem:rounddet}, since all membership bits are increasing
functions of independent ordered variables. The marginal probabilities
are bounded by $p_\ell$ on $E_\ell$ and $1/M$ on $W$, since
$y(p_\ell)\le p_\ell$ and $t_1=1$. These upper bounds form a feasible
vector by the reserved packing. Hence the marginal vector belongs to
$P$ and has a common denominator bounded in terms of $N$ alone.

\subsection{The one-step comparison for a deterministic pass}

\begin{lemma}[Deterministic pass]\label{lem:det-pass}
Fix $x\in P$ and a program $j$. The outputs of the pass in
Section~\ref{sec:det-pass} satisfy the following inequality
simultaneously for all $O\in\cI$.
\begin{equation}\label{eq:det-pass}
 \alpha_j(1-4\delta)f(O\setminus Q_j)
 \le A_j+\ip{d_j}{\one_O-x}+\delta V.
\end{equation}
\end{lemma}

\begin{proof}
Fix $O\in\cI$ and write $o=\one_O$. We use $O$ only to construct
tables for the proof of the comparison. The algorithm evaluates the
diagonal quantities of Steps~2--5 without knowing $O$.

For the analysis, retain each $i\in O\cap E_\ell$ independently
with probability $p_\ell/x_i$. At off-diagonal points give retained
elements bias $y(z_\ell^+)$ and the others in $E_\ell$ bias
$y(z_\ell^-)$. Extend $J_R$ by averaging over these choices.
With $T=O\cap S$ and $T'=T\cap W$ set
\begin{equation}\label{eq:det-H}
 G=J_\varnothing,\qquad
 H=G+\frac q{1-r_b}(J_{T'}-G)+q(J_T-J_{T'}),\qquad D=H-G .
\end{equation}
The factor $1/(1-r_b)$ compensates for a member of $T'$ already
included through its color. It makes $D$ decreasing even when
some insertion gains are negative.

We collect the terms in \eqref{eq:grid-dual} using the row estimates
proved in Lemma~\ref{lem:det-estimates} of Appendix~\ref{app:det-comparison}.

\emph{Witness and candidates.}
The witness satisfies $H(0,e^{\rm den})\ge(1-4\delta)f(O\setminus Q_j)$.
At each candidate point $X$, the switch from a fixed number of open
colors to independent openings preserves at least a $c_0$ fraction
of the unscaled mean by \eqref{eq:det-proxy}. Since $G$ includes
this factor, $G(X)\le A_j$. Thus $\sum_X\theta_XG(X)\le A_j$.

\emph{Dense coordinates.}
For each $E_\ell$, sum the prefix differences $g_i(X)$ over the
retained elements and over their complement. By
\eqref{eq:det-chain} the same prefix computation bounds both sums
for every realization of the retained set. After averaging, the
two resulting slopes are
\[
 s_{\ell+}(X)=\sum_{i\in E_\ell}o_i(p_\ell/x_i)g_i(X),\qquad
 s_{\ell-}(X)=\sum_{i\in E_\ell}g_i(X)-s_{\ell+}(X).
\]
The slope bounds hold up to $\sigma V$. The balance residual is
\begin{equation}\label{eq:det-dense-residual}
 R_\ell^s(X)=\sum_{i\in E_\ell}(p_\ell/x_i)g_i(X)(o_i-x_i).
\end{equation}
Multiplying by $-\kappa_{\ell X}$ and summing over $\ell,X$ gives
the dense part of $\ip{d_j}{o-x}$ in \eqref{eq:det-vector}.

\emph{Sparse coordinates.}
For the sparse slope $s_b$ in \eqref{eq:det-slope}, local optimality
in Step~3 and the prefix minorant of $H_{\rm top}$ in Step~4 yield
the respective bounds
\begin{equation}\label{eq:det-sparse-bounds}
\begin{aligned}
 \sum_X\lambda_X[D(X)-s_b(X)]
   &\le\ip{d^S}{o_S-x_S}+0.35\delta V,\\
 -\lambda_* D(L,\one)
   &\le-\lambda_*\ip{u}{o_S-x_S}+0.27\delta V.
\end{aligned}
\end{equation}
The remaining row inequalities required by \eqref{eq:grid-dual}
hold up to $\sigma V$. By \eqref{eq:robust} their total cost,
including the dense slope errors, is at most $B\sigma V=0.1\delta V$.
Combining the estimates gives \eqref{eq:det-pass}, since the
total loss is at most $(0.1+0.35+0.27)\delta V<\delta V$.
\end{proof}

\subsection{Averaging the directions and rounding the best candidate}

For a single pass, the left side of \eqref{eq:det-pass} excludes
$Q_j$. At a fixed $x$ the sets $Q_j$ are disjoint, so averaging
the passes gives a comparison with the full optimum.

\begin{lemma}[Averaged comparison]\label{lem:det-average}
At any $x\in P$, let $d=N^{-1}\sum_jd_j$. For each optimal set $O$,
\[
 (T_N-6\delta)V\le N^{-1}\sum_j A_j+\ip{d}{\one_O-x}.
\]
\end{lemma}
\begin{proof}
Fix an optimum $O$. At a given iterate set $O_0=O$ and
$O_j=O_{j-1}\setminus Q_j$ for $j=1,\ldots,N$. Since the bands
are disjoint, deleting $Q_j$ removes the same elements from
$O_{j-1}$ as from $O$. Diminishing returns therefore gives
\[
 \sum_{j=1}^N \bigl[V-f(O\setminus Q_j)\bigr]
 \le \sum_{j=1}^N\bigl[f(O_{j-1})-f(O_j)\bigr]
 = V-f(O_N)\le V .
\]
Thus $\sum_j f(O\setminus Q_j)\ge(N-1)V$.
Since $T_N\le\alpha_j$ and $(1-4\delta)(1-\delta)\ge1-5\delta$,
averaging \eqref{eq:det-pass} gives the claim using $0\le T_N\le1$.
\end{proof}

Put $D_0^{\rm out}=\max_j (4+B_j/\gamma_j)$, using the local values
from \eqref{eq:det-precision}, and $W_0=n^2D_0^{\rm out}U$.
Each direction has Euclidean norm at most $W_0$. Indeed
$|g_i(X)|\le nU/\gamma_j$, $|d_i^S|\le 2nU$ and $|u_i|\le nU$,
since the coefficients of the two gains in \eqref{eq:det-top}
sum to at most one. Use
\[
 \eta=\frac{\delta U}{2W_0^2},\qquad
 \gamma_{\rm p}=\frac{\eta\delta U}{6n},\qquad
 T_{\rm out}=\left\lceil\frac{2n}{\eta\delta U}\right\rceil .
\]

\begin{algorithm}[H]
\caption{Deterministic maximization with $N$ prescribed programs}
\label{alg:det}
\begin{algorithmic}[1]
\Require Value and independence oracles, data from Algorithm~\ref{alg:preprocess}.
\State Delete loops. If no elements remain, return $\varnothing$.
\State Compute $U$ by \eqref{eq:U}. If $U=0$, return $\varnothing$.
\State Set $x\gets0$ and initialize the best mean to $-\infty$.
\For{$t=1,\ldots,T_{\rm out}$}
  \For{$j=1,\ldots,N$}
    \State Run Steps~1--5 of Section~\ref{sec:det-pass} at $(x,j)$ to obtain $d_j$ and a law of mean $A_j$.
    \If{$A_j$ exceeds the best mean}
       \State Save this law and set the best mean to $A_j$.
    \EndIf
  \EndFor
  \State $d\gets N^{-1}\sum_jd_j$.
  \State Project $x+\eta d$ onto $P$ to accuracy $\gamma_{\rm p}$ by Lemma~\ref{lem:mat-projection}, updating $x$.
\EndFor
\State \Return the rounding of the best saved law by Lemma~\ref{lem:rounddet}.
\end{algorithmic}
\end{algorithm}

\begin{proof}[Proof of Theorem~\ref{thm:det}]
Fix an optimal set $O$. Apply Lemma~\ref{lem:det-average} at
each iterate with this same $O$.
By Lemma~\ref{lem:ascent}, the average inner product over all rounds
is at most
\[
 \frac{n}{2\eta T_{\rm out}}+
 \frac{2\sqrt n\,\gamma_{\rm p}+\gamma_{\rm p}^2}{2\eta}
 +\frac{\eta W_0^2}{2}
 \le\frac34\delta U\le\delta V.
\]
The best saved mean is therefore at least $(T_N-7\delta)V$.
Lemma~\ref{lem:rounddet} preserves that lower bound. This implies
the stated guarantee since $\chi\le T_N+\delta$ by
Theorem~\ref{thm:grid}.

All table parameters and color counts depend only on $N$. Each pass
uses polynomially many local moves and evaluations of explicit laws
of polynomial support, by Lemma~\ref{lem:dense-law}. Each state test
reduces to packing polynomially many labels. Both $T_{\rm out}$ and
$\gamma_{\rm p}^{-1}$ are polynomial in $n$ at fixed $N$, independently
of $U$. Lemma~\ref{lem:mat-projection} implements every update with the
independence oracle. Lemma~\ref{lem:rounddet} takes polynomial time
on the saved law. This proves the running time bound.
\end{proof}

\section{Discrete maximization under a fixed number of knapsacks}
\label{sec:knapsack}

The constraint $|S|\le k$ defines a uniform matroid. A general
knapsack need not define a matroid. To prove the knapsack guarantees
in Corollary~\ref{cor:discrete-rand} and Theorem~\ref{thm:discrete-det},
we reduce the problem to a polynomial number of partition matroid
instances. The reduction preserves determinism and uses only set values.
Gupta, Nagarajan and Ravi~\cite[Section~3.2]{GNR} approximate one
knapsack by a family of partition matroids with a small increase
in capacity. Here we group cost vectors for all resources together
and create slack before rounding so that the outputs obey the original
budgets. Kulik, Shachnai and Tamir~\cite{KST} transfer guarantees
from the multilinear relaxation to a fixed number of knapsacks by
randomized rounding and also study deterministic rounding with
access to the extension. Our reduction uses the discrete matroid
algorithms as subroutines.

\subsection{Reduction to partition matroids}
\begin{lemma}[A fixed number of knapsacks]\label{lem:knapsack}
Fix an integer $d\ge1$ and $0<\eps<1$. Let $f:2^E\to\RR_{\ge0}$ be
submodular and let $w_{ri},B_r$ be nonnegative rationals. Under the
constraints
\[
   w_r(S):=\sum_{i\in S}w_{ri}\le B_r\qquad (1\le r\le d),
\]
there is a deterministic polynomial-time $(\chi-\eps)$-approximation in
the value-oracle model. The randomized matroid algorithm gives the
same guarantee in expectation.
\end{lemma}

\begin{proof}
Write $n=|E|$, let $O$ be optimal and put $\OPT=f(O)$. Set
\[
 h=\lceil 2d/\eps\rceil,\qquad
 \tau=1/(4h),\qquad \delta=\tau/(4d).
\]
Enumerate all feasible $A$ of size at most $h$, keeping each as a
candidate. For each $A$ of size $h$, discard from $E\setminus A$ every
item infeasible together with $A$. Divide each remaining cost
in resource $r$ by $B_r-w_r(A)$, taking all costs in that resource to
be zero if the denominator vanishes. Denote the normalized vectors
by $c_i\in[0,1]^d$ and write $c(R)=\sum_{i\in R}c_i$.
Skip the residual problem if no items remain.

\paragraph{Creating slack.}
If $|O|\le h$, the enumeration already finds an optimum. Otherwise consider the enumerated $A$
obtained by picking $h$ items of $O$ successively by largest marginal
gain. These gains are nonincreasing and sum to
$f(A)-f(\varnothing)\le\OPT$. Thus every $i\in O\setminus A$ has
$f(A\cup\{i\})-f(A)\le\OPT/h$.

Starting with $S=O$, process the resources in turn, deleting only
items outside $A$. Skip resource $r$ if $c_r(S\setminus A)\le1-\tau$.
If some item in $S\setminus A$ costs at least $\tau$ in this resource,
delete it and move to the next resource. Diminishing returns bounds
the loss by $\OPT/h$. If all such costs are smaller, accumulate
items of $S\setminus A$ until their cost reaches $\tau$, and repeat
with unused items to obtain $h$ disjoint groups $G_j$ of costs in
$[\tau,2\tau)$. There is enough total cost since $2h\tau<1-\tau$.
By submodularity, deleting the groups successively costs at least
the sum of their individual losses measured at $S$, so
\[
 \sum_{j=1}^h\bigl(f(S)-f(S\setminus G_j)\bigr)
 \le f(S)-f\Bigl(S\setminus\bigcup_jG_j\Bigr)\le\OPT.
\]
Delete just one group of loss at most $\OPT/h$. This argument is
only for the analysis. It gives a residual set $R=S\setminus A$ with
\[
 c(R)\le(1-\tau)\one,\qquad
 f(A\cup R)\ge(1-d/h)\OPT .
\]

\paragraph{Enumerating partition matroids.}
For each guess $A$, round costs up as follows. If $t_i=\|c_i\|_\infty
\le\delta/n$, replace $c_i$ by $(\delta/n)\one$. Otherwise take the
power of two $u_i\in[t_i,2t_i)$ and round every coordinate up to a
multiple of $\delta u_i$. The distinct rounded vectors $v_1,\ldots,v_m$
partition the items into classes $E_1,\ldots,E_m$. There are
$O_{d,\eps}(\log(2n))$ classes since each of the logarithmically many
scales allows at most $(1+1/\delta)^d$ vectors.
For the set $R$ above, $\sum_{i\in R}t_i\le\sum_r c_r(R)\le d$.
Thus rounding increases each total cost by at most
$\delta+2d\delta\le\tau-\delta$. Writing $k_j=|R\cap E_j|$ gives
$\sum_j k_jv_j\le(1-\delta)\one$.

Set $a_j=\|v_j\|_\infty>0$ and $\gamma=\delta/m$. Enumerate all
nonnegative integer vectors $z$ with $\sum_j z_j\le d/\gamma+m$.
Use class capacities $q_j=\lfloor z_j\gamma/a_j\rfloor$ and keep
the partition matroid only if $\sum_jq_jv_j\le\one$. Every independent
set together with $A$ is feasible. For the chosen $A$, one guess is
$z_j=\lceil k_ja_j/\gamma\rceil$ since
$\sum_j k_ja_j\le\sum_r\sum_j k_j(v_j)_r\le d$.
It has $q_j\ge k_j$ and $(q_j-k_j)v_j\le\gamma\one$, so it passes
the test and contains $R$ as an independent set.

On each retained matroid apply Theorem~\ref{thm:det} or
Theorem~\ref{thm:rand} to the nonnegative submodular function
$T\mapsto f(A\cup T)$, using $N=\max\{8,\lceil18/\eps\rceil\}$
for accuracy $\eps/2$. The residual objective may have positive value at the empty set.
Return the best candidate
over all guesses, including the sets $A$ themselves. Its value
(in expectation for the randomized version) is at least
$\max\{0,\chi-\eps/2\}(1-d/h)\OPT\ge(\chi-\eps)\OPT$ since $\chi\le1$.
For each $A$ there are at most $\binom{d/\gamma+2m}{m}
=2^{O_{d,\eps}(m)}$ vectors to try, polynomially many in $n$.
All cost and capacity calculations use polynomially many bits.
\end{proof}

\begin{proof}[Proof of Corollary~\ref{cor:discrete-rand}]
Take $N=\max\{8,\lceil9/\eps\rceil\}$. For a matroid,
Theorem~\ref{thm:rand} gives expected value at least
$(T_N-6/N)\OPT\ge(\chi-7/N)\OPT\ge(\chi-\eps)\OPT$
using $O_\eps(n^5\log^2(2n))$ value queries.

For the independence queries, Algorithm~\ref{alg:shared-rand} uses at
most $T=R^2=O_\eps(n^4\log^2(2n))$ updates by the proof of
Lemma~\ref{lem:finite-sampling}. Its parameters give
$\gamma^{-1}=2H_{\rm r}n^2R/\delta\le 2T$. Each projection takes at
most $B=\lceil4n/\gamma^2\rceil=O(nT^2)$ greedy scans, each using
at most $n$ independence queries
(Lemmas~\ref{lem:mat-projection} and~\ref{lem:matpoly}).
The output iterate is a mixture of at most $B+n$ independent sets,
since the common point $z=\one/n$ is a mixture of $n$ singletons.
We round only once. Including the initial loop tests and the rounding
of Lemma~\ref{lem:swap}, the number of independence queries is
\[
 O\bigl(n+nTB+n^2(B+n)\bigr)=O_\eps(n^{14}\log^6(2n)).
\]
For a cardinality bound we use the uniform matroid and test
independence by counting elements.

For $0<\eps<1$ and fixed $d$, Lemma~\ref{lem:knapsack} applies the
randomized matroid algorithm at accuracy $\eps/2$ to
$n^{O_{d,\eps}(1)}$ partition matroids. Each query to
$S\mapsto f(A\cup S)$ costs one value query to $f$, and the explicit
block capacities determine independence. Including the evaluation
of all candidates, this gives $n^{O_{d,\eps}(1)}$ value queries
and no constraint queries. For $\eps\ge1$, the empty set suffices.
\end{proof}

\begin{proof}[Proof of Theorem~\ref{thm:discrete-det}]
Set $N=\max\{8,\lceil9/\eps\rceil\}$. By Theorem~\ref{thm:det}, the
deterministic matroid algorithm returns an independent set $I$ with
\[
 f(I)\ge(T_N-8/N)\OPT\ge(\chi-9/N)\OPT\ge(\chi-\eps)\OPT .
\]
For fixed $N$ its polynomial running time in the exact oracle model
bounds both the value and independence queries by $n^{O_\eps(1)}$.
For a uniform matroid we again test independence by cardinality.
For $0<\eps<1$, the reduction of Lemma~\ref{lem:knapsack} enumerates
the guesses deterministically and keeps the best feasible candidate.
Using the deterministic algorithm at accuracy $\eps/2$ in each call
therefore gives the claimed ratio with $n^{O_{d,\eps}(1)}$ value
queries, by the same count as in Corollary~\ref{cor:discrete-rand}.
For $\eps\ge1$, return the empty set.
\end{proof}

\subsection{Dependence on the number of constraints}\label{sec:budget-thresholds}
Write $D_d,R_d,Q_d$ for the deterministic time, randomized time and
randomized query thresholds with at most $d$ knapsack constraints.
Here $d$ is fixed, time is polynomial in the ground set size and
the encoding length of the rational costs and budgets, and the
query threshold permits polynomially many expected set queries
with unrestricted computation.
For any $c>\chi$, fix a balanced test with $k$ pairs and score below $c$.
In the hard set instances of Section~\ref{sec:set-hard}, $k$ is fixed as the
block sizes grow. Each block bound is a single knapsack constraint
with weights in $\{0,1\}$. Thus $Q_k\le c$, whereas Lemma~\ref{lem:knapsack}
gives $\chi\le D_d\le R_d\le Q_d$ for every fixed $d$. Consequently
\[
 \inf_{d\ge1} D_d=\inf_{d\ge1} R_d=\inf_{d\ge1} Q_d=\chi.
\]

For comparison let $D_{\mathrm{card}},R_{\mathrm{card}},Q_{\mathrm{card}}$
denote the same thresholds for the single constraint $|S|\le k$.
Aggarwal and Lu~\cite[Section~8.4, Lemma~8.5 and Corollary~8.6]{AL}
give the oracle upper bound $\beta_*\approx0.47043868138$ already
for cardinality. Their construction replicates the elements of one
block and estimates the effect of relaxing the other block constraints.
The upper bound also holds for polynomial expected query counts.
Indeed, if the expected count is at most $p(n)$, stop after
$\lceil p(n)/\eta\rceil$ queries and return the empty set on
exhaustion. By Markov's inequality this changes the expected value
by at most $\eta\OPT$. Taking fixed $\eta>0$ smaller than any
proposed improvement over $\beta_*$ would contradict the bound
for a worst-case polynomial query budget.

The classes are nested, so for every fixed $d\ge1$,
\[
 \chi\le R_d\le R_1\le R_{\mathrm{card}}\le Q_{\mathrm{card}}\le\beta_* .
\]
The same inclusions give $Q_d\le Q_1\le Q_{\mathrm{card}}$. Since
$D_{\mathrm{card}}\ge \chi$ by the uniform matroid algorithm and
$D_d\ge \chi$ by Lemma~\ref{lem:knapsack}, proving $\chi=\beta_*$
would identify all these thresholds for every fixed $d$ and for
cardinality. Our proof leaves this numerical equality open. 

We can also bound the rate at which $Q_d$ approaches $\chi$. The test in the proof of Theorem~\ref{thm:grid} for a
minimizing program uses one pair per dense label and one additional
pair. By the proof of Theorem~\ref{thm:preprocessing} there are at
most $K_1 N^2\log N$ pairs for an absolute constant $K_1$. Keeping this number of pairs fixed while letting the smoothing
and rational approximation errors tend to zero gives tests of score
arbitrarily close to or below
$T_N+1/N\le \chi+3/N$ by \eqref{eq:law-sandwich}.
Hence $Q_d\le \chi+3/N$ whenever $d\ge K_1 N^2\log N$. Taking $N$ of order
$\sqrt{d/\log d}$ with a sufficiently small constant yields
$Q_d\le \chi+O(\sqrt{(\log d)/d})$ as $d\to\infty$.

\section{Equality of the thresholds}\label{sec:close}

For $a\in\{\mathrm{DR},\mathrm{set}\}$ let
$\Dtime^{a}$ and $\Rtime^{a}$ be the suprema of the ratios attainable
in deterministic and randomized polynomial time in the corresponding
model of Section~\ref{sec:prelim}. Let $\Rquery^{a}$ denote the
supremum for randomized algorithms with a polynomial bound on the
expected number of objective queries and unrestricted computation.
We require almost sure termination and feasible output. The
guaranteed ratio must hold in every dimension.

\begin{corollary}[Equality of the LP values and algorithmic thresholds]\label{cor:thresholds}
For each $a\in\{\mathrm{DR},\mathrm{set}\}$,
\[
 \boxed{P_*=\Pset=D_*=\Dset=\Dtime^{a}=\Rtime^{a}=\Rquery^{a}=\chi.}
\]
\end{corollary}
\begin{proof}
Theorem~\ref{thm:continuous-main} and its deterministic counterpart
give the continuous guarantees for every $\eps>0$, while
Theorem~\ref{thm:continuous-hard} rules out every fixed ratio above $\chi$.
For matroids, Theorems~\ref{thm:rand} and~\ref{thm:det} give the
algorithmic guarantees, and Section~\ref{sec:set-hard} gives the
matching query lower bound. By
\eqref{eq:law-sandwich} we have $0\le \chi-P_*\le3/N$ for every
$N\ge8$, so $P_*=\chi$. All the remaining LP values lie in $[P_*,\chi]$
by \eqref{eq:set-weak}.
\end{proof}

Together with the guarantee of Aggarwal and Du~\cite{AD} and the
cardinality upper bound of Aggarwal and Lu~\cite{AL}, this gives
$2\sqrt3-3\le \chi\le\beta_*$ without evaluating the finite LPs.
A single universal law need not attain the supremum for this argument
to hold. For an example of an optimal law with the candidate fixed
in advance, see Appendix~\ref{app:example}.

\pdfbookmark[1]{Statement on the use of AI}{ai-use}
\section*{Statement on the use of AI}

The main results, proof arguments, and initial draft of this manuscript
were developed with substantial assistance from OpenAI GPT, and
subsequent stylistic and structural polishing was carried out with
assistance from Google Gemini. We take full responsibility for checking
the proofs and for the accuracy of the claims.

\begingroup
\pdfbookmark[1]{References}{refs}
\small
\AddToHookNext{cmd/thebibliography/after}{\setlength{\rightskip}{0pt plus 1em}\interlinepenalty=10000}
\newif\ifuseembeddedreferences
\useembeddedreferencestrue
\IfFileExists{references.bib}{%
  \bibliographystyle{alpha}%
  \bibliography{references}%
  \IfFileExists{\jobname.bbl}{\useembeddedreferencesfalse}{}%
}{}
\ifuseembeddedreferences
\newcommand{\etalchar}[1]{$^{#1}$}

\fi
\endgroup

\appendix
\section{The two-chain comparison and a shared law}\label{app:example}

\subsection{The ordered two-chain comparison}\label{sec:chains}

Fix $B\ge1$. We ask how large a coefficient can hold uniformly in
\eqref{eq:outer} with $A_F(x)=F(\phi_B[x])$ and $e=0$. We first give
an ordered proof for multilinear extensions $F$ of nonnegative
submodular functions. We then give a shared rule for all nonnegative
$C^1$ DR functions and arbitrary fractional comparators in the cube.
For a state $x\in[0,1]^n$, define

\[
 y_i=\phi_B(x_i),\qquad \phi_B(v)=\frac{v}{B+v},\qquad
 \alpha_B=\frac{1}{1+B+1/(4B)}=\frac{4B}{(2B+1)^2}.
\]
Then $y\le x$. Starting from $\zero$ and $\one$, move two points
to $y$ by setting a single coordinate to its final value at every
step. Both chains follow the same order of increasing
$k_i=x_i(1-x_i)/B$, with fixed tie breaking. Let $L^{(i)}$ and
$U^{(i)}$ be their positions just before processing $i$. Put
\begin{equation}\label{eq:chain-field}
 A_i=\partial_iF(L^{(i)}),\qquad H_i=\partial_iF(U^{(i)}),\qquad
 D_i=(1-y_i)A_i+y_iH_i .
\end{equation}

\begin{proposition}[Two-chain comparison]\label{prop:chain}
For all $O\subseteq E$, with $o=\one_O$,
\[
 \alpha_B\big(f(O)+Bf(\varnothing)\big)
 \le F(y)+\ip{\alpha_B D}{o-x}.
\]
At $B=1$ this gives the multilinear comparison of
Aggarwal and Lu~\cite[Lemma~4.1]{AL} at diagonal level zero.
\end{proposition}
\begin{proof}
Move a third point from $o$ to $y$ in the same order. Its position
before each step lies between the positions of the two chains.
When $o_i=1$, its loss at this step is at most $(1-y_i)A_i$ by DR.
When $o_i=0$, the loss is at most $-y_iH_i$. These bounds use
linearity in coordinate $i$. Adding them and collecting the terms
in $o-x$ gives
\[
 f(O)-F(y)\le\ip{D}{o-x}
   +\sum_i\big[x_i(1-y_i)A_i-(1-x_i)y_i H_i\big].
\]
The choice of candidate ensures
$x_i(1-y_i)=By_i$ and $(1-x_i)y_i=k_i(1-y_i)$.
Thus the first sum telescopes to $B(F(y)-F(\zero))$.
Writing $W_j$ for the upper-chain value after step $j$, and $k_{(j)}$
for the corresponding weight, the second sum is
\[
 \sum_{j=1}^n k_{(j)}(W_j-W_{j-1})
 =k_{(n)}W_n-k_{(1)}W_0
  -\sum_{j<n}(k_{(j+1)}-k_{(j)})W_j
 \le\frac{F(y)}{4B}.
\]
This is where the order and nonnegativity enter. Rearrangement proves
the claim.
\end{proof}

With $B=1$ this gives coefficient $4/9$. For the implementation,
remove loops and handle the trivial cases as in
Section~\ref{sec:rand}, so that $n\ge2$ and the
quantity $U$ in \eqref{eq:U} is positive.
To estimate $\alpha_B D$, draw $i$ uniformly, take the lower background with
probability $1-y_i$ and the upper one otherwise, and draw the random
set in \eqref{eq:marginal} at that background. Multiply the observed
marginal by $n\alpha_B$ and return it in coordinate $i$, with zeros
elsewhere. This has norm at most $n^2U$, so the projected iteration
with sufficiently many rounds and exchange rounding gives the
$4/9-\eps$ guarantee at $B=1$ \cite[Corollary~8.2]{AL}.
Taking $T=m^2$ with $m=\lceil 4n^3/\eps\rceil$,
$\eta=1/(n^2Um)$ and $\gamma=\eta\eps U/(8n)$ makes the bound in
Lemma~\ref{lem:ascent} at most $\eps U$ for $0<\eps\le1$.
Here $B=1$ and rational projection steps suffice. The fair-bit
implementation can use a smaller accuracy budget as in
Appendix~\ref{app:rand}.

\begin{lemma}[Upper bound for the prescribed candidate]\label{lem:fixed-bound}
For $B\ge1$, a comparison \eqref{eq:outer} with $A_F(x)=F(\phi_B[x])$
and $e=0$ valid for all instances has $\alpha\le\alpha_B$.
\end{lemma}
\begin{proof}
Take $F(u,v)=u+v-2uv$ and $x=(1/2,1/2)$
in the rank-one uniform matroid polytope. Average \eqref{eq:outer} with $e=0$
over the two singleton comparators. Their mean is $x$, so the entire
direction term vanishes for \emph{every} direction independent of the
comparator. At the proposed candidate,
\begin{equation}\label{eq:edge}
 \alpha\le F(\phi_B[x])=2\phi_B(1/2)(1-\phi_B(1/2))=\alpha_B .
\end{equation}
\end{proof}

Taking $B<1$ would violate $\phi_B(v)\le v$ for
$0<v<1-B$. Aggarwal and Du~\cite[Theorem~4.2]{AD} take
$B=\sqrt3/2$, use $1-e^{-v}$ for $v\le1-B$ and change the comparison
field accordingly.

\subsection{A shared law for the same candidate}

The ordered construction in \eqref{eq:chain-field} moves one
coordinate at a time. Breaking ties by element index can give
different intermediate values to coordinates with equal $x_i$.
Such a point cannot be written as $\psi[x]$ for a scalar function
$\psi$. To realize the coefficient of Proposition~\ref{prop:chain}
in the model of Section~\ref{sec:dual}, we move tied coordinates
together along continuous paths. The choice of speeds lets us bound
a weighted upper-chain integral by the final candidate value.

\begin{proposition}[Optimal law for the fixed candidate]\label{prop:fixed-map}
For $B\ge1$ the optimum in \eqref{eq:comparison} with
$\phi=\phi_B$ almost surely is $\alpha_B=4B/(2B+1)^2$.
\end{proposition}
\begin{proof}
Lemma~\ref{lem:fixed-bound} gives the upper bound. Write $k(v)=v(1-v)/B$
and $K=1/(4B)$. The scalar time parameter varies over $[-1,K+1]$.
Set $\tau=\min(K,\max(t,0))$ and $r_+=\max(r,0)$. Define
\[
 U_t(v)=
 \begin{cases}
  (-t)_+, &v=0,\\
  1-(1-\phi_B(1/2))(t-K)_+, &v=1/2,\\
  \displaystyle\left(1+\frac{B(\tau-k(v))_+}{v(K-k(v))}\right)^{-1},
       &\text{otherwise},
 \end{cases}
 \qquad L_t(v)=\frac{v}{B}(1-U_t(v)).
\]
The upper path decreases from $1$ to $\phi_B(v)$, the lower path
increases from $0$ to the same target. The extra time intervals
handle the two singular inputs separately. Each path is piecewise
smooth and continuous. With dots denoting time derivatives, the
choice of speed ensures, almost everywhere for each $v$,
\begin{equation}\label{eq:clock}
 (\tau-k(v))\dot U_t(v)=-\dot\tau\,U_t(v)(1-U_t(v)).
\end{equation}
For the last branch differentiate the rational expression after
$\tau$ reaches $k(v)$, and note that both sides vanish before then.
On the two extra intervals the moving coordinate has $k(v)=\tau$.

Write $U=U_t[x]$, $L=L_t[x]$ and $y=\phi_B[x]$. Define
\[
 D_i=\int_{-1}^{K+1}
 \big[-\dot U_i\,\partial_i F(L)+\dot L_i\,\partial_i F(U)\big]\dd t .
\]
To generate the law, draw $t$ uniformly on the time interval and
with equal probabilities set
\[
 (\psi,a)=(L_t,-2(K+2)\alpha_B\dot U_t)
 \quad\text{or}\quad
 (\psi,a)=(U_t,2(K+2)\alpha_B\dot L_t).
\]
Set derivatives to zero at breakpoints. This realizes $g_F(x)=\alpha_B D$
and $\EE|a(v)|=\alpha_B$ for every $v$, since the total distances
traveled by the two scalar paths sum to one.

Fix any $o\in[0,1]^n$ and let $Z_i=o_i U_i+(1-o_i)L_i$. Then $Z$ moves from
$o$ to $y$ between $L$ and $U$. The DR inequalities give
\[
 -\frac{\dd}{\dd t}F(Z)
 \le \sum_i\big[o_i(-\dot U_i)\partial_iF(L)
                    -(1-o_i)\dot L_i\,\partial_iF(U)\big].
\]
Integrate and extract $\ip{D}{o-x}$. The identities
$-x_i\dot U_i=B\dot L_i$ and
$-(1-x_i)\dot L_i=k(x_i)\dot U_i$ yield
\[
 F(o)-F(y)\le\ip{D}{o-x}+B(F(y)-F(\zero))+R,\qquad
 R=\int\sum_i k(x_i)\dot U_i\,\partial_iF(U)\,\dd t .
\]
Use \eqref{eq:clock} to replace $k(x_i)\dot U_i$ and integrate the
term $\tau\,\frac{\dd}{\dd t}F(U)$ by parts. This gives
\[
 R=K F(y)-\int\dot\tau\left[
 F(U)-\sum_i U_i(1-U_i)\partial_iF(U)\right]\dd t .
\]
The expression in brackets is nonnegative. Starting at $U$, decrease
to zero exactly the coordinates with positive partial derivatives
there. Along this move their derivatives can only increase. The
resulting function value is nonnegative, so
$\sum_i U_i[\partial_i F(U)]_+\le F(U)$, as required.
Thus $R\le K F(y)$. Multiplication by $\alpha_B$ finishes the proof.
\end{proof}

This realization only needs first moments. Even if the scalar speeds are
large, a bounded estimator is available at a given $x$. Choose $i$ uniformly,
draw $U_i$ uniformly in $[y_i,1]$ and invert its decreasing segment to
obtain the time. Its density is $-\dot U_i/(1-y_i)$. Use $L$ with
probability $1-y_i$ and $U$ otherwise. At this chosen background $W$,
return $n\alpha_B\partial_iF(W)e_i$. The estimator is unbiased because
$\dot L_i=-y_i\dot U_i/(1-y_i)$. For multilinear extensions the ordered version in
Section~\ref{sec:chains} uses only discrete choices for $B=1$.

\section{Matroid operations with an independence oracle}\label{sec:matroid}

We give proofs of the matroid facts used for capacities, local
exchanges, rounding and linear optimization, including the
identical-layer case of the matroid partition result of Edmonds
\cite{Ed}. In this section $E$ is
any finite ground set, including a set of labels. Write $z(A)=\sum_{i\in A}z_i$.
A matroid has a nonempty hereditary family of independent sets, so
subsets of independent sets are independent. Augmentation means that
given independent sets $I,J$ with $|I|<|J|$, one can add some
$e\in J\setminus I$ to $I$ preserving independence.
The rank $r(A)$ is the largest size of an independent subset of $A$.
By augmentation any maximal independent subset of $A$ has size $r(A)$
and is called a basis of $A$. A base is a basis of $E$. Thus one
greedy scan computes any rank using at most $|E|$ independence tests.

\subsection{Spanning, minors and independent sets}
Starting with a basis of $A\cap B$, extend it to a basis of $A$
and then to one of $A\cup B$. The last additions all lie in
$B\setminus A$ and are independent together with the original basis.
Hence
\[
 r(A\cup B)-r(A)\le r(B)-r(A\cap B).
\]
Say $A$ spans $e$ if $r(A+e)=r(A)$. By this inequality, every
superset of $A$ then spans $e$. Adding any number of elements spanned
by $A$ therefore leaves its rank unchanged.

Suppose $I$ is independent, $e\notin I$, and $I$ spans $e$.
If subsets $A,B\subseteq I$ both span $e$, then
\[
 |A|+|B|\ge r((A\cup B)+e)+r((A\cap B)+e)
             \ge |A\cup B|+|A\cap B| .
\]
Both inequalities are equalities, so $A\cap B$ spans $e$.
The intersection $F$ of all spanning subsets of $I$ is the unique
minimal one. Consequently $F+e$ is the unique minimal dependent
subset (circuit) of $I+e$, and $I-j+e$ is independent for $j\in I$
exactly when $j\in F$. This also holds for a loop, with $F=\varnothing$.

Restriction to $A$ keeps just the independent subsets of $A$.
Contraction of $A$ fixes any basis $U$ of $A$ and declares
$D\subseteq E\setminus A$ independent if $U\cup D$ is independent.
Both axioms hold, since augmentation of two sets containing $U$
adds an element outside $U$. A greedy extension of $U$ inside $A\cup D$
can only add elements from $D$. Thus the contracted rank on $D$ is
$r(A\cup D)-r(A)$ and the choice of $U$ has no effect. In a sequence
of restrictions and contractions one can ignore deleted elements
and accumulate the chosen bases of contracted sets. Each query then
requires one independence test with these fixed elements adjoined,
as follows inductively from the definition.

\begin{lemma}[Polytope and greedy optimization]\label{lem:matpoly}
The convex hull of the independent-set indicators is
\[
 P_E=\{z\ge0:z(A)\le r(A)\text{ for all }A\subseteq E\}.
\]
The convex hull of the base indicators is the face $z(E)=r(E)$.
An optimizer of a linear objective on $P_E$ takes at most $|E|$
independence tests. For nonnegative weights the optimizer can be
chosen to be a base.
\end{lemma}
\begin{proof}
All indicators satisfy the inequalities. For any weights, order the
positive ones as $w_1\ge\cdots\ge w_h>0$ and put $w_{h+1}=0$ for
the following sum. With $A_i$ the first $i$ elements, the objective
at any vector satisfying the inequalities is at most
$\sum_{i=1}^h(w_i-w_{i+1})r(A_i)$ by telescoping. Greedy accepts each
feasible addition in this order and attains every prefix rank, since
an infeasible addition remains infeasible. This attains the bound,
also for an empty positive list. Zero-weight elements may be scanned
last. If all weights are nonnegative this completes a base.

If a vector $z$ satisfying the inequalities lay outside the convex
hull, choose a closest point $p$ of the hull, which exists by compactness.
For every point $v$ in the hull, differentiation of squared distance
on the segment from $p$ to $v$ gives $\ip{z-p}{v-p}\le0$.
The weight vector $z-p$ would therefore give $z$ a strictly higher
value than any independent set, a contradiction. Finally, equality
in the total rank constraint forces every positive-weight term of
a convex decomposition to be a base.
\end{proof}

\begin{lemma}[Packing labels in identical layers]\label{lem:matpack}
Each label has one original element, denoted by $\pi(e)$ for a label $e$.
A layer is a set of labels with distinct originals forming an independent
set. For any positive integer $d$, the label families that can be
partitioned into $d$ layers form a matroid, with rank
\begin{equation}\label{eq:matpackrank}
 r_d(X)=\min_{Y\subseteq X}\bigl(|X\setminus Y|+d\,r(\pi Y)\bigr).
\end{equation}
Thus a label family of multiplicities $c_i$ can be packed if and only if
$c(A)\le d\,r(A)$ for every original subset $A$. One can decide this
and find a maximum packing using $O(d(|X|+1)^3)$ original independence
tests and polynomial time in $d,|E|,|X|$.
\end{lemma}
\begin{proof}
Single layers form a matroid by lifting augmentation on the originals.
Their rank on $Y$ equals $r(\pi Y)$, by taking representatives of a
basis. Each candidate in \eqref{eq:matpackrank} bounds the size of
any packing, by applying this rank bound inside $Y$ to each layer.

Maintain disjoint layers $I_1,\ldots,I_d$ in $X$, initially empty,
with union $I$. Use a directed graph on $X$ with sources $X\setminus I$.
For every layer $I_j$ and $u\notin I_j$, mark $u$ as a sink for $j$
if $I_j+u$ is independent in the single-layer matroid. Otherwise draw
arcs $u\to v$ labeled $j$ for each $v\in I_j$ such that $I_j-v+u$
is independent. Equivalently these $v$ are the other members of the
unique circuit of $I_j+u$.

If there is a path from a source to a sink, take a shortest one
$u_0,\ldots,u_t$ by exploring successive distance levels and recording
predecessors. Add $u_t$ to its sink layer. For $i=t-1,\ldots,0$,
replace $u_{i+1}$ by $u_i$ in the layer indicated by the arc.
To verify this even when a layer recurs, consider the original
circuit for that arc. It contains $u_{i+1}$ and no $u_l$ with
$l>i+1$, since such a member would yield a shortcut to $u_l$.
All its members other than $u_i$ are therefore still present, since
the backward steps so far have removed only vertices later than
$u_{i+1}$. The entering vertex $u_i$ is still outside that layer
by distinctness of path vertices. The current layer is independent
by backward induction, so this remains its unique circuit upon
inserting $u_i$. Removing $u_{i+1}$ restores independence.
Temporary repetitions across layers disappear after the whole path
is processed because each path vertex after $u_0$ leaves its unique
original layer and enters exactly one other layer. The final union is $I+u_0$.
The same description covers $t=0$.

If no sink is reachable, let $Y$ be the set reached from the sources.
For every $j$, each member of $Y\setminus I_j$ is spanned by
$Y\cap I_j$, since all its circuit neighbors were reached. Thus
$|I_j\cap Y|=r(\pi Y)$. All elements outside $Y$ are packed, so
equality holds in the upper bound at this $Y$. This proves the rank
formula and optimality on termination, even from any initial packing.
The packable families are hereditary. Given two such families of
different sizes, start from a packing of the smaller on the universe
given by their union. Termination without augmenting would contradict
the larger packing. The first successful path adds a new member of
the larger family, proving augmentation.

The multiplicity inequalities follow by summing the single-layer
bounds. Conversely these inequalities give
$|Y|\le c(\pi Y)\le d\,r(\pi Y)$ for every $Y\subseteq X$, so the
rank equals $|X|$. Each graph uses $O(d(|X|+1)^2)$ layer tests,
each implemented by checking for repeated originals and making at most
one original independence query. There are at most $|X|$ augmentations
and one final search. All lists, distance levels and ties can be
processed in fixed index order.
\end{proof}

\begin{lemma}[Pairing bases]\label{lem:matexchange}
For any bases $K,K'$ there is a bijection from $K$ to $K'$ fixing
their intersection and pairing each $v$ to $z$ with $K'-z+v$ a base.
\end{lemma}
\begin{proof}
Contract $K\cap K'$ and work with the remaining disjoint bases.
Join each left element $v$ to all right elements $z$ for which the
exchange works. The circuit description shows that the neighbors
of $v$ span $v$. Thus for any subset $D$ on the left, its neighbor
set spans every element of $D$ and has size at least $|D|$, since
$D$ is independent. To obtain a matching start empty and from any
unmatched left vertex follow unmatched edges to the right and matched
edges to the left. Reaching an unmatched right vertex gives a path
whose edge statuses can be reversed to increase the matching size.
Otherwise every reached right vertex is matched to a reached left
vertex, and the reached left set additionally contains the start.
All its neighbors were reached, a contradiction to the size bound.
Iterating gives a bijection, which lifts by fixing the common elements.
\end{proof}

\subsection{Projection and randomized rounding}

\begin{lemma}[Approximate projection by greedy scans]\label{lem:mat-projection}
Let $K=P$ or $K=(1-\rho)P+\rho z$ with a known $z\in P$ and
$0\le\rho\le1$. For any $d\in\RR^n$ and tolerance $\gamma>0$,
at most $\lceil4n/\gamma^2\rceil$ greedy scans suffice to return a
point in $K$ within $\gamma$ of the Euclidean projection of $d$ onto
$K$. The point is an explicit convex combination of at most this
many greedy solutions in the corresponding copy of $P$.
\end{lemma}
\begin{proof}
Minimize $h(u)=\|u-d\|^2/2$ on $K$. Start at any $u_0\in K$,
and at step $j\ge0$ maximize $\ip{d-u_j}{s}$ over $s\in K$
by Lemma~\ref{lem:matpoly}, applying the affine map to the greedy set
if necessary. Write $s_j$ for the result, put $\theta_j=2/(j+2)$
and set $u_{j+1}=(1-\theta_j)u_j+\theta_j s_j$. If $p$ is the
projection and $h_j=h(u_j)-h(p)$, the quadratic expansion and the
linear optimality of $s_j$ give
\[
 h_{j+1}\le (1-\theta_j)h_j+n\theta_j^2/2 .
\]
Indeed $\ip{u_j-d}{s_j-u_j}\le\ip{u_j-d}{p-u_j}\le-h_j$.
Since $\theta_0=1$, $h_1\le n/2$ regardless of $d$. Induction yields
$h_j\le2n/(j+2)$ for $j\ge1$, using $j+1\le(j+2)^2/(j+3)$.
Optimality of $p$ gives $\|u_j-p\|^2\le2h_j$, proving the claim.
The steps are prescribed rationals. Their products have polynomial
bit length in the number of steps. The initial point has zero weight
after the first step.
\end{proof}

\begin{lemma}[Exchange rounding followed by thinning]\label{lem:swap}
Given a convex combination of $s$ independent sets with mean $x$ and
a vector $0\le y\le x$, one can produce an independent set $I$ with
marginals $y$ and $\EE f(I)\ge F(y)$. The procedure uses at most
$ns+n$ binary choices and $O(n^2s)$ independence queries. When weights
and marginals are rational, the choice probabilities are rational
with polynomial bit length in the description of the input.
\end{lemma}
\begin{proof}
Use the exchange rounding of \cite{cvz}. Let $p_i=y_i/x_i$ for
$x_i>0$, and put $p_i=0$ otherwise. We first produce an independent
set with marginals $x$ and then independently retain each element $i$
with probability $p_i$. To analyze the first step use
$H(z)=F((p_i z_i)_i)$, the multilinear extension of the expected
value after retention. Its mixed partials are nonpositive and its
pure second partials vanish. At the starting mean, $H(x)=F(y)$.

Adjoin $n$ dummy elements, requiring independence of the original
part and cardinality at most $n$. This is a matroid. For augmentation,
add a new dummy from the larger set if one exists. Otherwise its
original part has larger cardinality and we can augment there.
Pad each member of the decomposition to a base of size $n$. Ignore
the dummies in $H$.

Merge two positive-weight bases $A,B$ of weights $a,b$. While they
differ, choose $i\in A\setminus B$. In the fundamental circuit of
$i$ over $B$ there is a $j\in B\setminus A$ for which $A-i+j$ is a
base. Otherwise $A-i$ spans every other circuit member and hence
also $i$, a contradiction. The circuit property gives $B-j+i$ a
base as well. Such a $j$ can be found by scanning the candidates.
Replace $A$ by $A-i+j$ with probability $b/(a+b)$, otherwise replace
$B$ by $B-j+i$. The change in the current mean vector is either
$a(e_j-e_i)$ or $-b(e_j-e_i)$ with conditional mean zero.
The restriction of $H$ to this line is convex by its mixed derivative
sign. Thus the conditional expected value of $H$ cannot decrease.
Each step reduces $|A\setminus B|$ by one. Merge equal bases into a
single term of weight $a+b$ and continue until only one base remains.
Its original part has mean $x$. Thinning as prescribed gives the
claimed expected value and marginals. Each merge takes at most $n$
exchanges, and each merged weight is a subset sum of input weights.
\end{proof}

\section{Extending a finite table to a balanced test}\label{app:grid}

This appendix proves Theorem~\ref{thm:grid}. Fix a feasible table
with $t\le1$. Throughout this proof abbreviate $B=B_0$ and
$\lambda=\lambda_0$ from \eqref{eq:grid-scales}. Write
$e=e^{\rm den}$, $w_i=p_i z_i^++(1-p_i)z_i^-$, $W_z=\sum_i w_i$ and
$\mathcal B_i=(1-p_i)\partial_{i+}-p_i\partial_{i-}$. In particular,
$\mathcal B_i w_j=0$ for all $i,j$. For later estimates note that
$0<\lambda\le1/256$, $0<\xi\le\lambda/2$, $B\ge1/\mu$,
$B\ge d+1$, and $h\le\xi/64$ by \eqref{eq:grid-size}.

\subsection{Smoothing and enforcing balance in the dense coordinates}

Temporarily denote the sparse parameter by $y$. We first replace
the grid arrays by smooth functions on $[0,2B]\times[0,1]^{2d}$.
A common random shift of both arms keeps the diagonal intact, apart
from a much smaller displacement to remove kinks at grid planes.
A further shift of size proportional to $y/B$ controls derivatives
near the far end of the interval, where we will change the functions.
Its effect on candidate values will be small because $y\le1$ there.

\begin{lemma}[Smooth extension with dense balance]\label{lem:grid-smooth}
There exist nonnegative $C^5$ DR functions $G,H$ on this box
with $D=H-G$ such that
\[
 H(0,e)\ge1-6\lambda,\qquad
 G(y,\Delta w)\le t+6\lambda\quad(0\le y\le1,\ 0\le w\le p).
\]
For $0\le y\le2B$ and $0\le w\le\one$ they satisfy
\[
 \mathcal B_i G(y,\Delta w)=0 \quad(1\le i\le d),\qquad
 G_y(y,\Delta w)\ge D(y,\Delta w)+\lambda/2 .
\]
The difference $D$ is nonnegative and nonincreasing. For $B\le y\le2B$,
\[
 0\le D\le A,\qquad |D_{z_i^\pm}|\le A,\qquad |D_y|\le A/B .
\]
\end{lemma}
\begin{proof}
Use bars for the cellwise multilinear interpolants of the given
arrays. They are continuous and nonnegative. Each partial of
$\bar G,\bar H$ off mesh planes is an average of forward slopes
from a cell face. It decreases in the other coordinates by interpolation
and jumps only down in its own. Integrating these partials on
coordinate segments gives decreasing forward differences. On any
increasing line segment the directional derivative is a nonnegative
combination of these partials and hence nonincreasing. For coordinates
fixed on a mesh plane we use the restriction to that face.
The interpolated $\bar D$ remains nonnegative and nonincreasing.

\paragraph{Bounds before smoothing.}
For any point $X$ with first coordinate at most $3B$, put
$Y=(1,\Delta(\mu\one))$. The point $Y$ is a feasible candidate
grid point because $\mu$ and $1$ are multiples of the mesh.
We have $X/(3B)\le Y$, and $2Y-X/(3B)$ belongs to the box since
$2\mu\le1$. Applying concavity to the segments from $0$ to $X$
and from $X/(3B)$ to its reflection through $Y$ gives
\[
 \bar G(X)\le 3B\bar G(X/(3B))\le 6B\bar G(Y)\le6B.
\]
At
$y_0=h\lfloor\lambda/h\rfloor\ge\lambda/2$,
\[
 \bar D(y_0,0)\le s_b(y_0,0)\le
 \frac{\bar G(y_0,0)-\bar G(0,0)}{y_0}\le 2/\lambda.
\]
Here the selected slope is bounded above by the last backward
difference, which is at most the slope of the chord from zero.
Monotonicity now bounds $\bar D$ by $2/\lambda$ wherever the sparse
argument is at least $\lambda$.

\paragraph{Random shifts.}
Write $c=1-4\lambda$. Use independent uniform random variables
$W\in[-\xi/4,\xi/4]$, $\theta\in[1,1+\lambda]$, $T\in[0,1]$.
Independently take $U_0,\ldots,U_d$ each a sum of eight independent
centered uniforms of width $\xi/16$, and $v_i^\pm$ similar sums
with width $h/4$. All sums are mutually independent.
Then $|U_i|\le\xi/4,\ |v_i^\pm|\le h$.
Put
\[
 Z_0=\theta y+3\lambda/2+U_0+W,\qquad
 Z_i^\pm=c z_i^\pm+\xi+U_i+W+\gamma\theta y T/B+v_i^\pm .
\]
Tildes denote expectations of the corresponding interpolants at $Z$.
The sparse argument lies in $[\lambda,3B]$, dense arguments in
$[\xi/2-h,1-2\lambda]$, since the dense displacement in addition
to $c z_i^\pm$ is at most $3\xi/2+2(1+\lambda)\gamma+h$.
All substitutions have
nonnegative linear parts, preserving DR for the two means and
monotonicity for their difference. The density of a sum of eight
uniforms of width $a$ is $C^6$ by successive integration, with
$r$th derivative of $L^1$ norm at most $(2/a)^r$ for $r\le6$,
by differencing the remaining convolutions. Translating the
$U_0$ and $v$ densities gives $C^6$ means. First derivatives may
equivalently be taken inside at points off mesh planes by bounded
slopes and absolute continuity of the shifts.

\paragraph{The witness and the feasible diagonal.}
At $(0,e)$ first lower the first arms by at most $4\lambda$,
then raise the second arms by at most $2\xi$, then raise the
sparse argument by at most $2\lambda$. Concavity and nonnegativity
bound the loss in each step, by extending the step along its ray
until one coordinate hits the boundary. Thus
\[
 \widetilde H(0,e)\ge (1-4\lambda)(1-2\xi)(1-2\lambda/L)H_{\rm grid}(0,e)
 \ge 1-6\lambda .
\]
For $y\le1$ and $z=\Delta w,\ w\le p$, divide $Z$
by $k=1+3\lambda$. The resulting point is below $(1,\Delta p)$
since $B\ge1/\mu$ and the dense additions are at most $3\xi$.
Round the sparse coordinate up and both arms of each pair to the
grid ceiling of the larger one. The point $Y$ is feasible on the
grid, since the caps $1,p_i$ are grid coordinates. The dense arms
within each pair differ by at most $2h$ before rounding, so
$0\le Y-Z/k\le3h\one$. The extension
$Y+(\mu/(3h))(Y-Z/k)$ lies in the box because $p_i\le1-\mu$.
Using nonnegativity and concavity on both segments gives
\[
 \bar G(Z)\le k\bar G(Z/k)\le k(1+3h/\mu)\bar G(Y)
 \le k(1+3h/\mu)t\le t+4\lambda .
\]

\paragraph{Bounds near the far end.}
For $B\le y\le2B$, integration over $T$ translates every dense
argument by a common uniform displacement of width $\gamma\theta y/B$.
Thus the sum of the absolute dense derivatives of $\widetilde D$
is at most $2/(\lambda\gamma)$, by monotonicity and endpoint
subtraction. In detail, before averaging over the other shifts the
sum of the dense derivatives equals $c$ times the difference of the
two endpoint values of $\bar D$ divided by the displacement width.
All these derivatives are nonpositive. For the sparse derivative,
conditioning on everything
except $\theta$ gives an average of a nonincreasing function $f$
of $\theta y$ between $0$ and $2/\lambda$. The derivative has
magnitude at most $2(1+\lambda)/(\lambda^2 y)$ by integrating
$-\theta f'(\theta y)$ over $\theta$. These estimates imply
the asserted bounds for $\widetilde D$.

\paragraph{Errors at the diagonal.}
Define $E_i(y,w)={\cal B}_i\widetilde G(y,\Delta w)$ and
$E_*=2^{20} Bh/\xi^4$. We claim
\[
 \sum_i|\partial^\alpha E_i|\le E_*\quad(|\alpha|\le2),
 \qquad
 \widetilde G_y(y,\Delta w)\ge \widetilde D(y,\Delta w)
                   -2E_*-\lambda/8 .
\]
For a $(d+1)$-vector $X$ put $\iota X=(X_0,\Delta X_{\rm dense})$,
$S_k(X)=s_k(\lfloor\iota X\rfloor_h)$, with the floor applied
coordinatewise. At the diagonal write $Z=\iota X+(0,v)$, so
$X=X'+W\one$ with $X'$ independent of $W$. Explicitly,
\[
 X'_0=\theta y+3\lambda/2+U_0,\qquad
 X'_i=cw_i+\xi+U_i+\gamma\theta yT/B\quad(1\le i\le d).
\]
Let $\ell=3h$.
For each partial of $\bar G$ the bases of all forward slopes
being averaged at $Z$ lie between
$P=\lfloor\iota X\rfloor_h-\ell\one$ and
$Q-he_k$, with $Q=\lfloor\iota X\rfloor_h+\ell\one$.
Indeed each base is within $h$ of $Z$ in each coordinate and
$|v|\le h$ componentwise, so its upper deviation from the
floor is strictly less than $3h$ and is a grid multiple. Thus
\[
 S_k(X-\ell\one)\ge\delta_k G_{\rm grid}(P)
 \ge\partial_k\bar G(Z)\ge\delta_k G_{\rm grid}(Q-he_k)
 \ge S_k(X+\ell\one).
\]
Here $G_{\rm grid}$ denotes the input array. Also
$\bar D(Z)\le\bar D(P)\le S_b(X-\ell\one)$.
At each rounded point $Y$ in this comparison the margins exceed
$\xi/4$. The sum $\sum_k s_k(Y)$ lies between the forward and
backward slopes on the all-ones line, by telescoping the increments
and using DR. Its absolute value is at most $24B/\xi$ by concavity
to distance $\xi/4$ in either direction and $\bar G(Y)\le6B$.
Consequently the conditional average over $W$ of the sum of all
bracket widths is at most
\[
             \frac{24B}{\xi}\frac{4\ell}{\xi/2}
                 =576Bh/\xi^2 .
\]
Indeed, the two translated integration intervals cancel on their
overlap. Each remaining interval has length $2\ell$. Since the
slopes at $P$ obey the balance equations, subtracting them inside
each transverse derivative leaves absolute error bounded by the
sum of the two corresponding bracket widths. The factor $c$
from the dense substitution is at most one.

For derivatives of these errors, fix $\theta,T$ and translate the
$U_i$ densities to integrate in $X'$. All dependence on $(y,w)$
is now in the product of the translated densities. The sum of
absolute translation speeds for each variable is at most
$\max(c,\theta(1+d\gamma/B))<33/32$. Hence through order two the
$L^1$ norms of the differentiated densities are bounded by
$(33/\xi)^{|\alpha|}$ by the product rule. For clarity, let $\pi$ be
the density of $X'$ at fixed $\theta,T$, and write
$M_i(X')$ for the conditional average over $W,v$ of
$c\mathcal B_i\bar G(\iota(X'+W\one)+(0,v))$.
This integrand is independent of $y,w$ when $X'$ is held fixed.
The conditional bound applies throughout the supports of the
differentiated densities. Thus
\[
 \sum_i\left|\int M_i(X')\partial_{y,w}^{\alpha}\pi(X')\,\dd X'\right|
 \le\frac{576Bh}{\xi^2}\left(\frac{33}{\xi}\right)^{|\alpha|}
 \le E_*.
\]
Here $576\cdot33^2<2^{20}$. Averaging over $\theta,T$ proves
the claim for $E_i$.

For the sparse derivative the factor $1\le\theta\le2$ multiplies a
slope bounded below by $\bar D(Z)$ less the sparse bracket width.
Since $\bar D\ge0$, the loss in expectation is at most $2E_*$.
The other contribution is $(\gamma\theta T/B)$ times the sum of the
dense partials of $\bar G$ at $Z$. The negative parts of these
partials sum to at most $6B/(2\lambda)$. Indeed, increase just the
corresponding arms by $2\lambda$ and use the tangent bound on that
segment together with nonnegativity. The resulting loss in the
sparse derivative is at most $6\gamma/\lambda\le\lambda/8$.
This proves the claim.

\paragraph{Exact dense balance.}
Set $x=(y/(2B)+W_z)/(d+1)$. Add to both means
\[
      (\lambda/2)(1+2x-x^2+2y)-\mathcal R,\qquad
 \mathcal R=\sum_i(z_i^+-z_i^-)E_i(y,w).
\]
Call the results $G,H$. The difference $D=\widetilde D$ is unchanged.
Every input changes at most one argument of $E_i$ with speed at
most one. The product rule bounds the correction $\mathcal R$
and its first two partials by $3E_*$. From \eqref{eq:grid-size},
\[
 3E_*\le\frac{3\lambda}{16 B^2(d+1)^2}.
\]
The padding is at least $\lambda/2$, and its Hessian entries are
at most $-\lambda/(4B^2(d+1)^2)$ since $0\le x\le1$ and
$\mu\ge1/B$. Both corrected functions are nonnegative and DR.
The operators $\mathcal B_i$ kill $y,w$ and send the vector of arm
differences to the respective unit vectors. Thus $G$ has exact
dense balance. On the diagonal $\mathcal R$ and its $y$ derivative
vanish. The padding adds at least $\lambda$ to the $y$ derivative
and costs at most $2\lambda$ in value on feasible diagonals.
The witness value has only increased. These assertions prove the lemma.
\end{proof}

\subsection{Encoding the sparse parameter by one more pair}

\begin{proof}[Completion of the proof of Theorem~\ref{thm:grid}]
The mesh and the interval length are now fixed. We will create a
new pair with rational density $q$ and then take $q$ arbitrarily
small inside the infimum defining $\chi$. To extend the sparse
interval to length $(1-q)/q$, we first stop the motion in the
sparse coordinate smoothly. The derivative bounds at the far end
of the interval will control the curvature introduced by stopping.

\paragraph{A cutoff with controlled derivatives.}
Let $P(b)=1$ up to $B$ and $P(b)=0$ from $2B$ onwards. Between
these points put
\[
   P(b)=1-2772\int_0^{b/B-1} t^5(1-t)^5\,dt,\qquad
   \psi(b)=\int_0^b P(t)\,dt\quad(b\ge0).
\]
The integral over $[0,1]$ is $1/2772$ by expanding the power.
Thus $P$ is $C^5$, nonnegative and nonincreasing, with
$|P'|\le3/B$ and $|P''|\le55/B^2$ by $t(1-t)\le1/4$.
Throughout, $0\le\psi\le2B$, with $B\le\psi\le2B$ on the
transition. In the next formulas evaluate $G,H,D$ at $(\psi(b),z)$
unless an argument is indicated. Lemma~\ref{lem:grid-smooth} gives
$G_y\ge\lambda/2$ everywhere by comparison with the all-ones dense point.

For a small rational $q>0$ use coordinates
$0\le a\le1$, $0\le b\le(1-q)/q$ for a new pair, whose ordinary
unit coordinates are $(a,qb/(1-q))$. Put $r=a+b$. Its transverse
operator in ordinary coordinates becomes
$(1-q)\mathcal B_0$, where $\mathcal B_0=\partial_a-\partial_b$.
The diagonal projection in these units is
\[
            T_q(r,w)=(qr,(1-q)r,\Delta w),
\]
and feasibility means $r\le1,\ w\le p$.
Here the new pair has weighted mean $qr$ and $r\le1/q$ on the
whole rescaled box. Set $g=G$, $d_0=P D$, $U=g+a d_0$. In the
region $b\le B$, this is the convex interpolation of the two
tables with weights $1-a$ and $a$. The entries of its Hessian
involving $a$ are nonpositive since $d_0$ is nonincreasing.
For dense coordinates $i,j$ and the long coordinate, direct
differentiation gives
\begin{align*}
 U_{ij}&=(1-aP)G_{ij}+aP H_{ij},\\
 U_{bi}&=P[(1-aP)G_{yi}+aP H_{yi}]+aP'D_i,\\
 U_{bb}&=P^2[(1-aP)G_{yy}+aP H_{yy}]
                     +P' G_y+3aP P'D_y+aP''D .
\end{align*}
The last two lines are bounded above by $3A/B,64A/B^2$
respectively on $[B,2B]$, and by zero elsewhere. Indeed, the terms
from second derivatives of the tables and the term $P'G_y$ are
nonpositive, while the last two terms in $U_{bb}$ cost at most
$(9+55)A/B^2$. Add
\[
  P_1=K_0\left[1-e^{-r/B}+(r/B)(d-W_z)\right].
\]
This is nonnegative and balanced. Its $bi$ entries are at most
$-K_0\mu/B$, its $bb$ entry equals $-K_0e^{-r/B}/B^2$,
and all others are nonpositive. In the transition $r/B\le3$ and
$8192e^{-3}>64$. Thus $U+P_1$ is DR.
The cost of $P_1$ on feasible diagonals is at most $K_0(1+d)/B\le\lambda$.

\paragraph{Preparing the first derivative.}
We have $\partial_a U(0,b,\Delta w)=P D$ but need $P G_y$ there.
A short concave transition in $a$ will supply this derivative
without changing the values appreciably.
Let $m(s,t)$ be the mean of $\max(s+X,t-X)$ for a symmetric variable
$X$ with a smooth density supported in $[-\lambda/8,\lambda/8]$.
One can use a normalized positive multiple of
$\exp(-1/(1-(8x/\lambda)^2))$ inside this interval, zero outside.
The mean is smooth by convolution of the absolute value in the
difference argument. It is increasing in the weak sense, majorizes
both arguments by symmetry, and equals their maximum when they differ
by at least $\lambda/4$.
Put
\[
 l=P m(D,G_y),\quad R_\rho(a)=\rho(1-e^{-a/\rho}),\qquad
 V=g+a d_0+R_\rho(a)(l-d_0).
\]
Then $l\ge d_0\ge0$, and both are nonincreasing by DR and the
properties of $D,P$. Also $l(b,\Delta w)=g_b(b,\Delta w)$ by
Lemma~\ref{lem:grid-smooth}. We have $V\ge U\ge0$ and
\[
 V_a=(1-e^{-a/\rho})d_0+e^{-a/\rho}l,
 \qquad V_{aa}=-(l-d_0)e^{-a/\rho}/\rho\le0 .
\]
All mixed entries involving $a$ are nonpositive. The remaining
entries of $V+P_1$ are bounded above by $C_1\rho$ for a finite
constant independent of $q,\rho$, since $R_\rho\le\rho$ and
$l-d_0$ has bounded second derivatives and vanishes after $2B$.
In particular $\mathcal B_0V(0,b,\Delta w)=0$ for all $b$.

\paragraph{Balance on the entire diagonal.}
Define
\[
 E_i^q=(\mathcal B_iV)\circ T_q,\qquad
 R^q=(a-qr)E_0^q(r,w)+\sum_i(z_i^+-z_i^-)E_i^q(r,w).
\]
Here $i=0,1,\ldots,d$ in the definition of $E_i^q$, and the sum
in $R^q$ is over $1\le i\le d$. Each transverse operator annihilates
$r,w$ and acts on the coefficients as the corresponding coordinate
functional. Thus $V-R^q$ is
balanced and agrees with $V$ on the diagonal. For fixed $\rho>0$
we claim that $\|R^q\|_{C^2}$ tends to zero on the entire expanding
box as $q\downarrow0$. Indeed at $q=0$ all defects $E_i^0$ vanish
by the previous paragraph and exact dense balance of $G$.
On $0\le r\le4B$ the maps $T_q$ and their first two derivatives
converge uniformly to those of $T_0$ and $V$ is $C^4$ on a fixed
compact box, so the defects converge to zero with two derivatives.
For $r\ge4B$ and $q<1/4$, both $r-a$ and $(1-q)r$ exceed $2B$.
Here $V$ depends only on $z$ and is balanced in the dense pairs,
so the defects vanish identically. The coefficients of $R^q$
and their first derivatives are bounded by one throughout.
The product rule proves the claim.

For $\tau>0$ add $P_2=\tau(2-e^{-r-W_z})$. This nonnegative
balanced function costs at most $2\tau$ anywhere, and every
Hessian entry is at most $-\tau\mu^2 e^{-4B-d}$ on $r\le4B$.
Choose $\rho$ small enough that $C_1\rho$ is less than a third
of the magnitude of this bound. Then choose rational $q$ sufficiently
small that $\|R^q\|_{C^2}$ is less than a third as well and
$q\|l\|_\infty\le\tau$. Also impose $\|R^q\|_\infty<\tau/2$,
which preserves positivity since $P_2\ge\tau$. After $4B$ the corrections and the extra
term of $V$ vanish, and the Hessian entries of $P_2$ remain strictly
negative on the fixed finite box. Hence
\[
                     F_*=V+P_1-R^q+P_2
\]
is positive and balanced with strictly negative Hessian entries.
Rescaling to the unit cube preserves the signs and yields the desired
balance for density $q$. At the witness $U(1,0,e)=H(0,e)$,
$V\ge U$, $P_1\ge0$, and $P_2-R^q\ge0$.
On feasible diagonals $a=qr\le q$, $b\le1$, $R_\rho(a)\le a$
and hence $V\le G+q\|l\|_\infty$. We have proved
\[
       F_*(e_{\rm all})\ge1-6\lambda,\qquad
       \max_{\rm feasible\ diagonal} F_*\le t+7\lambda+3\tau .
\]

The constructed function is at least $C^3$. Indeed $G,H$ are
$C^5$, the term $l$ involving $G_y$ is $C^4$, and the correction
$R^q$ takes one more derivative. The rational approximation
argument of Lemma~\ref{hard} requires only three continuous
derivatives, and applies on this fixed rescaled cube for each
rational $q$. Its approximants preserve exact balance and their
scores converge. Thus
\[
 \chi\le\frac{t+7\lambda+3\tau}{1-6\lambda}.
\]
Let $\tau\downarrow0$. Since $t\le1$ and
$13\lambda/(1-6\lambda)\le\delta$, this proves the claimed
upper bound for any feasible table. Taking the best of the $N$
optimal tables proves $\chi\le T_N+1/N$.
\end{proof}

\section{Finite sampling for the shared-function algorithm}\label{app:rand}

\begin{lemma}[Finite sampling and query bound]\label{lem:finite-sampling}
For fixed $N\ge8$, Algorithm~\ref{alg:shared-rand} can be
implemented using $O_N(n^5\log^2(2n))$ value queries and a
polynomial number of fair bits and independence queries in
worst-case polynomial time. The loss in expected value relative
to exact sampling is at most $\delta\OPT$.
\end{lemma}
\begin{proof}
All table constants are rational. We first describe the exact law
using rational coins, then limit the number of fair bits.

\paragraph{Integrating out the continuous parameter.}
Only the terms indexed by $k$ in \eqref{eq:rand-draw} use a continuous
parameter. For such a term, let $B$ be the set of sparse elements
with $k(x_i)=k$. Coordinates outside $B$ have known inclusion
probabilities independent of $t$. For each $i\in B$, first include
it independently with probability $L\sigma_{x_i}$. Conditional on the
outcome, the residual experiment would include each remaining element
independently with probability $t$, with one common uniform
$t\in[0,1]$. If $b$ elements remain, a particular subset of $h$
of these would consequently have probability
\[
 \int_0^1 t^h(1-t)^{b-h}\,\dd t
   =\frac{h!(b-h)!}{(b+1)!}
   =\frac{1}{(b+1)\binom bh}.
\]
The first equality follows by $h$ integrations by parts.
Thus choose $h$ uniformly from $\{0,\ldots,b\}$, then a uniformly
random $h$-subset. One may scan the remaining elements and choose
the next with probability equal to the number of slots left divided
by the number of elements left. This implements the joint law of
the entire set $A$, which is all the estimator needs.

\paragraph{Resource bounds.}
For fixed $N$, the prices and the rational $W$ in
\eqref{eq:rand-weight} are constants, so
$k_{\max}=O_N(1+\log n)$ and $H_{\rm r}=O_N(1+\log n)$.
There are $T=O_N(n^4(1+\log n)^2)$ rounds in the analysis, each
using at most $n+1$ value queries. The inverse projection accuracy
$\gamma^{-1}=2H_{\rm r}n^2R/\delta$ is polynomial in $n$, independent
of the magnitudes of the oracle values. Linear optimization on $K_\rho$
amounts to obtaining a greedy independent set $I$ and returning
$(1-\rho)\one_I+\rho z$. Lemma~\ref{lem:mat-projection} gives polynomially
many such calls and keeps a convex combination. Since $z$ is the
uniform singleton mixture, the final combination expands into a
polynomial list of independent sets. All its coefficients have
polynomial bit length. In particular the projection step sizes are
prescribed rationals and the value oracle affects the choices of
sets through comparisons. The probabilities for the level $k$ use
powers of the fixed rational $(1+\delta/2)^{-1}$ with exponent at
most $k_{\max}$. The finite table probabilities, the ratios defining
$\xi_q,\nu_q$, and the coins in Lemma~\ref{lem:swap} all have polynomial
bit length. The same holds for sampling a discrete list by successively
testing each mass divided by the remaining mass, skipping zero masses.

\paragraph{Stopping the coin generator.}
For clarity, let $D_{\rm r}$ exceed the largest total number of
retained terms and candidates for any one table, and let $s_{\rm r}$
bound the number of independent sets in the expanded final
decomposition. Both bounds can be fixed before the run, using the
iteration bound in Lemma~\ref{lem:mat-projection}. At most
\[
 M=(T+2)(N+D_{\rm r}+4n+4)+n s_{\rm r}+n
\]
rational choices suffice. The first term covers the output round,
the choice of tables, directions, and candidate, and all set samples
including the extra subset draws above. The remaining terms cover
the exchanges and the final thinning. For a denominator $q\ge2$ a
trial uses $\lceil\log_2 q\rceil$ bits to draw a uniform integer in
the corresponding dyadic range, repeating if the integer is at least
$q$. The rejection probability is less than $1/2$. For denominator
one the choice is deterministic. Limit each choice to
$\lceil\log_2(M/\delta)\rceil+1$ trials and return $\varnothing$
on exhaustion. Conditional on any prior choices, the chance of
exhaustion at a call is at most $\delta/M$. Couple to the unlimited
sampler up to the first such event. Its probability is at most
$\delta$, and both outputs are feasible, so the expected loss is at
most $\delta\OPT$. This also gives a worst-case polynomial bound on
the number of bits.
\end{proof}

\section{Proofs for the deterministic algorithm}\label{app:det}

We first supply the rounding and coupling constructions used in
Section~\ref{sec:det}. We then verify every inequality needed to
apply the finite certificate in Lemma~\ref{lem:det-pass}.

\subsection{Deterministic rounding of an increasing law}\label{sec:rounddet}

Call a random set $Z$ an \emph{increasing law} if its membership
indicators are nondecreasing functions of finitely many independent
totally ordered random variables. Its outcomes need not be independent
sets of the matroid. Write $P$ for the convex hull of independent-set
indicators, $n=|E|$, and $F(y)$ for the expectation of $f$ under
independent inclusion with probabilities $y_i$.

\begin{lemma}[Rounding an increasing law]\label{lem:rounddet}
If $Z$ is an increasing law with marginal vector $y\in P$, then
\begin{equation}\label{eq:det-product-upper}
                   \EE f(Z)\le F(y)\le\OPT .
\end{equation}
Suppose further that $Z$ is given by a list of $D$ outcomes and their
rational probabilities, and $Qy$ is integral for some positive integer
$Q$. A deterministic algorithm returns $I\in\cI$ with
$f(I)\ge\EE f(Z)$ in time polynomial in $n,D,Q$ and the bit lengths
of the probabilities in the exact oracle model. The list is enough
to run the algorithm. Its representation by ordered variables is
needed only for the proof.
\end{lemma}
\begin{proof}
For a nondecreasing bounded function $A$ and a nonincreasing bounded
function $B$ of independent ordered variables,
$\EE[AB]\le(\EE A)(\EE B)$. For a single variable $X$, twice the
covariance is
$\EE[(A(X)-A(X'))(B(X)-B(X'))]\le0$ for an independent copy $X'$.
For several variables, condition on the last one and apply induction
to the other variables. The two conditional means retain the specified
monotonicities in the last variable because they average over the same
product measure. Applying the one-variable result to these means
finishes the induction.

\paragraph{Replacing a bit and moving two probabilities.}
Let $C_i$ be the indicator of $i$ and $R=Z\setminus\{i\}$.
The insertion gain $f(R+i)-f(R)$ is nonincreasing in the underlying
variables. Consequently
\[
 \EE f(Z)\le \EE f(R)+y_i\EE[f(R+i)-f(R)].
\]
The right side replaces $C_i$ by a fresh independent Bernoulli bit
of mean $y_i$. Call this operation detachment. It preserves the
increasing-law property, and none of the old variables used by the
other elements change. Detaching all elements proves the first
inequality in \eqref{eq:det-product-upper}.

If bits $i,j$ have been detached, change their current probabilities
from $z_i,z_j$ to $z_i+t,z_j-t$. Condition on the set $R$ outside
these two bits. The expected value is quadratic in $t$ with
coefficient of $t^2$ equal to
\[
         -[f(R+i+j)-f(R+i)-f(R+j)+f(R)]\ge0 .
\]
Averaging over $R$ preserves convexity. Thus on any closed feasible
interval containing zero, at least one endpoint has expectation
at least that at zero.

\paragraph{A walk on the base polytope.}
Put $k=r(E)$ and adjoin $k$ dummy elements. A set is independent
when its original part is independent and its size is at most $k$.
This defines a rank-$k$ matroid. In augmentation, add a missing
dummy from the larger set if possible. Otherwise it has more
original elements and original augmentation applies.
Ignore the dummies in evaluating $f$. Extend $y$ to a base vector
by writing it as a convex combination of independent-set indicators
and padding each set to size $k$ with dummies. Use fresh independent
dummy bits of their resulting probabilities. Only the vector of
marginals needs to be a base vector.

In a current minor with ground set $E$ and rank $r'$ let $z$ be
its base vector. Fix coordinates of value zero or one by deletion
or contraction, respectively. Deleting a zero preserves rank because
$z(E-i)=r'(E)$. A coordinate of value one has singleton rank one.
Subtracting this one from $z(A+i)\le r'(A+i)$ proves the remaining
rank inequalities after contraction, with equality on the whole
remainder. Lemma~\ref{lem:matpoly} gives feasibility in both cases.
Record the fixed indicator in the global law. It was already
constant almost surely. If $E$ is empty this part is finished.

When all coordinates are fractional, there are at least two of them
since the total is integral. Call $A$ tight if $z(A)=r'(A)$.
Tight sets are closed under intersection and union by
\[
 r'(A)+r'(B)=z(A\cap B)+z(A\cup B)
 \le r'(A\cap B)+r'(A\cup B)\le r'(A)+r'(B).
\]
A positive transfer from $j$ to $i$ is blocked exactly when some
tight set contains $i$ and omits $j$. Indeed these are the only
rank inequalities whose left sides can increase, and finitely many
positive slacks permit a small transfer. The intersection of all
tight sets containing $i$ is tight, since $E$ is one such set.
In a blocked direction this intersection is a proper nonempty
tight set separating the pair.

A proper nonempty tight set $A$ permits a split into the restriction
to $A$ and the contraction of $A$ on its complement. The first
subvector is a base vector by tightness. The other is a base vector
by subtracting $z(A)=r'(A)$ from the rank constraints on supersets
of $A$. Conversely any two base vectors of these minors can be
concatenated. Their total is $r'(E)$ and their sum on $C\subseteq E$
is at most
\[
          r'(C\cap A)+r'(C\cup A)-r'(A)\le r'(C).
\]
This proves that each part can be processed independently as a
matroid problem. Splitting changes no indicators of the global law.

Choose two fractional entries. If a direction is blocked, split
at the separating tight set. Otherwise detach both bits as needed,
find the extreme feasible transfers in both directions and keep
the endpoint with larger \emph{global} expected value. By detachment
and convexity this cannot decrease the expectation. If the endpoint
fixes neither bit, further transfer in that direction is blocked,
so split there. Every move thus leads to a fixing or a permanent
split. There are at most $2n$ fixings and at most $2n-1$ splits for
$n\ge1$, since the parts of a split are nonempty and disjoint.
At termination the law is concentrated on a padded base. Discarding
the dummies gives an independent set of at least the initial mean.
For $n=0$ just return the empty set. Applying the existence argument
to the product law proves $F(y)\le\OPT$, even for real marginals.

\paragraph{Implementing the walk.}
For the stated grid assumption, pack the multiplicities $Qy_i$
into $Q$ independent layers by Lemma~\ref{lem:matpack}. Padding
these layers produces the required dummy probabilities on the same
grid. In every subsequent minor a nonnegative grid vector of the
correct total is a base vector exactly when the analogous packing
test succeeds. At an all-fractional point the smallest tight set
containing $i$ is
\[
 \{i\}\cup\{j\ne i:z+(\mathbf e_i-\mathbf e_j)/Q
                           \text{ is feasible in the current minor}\}.
\]
Indeed all rank slacks and coordinates are multiples of $1/Q$, so
a feasible positive transfer allows at least one grid step.
The extreme feasible transfers in either direction are on the grid
for the same reason and take at most $Q$ tests each to locate.
Each test uses at most $2nQ$ labels. The minor operations and packing
tests use the independence oracle as in Lemma~\ref{lem:matpack}.

To keep the enumeration small, mark each detached fractional bit
and erase its mark when fixed. Initially there are no marks.
Give marked fractional coordinates priority in each pair choice,
reusing their independent bits. Every part then contains at most
two marks, by induction on moves and splits. After a split process
the smaller part first and hold the larger part pending. Each
additional pending part corresponds to a descent into a part of
at most half the previous size. Thus at most
$2+2\lceil\log_2(2n)\rceil$ marked bits occur across the active and
pending parts.

For an endpoint comparison enumerate each original list entry and
all choices of the currently marked original bits, including those
in pending parts. Overwrite fixed coordinates with their constants
and marked coordinates with these choices, weighting by the entry
probability times the product of fresh bit probabilities.
Unmarked coordinates in different parts retain their joint values
in the same list entry. Dummy bits have no effect on the value.
This computes the required global expectation with at most
$D\,2^{2+2\lceil\log_2(2n)\rceil}$ evaluations per endpoint. All
additional biases have denominator dividing $Q$. The number of
endpoint comparisons is $O(n)$ and the number of packing tests is
$O(n(n+Q))$. Fixed index order resolves ties. This gives the
claimed deterministic complexity.
\end{proof}
\subsection{A finite coupled law for dense probabilities}
\label{sec:dense-law}

We adapt the Gaussian comparison and near-orthogonal vectors
of Adamczyk, Ueltzen and Vondr\'ak~\cite{AUV}. Two properties matter
here. Rounding uses the representation by ordered variables, even
after discretization. Prefix differences use the same probability
space for many choices of biases.

\begin{lemma}[Coupled bits at prescribed probabilities]\label{lem:dense-law}
Fix rationals $0<a\le 1/2$ and $0<\varepsilon<1$.
For each $i\in[n]$ let $P_i$ be a finite list of rationals in
$\{0,1\}\cup[a,1-a]$. There is a deterministic algorithm producing
a common finite probability space with rational weights and bits
$C_i(p)$ for $p\in P_i$. The bits have the following properties.
\begin{enumerate}
\item $\mathbb E C_i(p)=p$, and $C_i(p)\le C_i(p')$ on every
outcome whenever $p\le p'$ in the same list.
\item The entire array has a representation by nondecreasing
functions of independent ordered variables. In particular, it is
associated, meaning that two nondecreasing real functions of the array
have nonnegative covariance.
\item For every choice $y_i\in P_i$ and every nonnegative submodular
$f$ on $[n]$, writing $F$ for its multilinear extension, one has
\[
 (1-\varepsilon)F(y)
 \le \mathbb E f(\{i:C_i(y_i)=1\})\le F(y).
\]
\end{enumerate}
The support size and bit complexity are polynomial in $n$ and the
total input length for fixed $a,\varepsilon$. No queries to $f$ are
used. In particular, the guarantee holds simultaneously for all
coordinatewise recombinations of prescribed vectors, without
enumerating those recombinations.
\end{lemma}

\begin{proof}
The assertion is immediate for $n=0$. First we construct a law for
fair bits. In this proof $\delta$ denotes a local tolerance. Choose a rational $0<\delta<1/16$ as specified below and write
$M=\max_S f(S)$ and $U=F(\tfrac12\mathbf 1)$.
We record two elementary bounds.
If a fixed set is thinned and each member is lost with probability
at most $\theta$, the resulting expected value is at least
$(1-\theta)$ times the starting value. The same holds if elements
outside a fixed set are added, each with probability at most $\theta$.
Indeed, on the possible changes, either operation defines a nonnegative
submodular function $g$ of the set of changes. Complementation in
the deletion case preserves submodularity. Order the changes by
decreasing probability and let $d_i$ be the increments of $g$ on the
prefix chain. Diminishing returns gives
$g(A)\ge g(\varnothing)+\sum_{i\in A}d_i$, with equality on prefixes.
Taking expectations of this affine minorant is equivalent to averaging
the prefix value over a common uniform threshold on the probabilities.
The empty prefix occurs with probability at least $1-\theta$.
Applying thinning and then addition to a maximizing set gives
$M\le4U$. Also, the polynomial $p\mapsto F(p\mathbf 1)$ is concave,
as its mixed second partials in distinct coordinates are averages of
nonpositive submodular differences and the pure second partials vanish.
The chords through $p=1/2$ give
\begin{equation}\label{eq:dense-uniform-chord}
 F(p\mathbf 1)\ge(1-2|p-1/2|)U .
\end{equation}

\paragraph{An explicit nonnegative code.}
Put $\lambda=\delta^2$, $m=\lceil 8/\lambda\rceil$ and
$r=\lceil\lceil\log_2(2n)\rceil/\lambda\rceil$.
Choose $n$ words of length $r$ over an alphabet of size $m$ so that
any two agree on at most $\lambda r$ positions.
For a fixed word, a uniform word agrees on at least
$j=\lfloor\lambda r\rfloor+1$ positions with probability at most
\[
 \binom rj m^{-j}\le (er/(jm))^j\le 2^{-j}<1/n .
\]
Here $j!\ge(j/e)^j$ follows by integrating $\log x$ from 1 to $j$.
Thus one can choose the words greedily by scanning the $m^r$ words
in a fixed order. Replace each symbol by its unit coordinate vector
in a separate block of $m$ positions and divide the resulting vector
by $\sqrt r$. The resulting vectors $v_i$ in dimension $k=mr$ are
nonnegative unit vectors, with $v_i\cdot v_j\le\lambda$ for $i\ne j$.
Their common normalization will cancel in the finite computation.

\paragraph{Comparison of Gaussian expectations.}
For any fixed threshold $t$, consider the set of coordinates of a
centered Gaussian vector that are at least $t$. Increasing its
off-diagonal covariances while keeping the variances equal to one
can only decrease the expected value of $f$.
To verify this, let $G,H$ be independent centered Gaussian vectors
with respective covariance matrices $A,B$ satisfying these conditions,
where $B_{ij}\ge A_{ij}$ for $i\ne j$.
For a positive integer $l$ let
$\psi(x)=\Phi(l(x-t))$, where $\Phi$ is the standard normal
distribution function, and put
$g(z)=F((\psi(z_i))_i)$. For $i\ne j$,
$g_{ij}=F_{ij}((\psi(z_j))_j)\psi'(z_i)\psi'(z_j)\le0$.
For $0<u<1$ let $W=\sqrt{1-u}\,G+\sqrt u\,H$. Then
\[
 \frac{d}{du}\mathbb E g(W)
   =\frac12\sum_{i,j}(B_{ij}-A_{ij})\mathbb E g_{ij}(W)\le0.
\]
Indeed, differentiation gives a sum of $g_i(W)$ multiplied by
$H_i/(2\sqrt u)-G_i/(2\sqrt{1-u})$. Write $G,H$ as linear images
of independent standard normals and apply
$\mathbb E[Z h(Z)]=\mathbb E h'(Z)$ to each underlying normal,
which follows by integrating its density by parts.
The derivatives of $g$ are bounded for fixed $l$, justifying
differentiation on compact subintervals. Continuity gives the
endpoint inequality, including singular covariance matrices.
Letting $l$ tend to infinity gives the assertion by bounded
convergence, since no individual coordinate has an atom at $t$.

Take a vector $Z$ of $k$ independent standard normals and put
$G_i=v_i\cdot Z$. For comparison take
$H_i=\sqrt{1-\lambda}\,Z_i'+\delta Z'_0$ for independent
standard normals $Z'_0,Z'_1,\ldots,Z'_n$, independent of $Z$.
Let $h=\delta^2$, let $J$ be the least positive integer with
$J^2h^2\ge\delta^2r$, and take an independent threshold $T$
uniform on $[-w,w]$ with $w=Jh/\sqrt r$. Thus
$\delta\le w\le2\delta$.
Conditional on $T,Z'_0$ the comparison bits are independent of
common bias $p=\Phi((\delta Z'_0-T)/\sqrt{1-\lambda})$.
The normal density is at most one and $\mathbb E|Z'_0|\le1$, so
$\mathbb E|p-1/2|\le(\delta+2\delta)/\sqrt{1-\lambda}\le4\delta$.
Gaussian comparison at each threshold and
\eqref{eq:dense-uniform-chord} give
\begin{equation}\label{eq:dense-gaussian}
 \mathbb E f(\{i:v_i\cdot Z\ge T\})\ge(1-8\delta)U .
\end{equation}

\paragraph{Discretization with a common threshold.}
Given $Z$, round each coordinate independently to its adjacent
multiples of $h$, preserving its conditional mean. Write $Y$ for
the rounded vector. Its coordinates are independent and symmetric.
For fixed $Z=z$, order the elements by decreasing $v_i\cdot z$
and let $d_i$ be the corresponding prefix increments of $f$.
The affine minorant above is exact for the threshold sets of $z$.
Also $\sum_i|d_i|\le2M$, since the sum of the positive increments
is at most $M-f(\varnothing)$ by the minorant on their index set,
and $\sum_i d_i=f([n])-f(\varnothing)$.
The distribution function of $T$ is $1/(2w)$-Lipschitz. For each $i$,
conditional independence, centering and the unit norm of $v_i$ give
\[
 \mathbb E[|v_i\cdot(Y-z)|\mid Z=z]
 \le \sqrt{\mathbb E[(v_i\cdot(Y-z))^2\mid Z=z]}\le h .
\]
Using the minorant on the threshold sets of $Y$ therefore loses at
most $2M h/(2w)\le\delta M$ in conditional expectation.
This argument has no factor depending on the number of elements.

\paragraph{A monotone treatment of the tails.}
Let $L=\lceil2/\delta\rceil$. Define two events
\[
 P_+=\left\{\sum_j\max(Y_j,0)>Lk\right\},\qquad
 P_-=\left\{\sum_j\max(-Y_j,0)>Lk\right\}.
\]
If neither event occurs, use the threshold bits. On $P_+$ alone return all
ones, on $P_-$ alone all zeros, and on both return a common independent
fair bit in every coordinate. This rule is nondecreasing in $Y$,
in $-T$ and in the extra bit. Indeed, increasing $Y$ can only turn
$P_+$ on and $P_-$ off. From the region where neither holds one can
only stay there or enter $P_+$ alone, while from the region where both
hold one can only stay there or enter $P_+$ alone. The other transitions
start at all zeros or stay at all ones.
Symmetry under negation and complementing the extra bit makes each
output bit fair. The modification loses at most $\delta M$ because
\[
 \Pr(P_+\cup P_-)\le\frac{\mathbb E\|Y\|_1}{Lk}
 \le\frac{1+h}{L}\le\delta.
\]

\paragraph{Rational weights and support size.}
We now give a fully rational implementation. Replace each independent
normal before rounding by the symmetric density on $[-D,D]$
proportional to
\[
 P_b(x)=\sum_{j=0}^b\frac{(-x^2/2)^j}{j!},\qquad
 D=\lceil4k/\delta\rceil ,
\]
where $b$ is the least even integer at least $4D^2+4Dk/\delta+2$.
The omitted normal tail has mass at most $1/D^2\le\delta/k$ by
the second moment. On the interval, Taylor's remainder gives
\[
 0\le P_b(x)-e^{-x^2/2}\le
 \frac{(D^2/2)^{b+1}}{(b+1)!}\le 2^{-(b+1)} .
\]
The integral of $e^{-x^2/2}$ over $[-D,D]$ is at least one, as is
seen already on $[-1,1]$. The integral of the excess is at most
$2D\,2^{-(b+1)}\le\delta/k$. After normalization the polynomial
density is a mixture of the conditional normal density and the
normalized excess, with excess weight at most $\delta/k$.
Thus the one-dimensional law changes by at most $2\delta/k$ in
total variation. Replacing the $k$ coordinates successively costs
at most $2\delta M$ for the bounded payoff of the entire procedure.
Independence and symmetry, and hence monotonicity of the representation
and fair output marginals, are retained.
Combining all losses with \eqref{eq:dense-gaussian} and $M\le4U$
gives a fair law of expected value at least
\[
 (1-8\delta)U-4\delta M\ge(1-24\delta)U .
\]

Each one-dimensional rounded mass is rational. It is obtained by
integrating the polynomial density times a piecewise affine rounding
probability over intervals with rational endpoints.
For a grid point $Y=h z$, $z\in\mathbb Z^k$, in the region where
neither tail event holds, $\sum_j|z_j|\le2Lk/h$.
The number of such points is bounded by
$2^k\binom{\lfloor2Lk/h\rfloor+k}{k}=\exp(O_\delta(k))$,
by counting weak compositions and signs. They can be listed recursively
by the remaining sum of absolute values. At each point the threshold
test compares an integer sum of selected $z_j$ to a common uniform
number on $[-J,J]$. Thus the outcomes and weights are determined by
at most $n+1$ intervals of rational length. By symmetry the total
omitted mass outside this region contributes half to each constant
bit vector. This computes the exact output distribution, while its
monotone representation uses the independent coordinates before
the tail rule. The integer $J$ is found by squared comparisons.
The polynomial degree is $O_\delta(k^2)$, and the rational integrals,
factorials and products have polynomial bit length. Since
$k=O_\delta(\log(2n))$, the code search and the full enumeration
are polynomial for fixed $\delta$.

\paragraph{Coupling all prescribed biases.}
Choose a positive integer $l$ with $2^{-l}\le a\varepsilon/8$,
and use $\delta=\varepsilon/(64l)$ in the fair construction.
Take $l$ independent copies of its output. For each element $i$,
read its $l$ bits as the binary digits of $U_i$ in
$\{0,\ldots,2^l-1\}$. Each $U_i$ is uniform on that set.
Take one further independent uniform $\xi\in[0,1]$ and set
\[
 C_i(p)=\mathbf 1\{U_i+\xi\ge 2^l(1-p)\}.
\]
At $p=0,1$ use the corresponding constant bits. These tests are
nested, have exactly the stated marginals and are nondecreasing
in the underlying independent ordered variables. Association follows
by conditioning on one variable at a time. For one variable the
covariance is half the expectation of the product of the two
differences on two independent copies. For several variables use
conditional covariance and the monotonicity of conditional means.
All thresholds for $\xi$ are rational, and each entry of each list
contributes at most one interior breakpoint. Taking products of
the $l$ finite supports and enumerating these intervals is polynomial
for fixed $a,\varepsilon$.

Fix any choice $y$ from the lists. Conditional on $\xi$ and all
layers except one, each membership bit is constant or equal to
the corresponding bit of the remaining layer. Thus the payoff as
a function of that layer is nonnegative submodular, by restriction
and ignoring unused coordinates. Replacing fully independent fair
layers one at a time by our fair laws retains a factor at least
$(1-24\delta)^l$. With fully independent layers and fixed $\xi$,
the membership bits are independent with biases $y'_i$ satisfying
$|y'_i-y_i|\le2^{-l}$, unchanged for $y_i\in\{0,1\}$.
From the product law at $y$, first thin coordinates with $y'_i<y_i$
and then add missing elements with $y'_i>y_i$, using independent
choices with the appropriate conditional probabilities. Every
change probability is at most $2^{-l}/a$. The two elementary bounds
at the start give
\[
 (1-24\delta)^l F(y')\ge
 (1-24l\delta)(1-2^{-l}/a)^2 F(y)\ge(1-\varepsilon)F(y).
\]
This proves the lower bound after averaging over $\xi$.

Finally, for each coordinate the membership bit is increasing
and the marginal gain of adding that element to the set of the
other selected elements is decreasing. Their covariance is
nonpositive by association. Replacing the bit by a fresh independent
bit of the same mean therefore cannot decrease the expected value.
The remaining representation is still increasing in independent
variables. Repeating for all coordinates proves the upper bound.
\end{proof}

\subsection{The deterministic comparison}\label{app:det-comparison}

Fix a pass, its terminal colored set $W$, and any independent
comparison set $O$. We use the notation of Section~\ref{sec:det-pass}.
In particular, $T=O\cap S$, $T'=T\cap W$ and
$J_R(X)=c_0\EE f(Z_X\cup R)$.

\begin{lemma}[Estimates for a deterministic pass]\label{lem:det-estimates}
The arrays in \eqref{eq:det-H} with the dense prefix slopes and the
sparse slope \eqref{eq:det-slope} satisfy the hypotheses of
\eqref{eq:grid-dual} to tolerance $\sigma V$. They satisfy
\[
 H(0,e^{\rm den})\ge(1-4\delta)f(O\setminus Q_j),\qquad
 G(X)\le A_j\quad(X\in\mathcal X_{\rm c}).
\]
The dense residuals satisfy \eqref{eq:det-dense-residual}, and
the sparse terms satisfy \eqref{eq:det-sparse-bounds}.
\end{lemma}
\begin{proof}
The normalization in \eqref{eq:det-H}
allows us to write $H$ as a convex combination of $G,J_{T'},J_T$
with coefficients
\[
 1-\frac{q}{1-r_b},\qquad \frac{q}{1-r_b}-q,\qquad q,
\]
since $0\le r_b\le\delta$. Nonnegativity of the two tables follows.

\paragraph{Fixed levels and independent openings.}
Let $Y$ be any fixed dense background, possibly random but independent
of the color choices. For $k$ open colors let $U_Y(k)$ be the unscaled
mean of $f$ on the union of $Y$ and their classes, with the colors
uniform among subsets of size $k$. Linear interpolation gives a
nonnegative concave function on $[0,H_0]$. To see concavity, expose a
random permutation of the colors. At position $k+2$, omit the preceding
class when computing the marginal value of the current class.
This can only increase the marginal by diminishing returns. By
exchanging positions $k+1,k+2$ its new mean equals the mean gain at
position $k+1$. The argument still holds after adjoining a fixed
set, removing its elements from the classes.

The prescribed $k=D_0t_b$ satisfies $4/\delta^2\le k\le H_0/2$.
By the chords to the endpoints,
$U_Y(l)\ge (1-|l-k|/k)U_Y(k)$ for all $l$. If each color opens
independently with probability $r_b$, the number $J$ of open colors
has mean $k$ and $\EE|J-k|\le\sqrt k\le k\delta/2$. Conditional on
$J$, the open subset is uniform. We conclude
\begin{equation}\label{eq:det-proxy}
 c_0 U_Y(k)\le \EE U_Y(J).
\end{equation}
This proves $G(X)\le A_j$ at every candidate point. Fixed-size
sampling itself can violate the monotonicity required by
Lemma~\ref{lem:rounddet}, which explains the switch to independent
openings for the saved law.

\paragraph{Uniform bound on the means.}
For any allowed coupled dense law or independent dense bits at
arbitrary biases, independent openings produce an increasing law. Its
marginals $z$ divided by $L$ are bounded by the packing frequencies
from Section~\ref{sec:det-pass}, since $1/L\le\min_\ell p_\ell$
and $r_b/L\le1/M$. Thus $z/L\in P$. The detachment proof of
Lemma~\ref{lem:rounddet} gives an upper bound of $F(z)$ on the mean,
even when $z$ itself is infeasible. Concavity on the segment from zero
to $z$ gives $F(z)\le L F(z/L)\le LV$. Combining with
\eqref{eq:det-proxy} yields $G\le LV$ throughout the table.
Adjoining any independent set $R$ increases the unscaled mean
by at most $f(R)\le V$, by submodularity and nonnegativity.
Consequently $J_R\le KV$ for such $R$. These bounds apply conditionally
on each assignment of the dense elements to the two arms.

\paragraph{The witness.}
At $(0,e^{\rm den})$, in the term $J_T$ every member of
$O\setminus Q_j$ is present with probability at least
$q/(1+\delta)\ge1-2\delta$. An outsider is present with probability
at most $\max(a,\delta/M)\le\delta/4$. For any random set the
affine prefix minorant in the proof of Lemma~\ref{lem:dense-law}
bounds its expected value below by the integral of the values of
its common-threshold sets. Throughout the interval
$(\delta/4,1-2\delta)$ the threshold set is $O\setminus Q_j$.
The other values are nonnegative. Since $J_T$ has coefficient $q$,
\[
 H(0,e^{\rm den})\ge
 c_0 q(1-9\delta/4)f(O\setminus Q_j)
 \ge(1-4\delta)f(O\setminus Q_j).
\]
For the last step the sum of the three relative losses is
$15\delta/4$.

\paragraph{The difference table and its sign changes.}
Fix the dense background and let $d_k=J_{T'}-G$ at level $k$.
Write $\Delta_C f(Z)=f(Z\cup C)-f(Z)$. For any unopened color
class $C$ the submodular inequality on $Z\cup C,Z\cup T'$ gives
\[
 \Delta_{T'} f(Z\cup C)-\Delta_{T'} f(Z)
 \le -\Delta_{C\cap T'}f(Z).
\]
The intersections with unopened classes cover the missing elements of
$T'$ and are disjoint. Their gains therefore sum to at least
$\Delta_{T'}f(Z)$. Averaging over a uniform next color and multiplying
by $c_0$ gives
\[
 d_{k+1}\le \frac{H_0-k-1}{H_0-k}d_k .
\]
Thus $d_k/(H_0-k)$ is nonincreasing, even if $d_k<0$.
Also $J_T-J_{T'}$ is nonincreasing because $T\setminus T'$ is
disjoint from all classes. This proves decrease of $D=H-G$ in $b$.
The same two gains decrease under dense increases by nested coupling,
as all dense elements lie outside $S$. Thus the decrease rows hold
exactly.

\paragraph{Diminishing returns in the tables.}
For fixed dense biases, $H$ is concave on the integer levels
$D_0\delta\le k\le D_0t_L$.
To check this at an interior level $k$, freeze the three coefficients
of the convex combination at level $k$ and take the second difference.
The resulting term is nonpositive by concavity of each level mean.
Restoring the coefficients adds
\[
 \frac{qH_0}{H_0-k}\left(
     \frac{d_{k+1}}{H_0-k-1}-\frac{d_{k-1}}{H_0-k+1}
                   \right)\le0
\]
at the levels needed here. The levels on the $b$ grid are equally
spaced with positive integer step $qD_0h$, so this proves concavity
on that grid. The same conclusion for $G$ follows from the level
argument directly.

For the remaining DR constraints first replace the dense bits by
independent Bernoulli variables at their stated biases. Hold the
choice of dense arms fixed. Each of $G,J_{T'},J_T$ then has
nonpositive dense second partials, including pure partials, by
conditioning on the colors and applying the nonnegative affine
substitution to the multilinear extension. This also holds for $H$
at fixed $b$. For mixed increments in $b$ and any dense coordinate,
couple the color levels by the same permutation. Increasing $b$
can only decrease a dense increment of each fixed union payoff by
submodularity. For $H$ first freeze its coefficients at the lower
level. Restoring them at the higher level adds a nonnegative multiple
of a dense increment of $J_{T'}-G$, which is nonpositive. Averaging
over arm assignments preserves these inequalities.

At each grid point, returning to the coupled law changes the scaled
mean of each union payoff by at most $\zeta KV$. Indeed, condition on
the sparse set and apply Lemma~\ref{lem:dense-law} to its union
payoff on the dense elements. Average the resulting relative bound
and use the uniform bound on the independent mean. Convexity of the
combination transfers this error to $H$. Since a DR row is a
difference of two forward slopes, its slack is at least
$-4\zeta KV/h\ge-\sigma V$.

\paragraph{Dense slopes from a common prefix order.}
Fix a diagonal $X$, a dense class $E_\ell$ and its full bias vector
$v$ at $X$. For $R\subseteq E_\ell$ define
\[
 \omega(R)=c_0\EE f(A_b\cup Y(v+q\gamma\one_R)).
\]
For each realization a raised bias can insert only that element,
by nesting. Thus this function of $R$ is submodular. Its prefix
increments divided by $\gamma$ are exactly the $g_i(X)$ in
\eqref{eq:det-vector}. For every $R\subseteq E_\ell$,
\begin{equation}\label{eq:det-chain}
 \frac{\omega(E_\ell)-\omega(E_\ell\setminus R)}{\gamma}
 \le\sum_{i\in R}g_i(X)
 \le\frac{\omega(R)-\omega(\varnothing)}{\gamma}.
\end{equation}
The right inequality follows by inserting the members of $R$ in
prefix order without the others. Apply it to the complement and use
equality on the full set for the left inequality.

Let $P_0(v')$ be the scaled expectation with independent dense bits
of biases $v'$ and the same uniform color level. It is DR and lies
in $[0,KV]$ for every bias vector. Replacing the coupled law in
either endpoint difference of \eqref{eq:det-chain} costs at most
$2\zeta KV/\gamma$ on that side. For the upper bound, given a backward
neighbor of the arm formed by $R$, concavity gives
\[
 \frac{P_0(v+q\gamma\one_R)-P_0(v)}{\gamma}
 \le\frac{P_0(v)-P_0(v-qh\one_R)}h .
\]
For the lower bound put $v'=v+q\gamma\one_{E_\ell\setminus R}$.
Given a forward neighbor, $\gamma\le h$ implies
\[
 \frac{P_0(v'+q\gamma\one_R)-P_0(v')}{\gamma}
 \ge\frac{P_0(v'+qh\one_R)-P_0(v')}h .
\]
Replacing $v'$ by $v$ in the last secant costs at most
$2\gamma KV/(ah)$. Indeed at either unshifted endpoint all the
coordinates to be shifted are in $[a,1-a]$. Along the direction of
their indicator one can move a distance $a$ with either sign.
Concavity, the tangent at the center and the chord to the positive
endpoint bound each absolute change by $\gamma KV/a$.
Finally convert the grid secant back to the coupled law. The total
error on either side is at most
\[
 KV\big(2\zeta/\gamma+2\gamma/(ah)+2\zeta/h\big)\le\sigma V
\]
by \eqref{eq:det-precision}. This includes the case of an empty arm.

Take $R$ to be the retained part of $E_\ell$, then its complement,
and average over the thinnings. The resulting legal slopes up to
error $\sigma V$ are
\[
 s_{\ell+}(X)=\sum_{i\in E_\ell}o_i(p_\ell/x_i)g_i(X),
 \qquad
 s_{\ell-}(X)=\sum_{i\in E_\ell}g_i(X)-s_{\ell+}(X).
\]
Substitution gives \eqref{eq:det-dense-residual}. Each estimated difference
in \eqref{eq:det-chain} has just two endpoints, irrespective
of the size of $R$.

\paragraph{The sparse comparison.}
The sum of singleton gains dominates the joint gain at every
realization. For $J_T-J_{T'}$ it suffices to use the singletons in
$T\setminus T'$ at the smaller background $Z_X$. Hence
\[
 \sum_X\lambda_X D(X)\le\ip{d^S}{o_S}.
\]
We next bound $\ip{d^S}{x_S}$ using local optimality. For a diagonal
$X$, let $U_X(k)$ denote the unscaled mean with $k$ colors open and
with the dense probabilities fixed at $X$. Choose the sparse slope
\begin{equation}\label{eq:det-slope}
 s_b(X)=c_0 q D_0[U_X(k)-U_X(k-1)] .
\end{equation}
Concavity of the level means and the integer grid step $qD_0h\ge1$
give both slope inequalities wherever required.

Use the following notation for a positive linear functional on
functions of the diagonal point and the outcome,
\[
 \mathcal L(g)=c_0\sum_X\frac{q\lambda_X}{t_b(1-r_b)}\,\EE_X g .
\]
Here $\EE_X$ averages at $X$ over the terminal state's law, so
$\Phi=\mathcal L(f(Z))$. Write $m_i=m_i(Z)$, $P_i=d_i^S/M$,
$Y_z=f(Z)-f(Z\setminus\{z\})$ for $z\in W$ and $Y_z=0$ otherwise.
Deletion optimality gives $\mathcal L(Y_z)\ge-\ell_0$.
Put $L'_z=\mathcal L((1-r_b)Y_z)$. Write $[s]_+=\max(s,0)$ and
$[s]_-=\max(-s,0)$.

Choose a base of the residual matroid maximizing the sum of the
weights $[P_i]_+$, and let $J^+$ be its elements with $P_i>0$.
By feasibility of $Mx_S$ and Lemma~\ref{lem:matpoly},
$\ip{d^S}{x_S}\le\sum_{i\in J^+}P_i$. Pair the base with a
completion of $W$ by Lemma~\ref{lem:matexchange}, fixing the
intersection. For each matched pair $i,z$ with $i\in J^+$, remove
$z$ if present and insert $i$ in a uniform destination color. This
move is feasible by the pairing. At any realization the mean change
over destinations is
\[
 -Y_z+r_b\Delta_{\{i\}}f(Z\setminus\{z\})
\]
if $z\in W$, with no deletion otherwise. Exactly $k$ destination
colors are open, and the dense outcomes do not change. Local
optimality bounds $\mathcal L$ applied to this change by $\ell_0$.

If $i\in W$ then $z=i$ and the insertion gain before the factor
$r_b$ is $m_i+Y_i$. Hence $P_i=\mathcal L(r_bm_i)\le L'_i+\ell_0$.
If $i\notin W$ the insertion gain is at least $m_i$ by submodularity.
It follows that
\[
 P_i=\mathcal L(r_b(1-r_b)m_i)
 \le L'_z+\ell_0+\mathcal L(r_b[Y_z]_+)+\mathcal L(r_b^2[m_i]_-).
\]
For unused partners, $L'_z\ge-\ell_0-\mathcal L(r_b[Y_z]_+)$.
\par
\paragraph{Summing the exchange errors.}
At every outcome the positive deletion losses sum to at most $f(Z)$,
by deleting those members successively and using diminishing returns.
Likewise the negative singleton gains sum in magnitude to at most
$f(Z)$, by adding their elements successively. The partners are
distinct. With $r_{\max}=\max_b r_b<0.04$ we obtain
\begin{align*}
 \ip{d^S}{x_S}
 &\le \sum_{z\in W}L'_z+2n\ell_0+\mathcal L((r_b+r_b^2)f(Z))\\
 &\le \sum_{z\in W}L'_z+
  \left(\delta/120+\frac{1+r_{\max}}{1-r_{\max}}\frac K M\right)V\\
 &\le \sum_{z\in W}L'_z+0.35\delta V .
\end{align*}
We used $r_b/t_b=1/M$, $G(X)\le KV$, $U\le V$, and
$\sum_X\lambda_X\le1$. Summing individual deletion losses within
each open class gives at most the loss on removing that class,
by diminishing returns. Closing a uniform open class leaves a
uniform $(k-1)$-subset. Thus
\[
 \sum_{z\in W}L'_z\le
 c_0\sum_X\frac{q\lambda_X}{t_b}\,
 k[U_X(k)-U_X(k-1)]
 =\sum_X\lambda_Xs_b(X)
\]
by \eqref{eq:det-slope}. This proves the first
inequality in \eqref{eq:det-sparse-bounds}.

\paragraph{The top row.}
The function in \eqref{eq:det-top} is submodular and zero at the
empty set, since it is a nonnegative combination of submodular
functions. At $T$ it equals $D(L,\one)$ by \eqref{eq:det-H}.
It is bounded below by $-KV$ on every sparse subset because its
two coefficients sum to at most one and $J_\varnothing\le KV$.
The prefix minorant gives $\ip{u}{o_S}\le D(L,\one)$, and equality
of the minorant on prefixes yields
\[
 \ip{u}{x_S}=
 \int_0^{1/M}H_{\rm top}(\{i\in S:x_i\ge t\})\,\dd t
 \ge -KV/M .
\]
Using $\lambda_*\le1$ and $K/M\le0.27\delta$ proves the second
inequality in \eqref{eq:det-sparse-bounds}. In particular no bound on a
sum of coordinatewise approximation errors is required.
\end{proof}
\end{document}